\documentclass[fleqn,usenatbib]{mnras}

\usepackage{newtxtext,newtxmath}
\usepackage[flushleft]{threeparttable}

\usepackage{subcaption}

\usepackage[T1]{fontenc}

\DeclareRobustCommand{\VAN}[3]{#2}
\let\VANthebibliography\thebibliography
\def\thebibliography{\DeclareRobustCommand{\VAN}[3]{##3}\VANthebibliography}

\usepackage{graphicx}

\usepackage{multicol}
\usepackage[section]{placeins}
\usepackage{float}
\usepackage{lipsum}

\title[XRGs in the MeerKAT$-$SPT survey]{X-shaped Radio Galaxies in the MeerKAT $-$ South Pole Telescope survey}

\author[W. Rasakanya et al.]{
William Rasakanya$^{1,2}$\thanks{E-mail: williamrasakanya.astro@gmail.com},
Kshitij Thorat$^{2}$,
Roger P. Deane$^{1, 2, 3}$,
Joaquin D. Vieira$^{4,5}$,
Dazhi Zhou$^{6}$,
\newauthor
Manuel Aravena$^{7,8}$,
and Vismaya Pillai$^{6}$
\\
$^{1}$Wits Centre for Astrophysics, School of Physics, University of the Witwatersrand, 1 Jan Smuts Avenue, Johannesburg, 2000, South Africa\\
$^{2}$Department of Physics, University of Pretoria, Hatfield, Pretoria, 0028, South Africa\\
$^{3}$Inter-University Institute for Data Intensive Astronomy, Department of Astronomy, University of Cape Town, Cape Town, South Africa\\
$^{4}$Department of Astronomy, University of Illinois, 1002 West Green Street., Urbana, IL 61801, USA\\
$^{5}$Center for AstroPhysical Surveys, National Center for Supercomputing Applications, 1205 West Clark Street, Urbana, IL 61801, USA\\
$^{6}$Department of Physics and Astronomy, University of British Columbia, Vancouver, BC, V6T1Z1, Canada \\
$^{7}$Instituto de Estudios Astrof\'{\i}cos, Facultad de Ingenier\'{\i}a y Ciencias, Universidad Diego Portales, Av. Ej\'ercito 441, Santiago, Chile\\
$^{8}$Millenium Nucleus for Galaxies (MINGAL)\\
}

\date{Accepted XXX. Received YYY; in original form ZZZ}

\pubyear{\the\year{2026}}

\begin{document}
\label{firstpage}
\pagerange{\pageref{firstpage}--\pageref{lastpage}}
\maketitle

\begin{abstract}

\noindent X-shaped radio galaxies (XRGs) provide critical insights into radio galaxy evolution, yet historical samples are heavily biased toward high radio flux densities, leaving faint secondary jets undetected. We present a multi-faceted analysis of 14 bona fide XRGs and candidates uniformly selected from the 100 square-degree MeerKAT -- South Pole Telescope (SPT) UHF (0.58--1.09~GHz) survey at $\sim 10.2$~arcsec resolution. Morphologically, most primary jets exhibit Fanaroff-Riley type II (FR-II) structures; however, due to mean lower radio flux densities, they reside within the FR-I regime of the Owen--Ledlow diagram. This supports recent evidence that radio luminosity alone is an insufficient proxy for structural classification in high-sensitivity observations. Six candidates are classified as giant radio galaxies (GRGs) with low wing-to-jet ratios. Optical host galaxy analyses reveal a uniform distribution of radio-optical position angle offsets, contrasting with several literature trends and emphasising complex host geometries. Spatially resolved spectral index and age maps confirm classic synchrotron ageing signatures: flat spectra localised to radio cores, particle reacceleration in primary lobes, and steeper, older plasma populating secondary wings. These candidates constitute 4.1 per cent of extended radio sources in the field, aligning with historical fractions. Our results demonstrate that low-luminosity XRGs are prevalent, requiring deep, high-sensitivity, sub-GHz observations to fully constrain XRG formation models.

\end{abstract}


\section{Introduction} \label{sec:into}

\noindent Extended radio-loud active galactic nuclei (RLAGNs) typically feature a pair of relativistic jets and lobes of length hundreds of kiloparsecs to a few megaparsecs. These jets originate near the supermassive black hole (SMBH) residing in the centre of the host galaxy and if sufficiently high-powered, the jets terminate at either edge-darkened (Fanaroff Riley type-I, FR-I) or edge-brightened lobes (Fanaroff Riley type-II, FR-II; \citealp{FR}) \citep{Blandford_review}. A small fraction of these extended radio sources feature an additional pair of radio lobes or wings to form an X-shape. These X-shaped Radio Galaxies (XRGs) have garnered interest since the discovery of the first XRG NGC~326 \citep{Ekers1978}, the possible causes of which were explored in greater detail in \citet{Merritt2002}. They argued that BH-BH mergers were the mechanism behind the XRG morphology. Since then, larger samples of such exotic sources have been compiled and studied (e.g., \citealp{Cheung2007, Cheung2009, Roberts2018, Joshi2019, Yang2019}), and simulations of the formation and evolution of XRG lobes were carried out (e.g., \citealp{Capetti2002,Giri2022}).

\noindent The spin axis of an SMBH nucleus is thought to be typically aligned with collinear radio jets of the host galaxy \citep{Blandford}. There are several processes that have been proposed to drive the formation of these exotic X-shaped radio sources -- (1) Binary black hole coalescence: In the coalescence of binary SMBHs with misaligned angular momenta, if one of the SMBHs is an RLAGN, it is argued that the spin, and therefore jet, axis will reorientate post-merger, resulting in a change in the direction of the jet. The plasma of the new post-merger jet would have a young synchrotron age signalling an active jet, while the adjacent jet would be lower-powered and a relic of the jet pre-merger \citep{Merritt2002}. (2) Twin AGNs: Another explanation is that there is a superposition of two SMBHs residing in the nucleus of the same host galaxy, each with a pair of jets but misaligned \citep{Lal}. This suggestion fails to explain the morphology of systems in which their secondary jets are not lying on the same axis, such as those seen in Z-shaped radio galaxies (ZRG), or the lack of hotspots in the secondary wings of XRGs \citep{Yang2019,Cotton}. (3) Hydrodynamical backflow: This model argues that the morphologies result from fundamental, yet intricate fluid  dynamics -- charged particles are ejected by the relativistic jets, spiralling out and accelerating due to the magnetic field at the poles of a black hole and emitting synchrotron emission. As detailed in \citet{Cotton}, the energy injection inflates radio lobes which expand against the intra-cluster or intra-group medium. If the jet power decreases or even ceases, a backflow may result due to the jet density being much less than that of the ambient medium, which then meets a higher-density hot galactic halo and may be deflected, depending on the halo dynamics and orientation. This deflection can form a pair of wings angled away from the active lobes. 

Each of these XRG formation mechanisms has been postulated to be the main driver behind observed radio galaxies with an X-shape morphology. (1) Binary black hole coalescence: \citet{Ekers1978} and \citet{Merritt2002} had suggested that the observed morphology of NGC~326 was a result of a merger of two SMBHs and showed that for two SMBHs with angular momenta $S_1$ and $S_2$ in a minor merger, the interaction produces the spin of the resulting SMBH, $S$, by the angular momentum conservation: $S_1 + S_2 + L_{\textrm{orb}} = S + J_{\textrm{rad}}$, where $L_{\textrm{orb}}$ is the binary orbital angular momentum pre-coalescence and $J_{\textrm{rad}}$ is the radiated angular momentum by gravitational waves. (2) Twin AGN model: The analysis of the Giant Metrewave Radio Telescope (GMRT) low frequency data of 3C~223.1 by \citet{Lal} suggests that there exists two independent linear jets produced by two SMBHs which are superimposed to produce the observed X-shape radio morphology, as the wings, with low-surface brightness, have flatter spectral indices compared to the main lobes, with high-surface brightness. (3) Hydrodynamical backflow model: The leading mechanism explaining the observed radio morphology of PKS~2014$-$55 is the hydrodynamical backflow model, as it is supported by restarted jets having the same direction as the main lobes; the host galaxy virial halo having an appropriate offset position angle (PA) to cause the backflow deflection; and magnetic field and total-intensity ridges following bending flow lines \citep{Cotton}. Hydrodynamical backflow was also later shown to best explain the morphology of NGC~326 \citep{Hardcastle2019}.

Much of these XRGs remain elusive because of the small number of samples to study as well as the non-uniformity in selection, imaging fidelity, dynamic range, spatial resolution, and brightness sensitivity in the known samples. Across the literature, XRGs constitute roughly $3$--$10$~per cent of observed radio galaxies \citep{Leahy1984,LeahyandParma1992,Cheung2007,Cheung2009,Yang2019}, with the inferred fraction generally decreasing as parent radio galaxy samples become larger and more complete. For example, \citet{LeahyandParma1992} reported that XRGs comprise $\sim10$~per cent of radio galaxies at 178~MHz in the 3CRR catalogue. Using the 1.4~GHz Very Large Array (VLA) Faint Images of the Radio Sky at Twenty-centimeters (FIRST) survey, \citet{Cheung2007} identified 100 XRGs within a sample of 1,648 extended radio galaxies identified in the 10,000~deg$^2$ survey area. An automated classification applied to FIRST by \citet{Proctor2011} yielded 155 XRG candidates, 21 of which overlapped with the \citet{Cheung2007} sample. By relaxing the selection criteria in the FIRST sample, \citet{Yang2019} reported 290 additional XRG candidates from 5,128 radio sources, including 25 sources already present in the \citet{Proctor2011} sample. Similarly, \citet{Bera2020} searched for winged sources in FIRST (requiring angular sizes $>10$~arcsec) and identified 296 candidates (161 XRGs and 135 ZRGs), again with 21 overlapping the \citet{Proctor2011} catalogue. The combined FIRST-based studies therefore yield a total of 640 XRG candidates. At lower frequencies, \citet{Bhukta2022} identified 58 winged sources (40 XRGs and 18 ZRGs) in the Tata Institute of Fundamental Research (TIFR) GMRT Sky Survey (TGSS) Alternate Data Release (ADR) at 150~MHz. 
Notably, the low-surface-brightness wings of known XRGs typically exhibit FR-I-like morphology, implying that some candidates may remain undetected in surveys with insufficient sensitivity or at higher observing frequencies. Studies of XRG radio powers further show that most candidates lie near the canonical FR-I/FR-II luminosity division \citep{LeahyandParma1992,Cheung2009,Yang2019}. Thus, deep radio surveys are required for a complete census of the general XRG population.

\noindent We present a sample of fourteen bona fide XRGs and XRG candidates found in the MeerKAT--South Pole Telescope (SPT) 100~deg$^2$ Survey. Our observations are in the South Celestial sphere at a low declination, an area largely unexplored in sampling XRGs, with this combination of this depth and area. Our goal is to study and catalogue all radio morphologies closely resembling XRGs in this survey, which is unique in its combination of area, angular resolution, and imaging fidelity. We discuss the data reduction carried out for the survey in Section~\ref{sec:data_reduction}. We present our results and analysis of the radio data in Sect.~\ref{XRG_sample}, and analysis of the radio-optical results in Sect.~\ref{sec:xrg_candidate_properties}. The overall discussion is presented in Sect.~\ref{sec:xrg_discussion} and the conclusions in Sect.~\ref{sec:xrg_conclusion}. 
We use the following flat $\Lambda$CDM Universe cosmology parameters from \citet{Planck2020}: $H_0 = 67.4$~km~s$^{-1}$~Mpc$^{-1}$, $\Omega_{\Lambda} = 0.685$, and $\Omega_{\textrm{M}} = 0.315$. 

\section{Data Calibration and Analysis} \label{sec:data_reduction}

\subsection{MeerKAT Observations}

The image data used in this paper are part of the MeerKAT$-$SPT 100~deg$^2$ Survey at 816~MHz. The radio observations of this survey use the MeerKAT telescope, with an array of $64\,\times\,13.5$~m antennas, with 48 of them in the central $\sim 1$-km diameter core region and the rest of the 16 antennas spread out to a maximum baseline of $8$-km \citep{Jonas2016}. The survey is centred at RA: $23^\textrm{h}$30$^\textrm{m}$00$^\textrm{s}$, Dec: $-55^{\circ}$00$'$00$''$. There are 78 pointings observed at UHF ($544-1088$~MHz), with each spanning 1~hour. The survey observation was carried out in the months April, May, November, and December of 2023. The amplitude and bandpass (primary) calibrators were scanned twice for 10~min per block and the phase (secondary) calibrators $\sim2$~min for every $12-13$~min of target observation. The correlator integration time was 8~s. Each observation achieved an angular resolution of $\sim 10$~arcsec at 816~MHz, with a typical rms noise of $10\:\mu$Jy~beam$^{-1}$ for Briggs-weighted \citep{Briggs1995} images of $\texttt{robust} = -0.5$. The mosaic of all pointings has a sensitivity of $14\:\mu$Jy~beam$^{-1}$ when smoothed to a coarse resolution of $10.2$~arcsec. The MeerKAT correlator was configured in the 32k mode (32, 768 channels spanning 544~MHz bandwidth), with each channel having a width 16.602 kHz, and an 8-s integration time. This resulted with the combined uncalibrated data of approximately $\sim 250$~TB.

\subsection{Calibration and Processing}

We performed the data reduction and processing of the MeerKAT data using the \textsc{Oxkat}\footnote{\url{https://github.com/IanHeywood/oxkat}} pipeline \citep{Heywood2020}. The various software packages which are part of the calibration pipeline and were used are: \textsc{CASA} \citep{McMulling2007}, for averaging, flagging, and for the determination of gain solutions from primary and secondary calibrators, which were applied to the target; \textsc{shadeMS}\footnote{\url{https://github.com/ratt-ru/shadeMS/}}, for plotting of visibilities, which were inspected and erroneous ones flagged; \textsc{Tricolour}\footnote{\url{https://github.com/ska-sa/tricolour}} \citep{Hugo2022}, which performed the automated flagging of the target data; \textsc{CubiCal}\footnote{\mbox{\url{https://github.com/ratt-ru/CubiCal}}} \citep{Kenyon2018}, which performed the Direction-Independent (second generation calibration, 2GC) and Direction-Dependent (third generation calibration, 3GC) self-calibration; and finally, \textsc{WSClean} \citep{Offringa2014}, which was used for the imaging and model prediction of the second and third calibration products. During the 3GC stage, \textit{peeling} of strong, problematic sources was performed by using \textsc{WSClean} to model said sources and \textsc{CubiCal} to \textit{peel} the sources from the visibilities. The full calibration and imaging process is described in more detail in \citet{Magolego2026}.

\section{XRG candidate sample} \label{XRG_sample}

\begin{figure}
    \centering
    \includegraphics[width=1.0\linewidth]{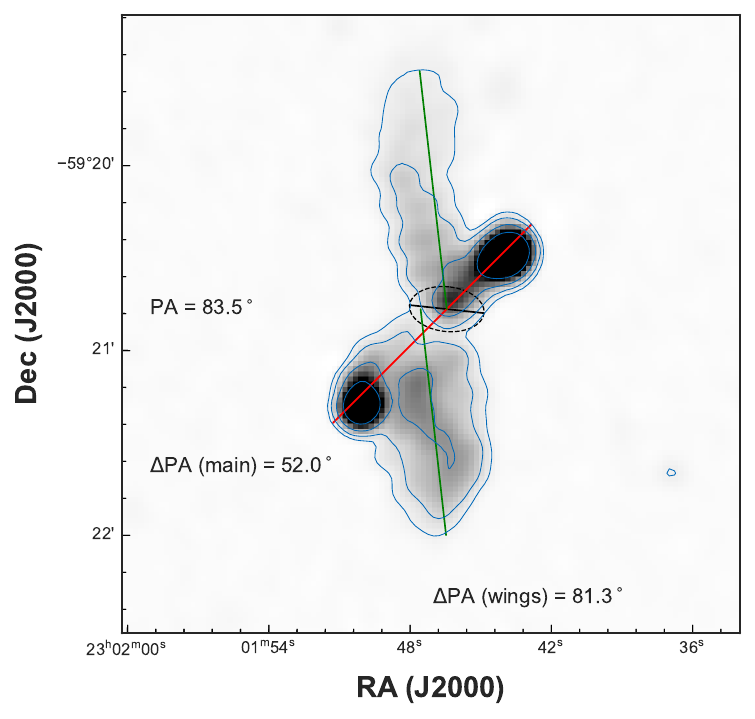}
    \caption{Schematic diagram illustrating the morphometric definitions used to parameterise the primary lobes and wings. The red line denotes the primary lobe axis, measured end-to-end through the host galaxy core. The green lines indicate the wing axes measured from the core (or the projected baseline through the core for parallel wings). Both the primary jet and wing extents are measured to the local $3\sigma$ contour of the radio emission. For reference, the host galaxy morphology is shown centred on the radio core: the broken line black ellipse denotes the host galaxy isophote, and the solid black line marks its optical major axis (both enlarged for clarity).}
    \label{fig:line_diagram}
\end{figure}

\noindent We identified several bona fide XRGs and XRG candidates in the survey. 
Those deemed 'bona fide' have a clear X-shape morphology, with wing-to-jet extent ratios (W/J) of $0.80 \leq {\rm W/J} \leq 1.6$ and wings offset from the primary lobes by more than $45$~deg. In the context of this paper, XRG candidates include sources with primary and secondary jet pairs; sources with a pair of primary lobes and `wings'; and those with a primary jet axis and a one-sided secondary jet. To determine the extent and PA of the primary lobes, we measured the total end-to-end angular extent along a straight line passing through the host galaxy core, bounded by the local $3\sigma$ contour. The orientation of this vector defines PA (main). For the wings, we measured the length of each wing from the host core, or from the projected perpendicular axis passing through the core if the wings exhibit an offset parallel morphology, out to the $3\sigma$ contour boundary at the wing tip, summing both components to determine the total wing length. Where the wings are parallel, we adopt the common orientation of their ridge lines as PA (wing). This is presented in an illustration of Figure~\ref{fig:line_diagram}. The W/J ratio is the straight line extent of the wingtips divided by the straight line extent of the lobes. Thus, this ratio can provide implications on the state of formation of the supposed XRG. Due to our small sample size, we do not exclude atypical XRG morphologies or introduce nomenclature in the discussion. Candidates are designated as X--1 through X--14. 

Understanding XRG host galaxy properties is essential to interpreting the evolution of their jet morphologies. Consequently, for each candidate, we provide a multi-wavelength data suite: a Dark Energy Survey (DES) optical image, a MeerKAT 816~MHz map, DES optical host images with both optical and Sérsic-fitted \citep{Sérsic1963} isophotal contours; and maps of the radio spectral index and spectral age. The dimensions of the fitted ellipses of the optical hosts are shown in the respective plots along with the PA, the major axis angle measured eastward from the north celestial pole, and the Sérsic index $n$. The in-band (580 -- 1000~MHz) spectral index and age maps are also presented.

\subsection{Search Procedure}

\noindent We follow the strategies outlined in \citet{Cheung2007} to restrict our search criteria to sources (1) in fields with sufficient dynamic range for the extended low-surface brightness wings to be visible and (2) with a resolved structure that is discernible with our $\sim10$~arcsec resolution. Thus, our search algorithm was configured to search for sources with a minimum angular length $3 \times 10$~arcsec and a dynamic range of $\sim40$:1 or greater, defined as the ratio of the image peak flux density to the image rms noise. The image results produced by our algorithm were then inspected for, in addition to the primary lobes, an additional pair of wings (or one wing, in the case of a one-sided XRG) offset from the primary lobe pair to decide if a source falls under our XRG definition or not. 

\subsection{Host Galaxy Identification and Properties}

\noindent With regard to the host galaxy identification, we searched for optical galaxies closest to the radio centroid (or core, if present) of the active jets in the radio sources. We used DES DR2 \textit{r}-band images for this task, which were obtained from the DES Data Release 2 database \citep{Abbott2021}. Where spectroscopic data was available, we used WISEA spectroscopic redshifts \citep{Butler2019,Jones2009}; otherwise, we adopt Dark Energy Spectroscopic Instrument (DESI) photometric redshifts \citep{Zou2019,Duncan2022}. To obtain the optical galaxy position angles (PAs), ellipticity ($\epsilon$), and Sérsic indices (\textit{n}), we used \textsc{lenstronomy} \citep{BIRRER2018189,Birrer2021} \textsc{Python} package and ran a Markov chain Monte Carlo (MCMC) Sérsic fit on each \textit{r}-band image. And finally, for the apparent, absolute \textit{r}-band magnitudes, and luminosities, we use the DESI catalogue \citep{Zou2019}. 

\subsection{Spectral analysis} \label{sec:xrg_spectral_analysis}

\noindent To facilitate our analysis, we generate in-band spectral index maps. For each radio source image, the first step was to identify the lowest resolution sub-band image and smooth all other sub-band images to the common, lowest resolution restoring beam using the \textsc{casa} task $\texttt{IMSMOOTH}$. With the use of the Broadband Radio Astronomy ToolS ($\textsc{BRATS}$, \citealp{Harwood2013, Harwood2015}) software package, we derive both the spectral index and spectral age of each radio source, utilising all eight MeerKAT sub-band images which range from 580~MHz to 1000~MHz. We used a local background noise region and set the source detection cut-off to $3\sigma$. A caveat -- due to the small frequency range and all sub-band images for each source belonging to the same respective observation, our spectral index and age maps are prone to lingering imaging effects, presenting themselves as anomalous linear features; hence, spectral index variations in small regions tend to be exaggerated. Therefore, we focus on large-scale variations in our analysis. The spatially resolved spectral index ($\alpha$) maps presented in this paper are measured according to the convention $S(\nu) \propto \nu^{-\alpha}$.

\subsubsection{Spectral age}

The radio spectra of sources are fitted to a model to estimate source ages, which incorporate the magnetic field strength throughout the source, synchrotron emission, and inverse-Compton scattering. We have chosen to use the Jaffe-Perola (JP) \citep{JP1973} and the Tribble \citep{Tribble1991,Tribble1993} models. In summary, the JP model assumes that the electron pitch angle is randomised due to multiple scattering events, and the Tribble model has a realistic magnetic field distribution by assuming it to be spatially non-uniform.

We first determined the equipartition magnetic fields using the \textsc{PySYNCH} code \citep{Hardcastle1998_pysynch} by defining regions around lobes, wings, jets, and the core to calculate the localised field strengths for each sub-region. We used a power-law spectrum $N(\gamma) \propto \gamma^{-p}$, with $p$ being the particle energy power index, in the magnetic field determination. We assumed the Lorentz factor to be at a minimum of $\gamma_{\textrm{min}} = 10$ and at a maximum of $\gamma_{\textrm{max}} = 10^6$. Using the respective redshift of each source, \textsc{PySYNCH} produced the quantities for the equipartition magnetic fields. \citet{Ineson2017} built on studies by \citet{Croston2005, Kataoka2005, Migliori2007} and studied the energetics and dynamics of a sample of \mbox{FR-IIs} using X-ray inverse-Compton and radio synchrotron measurements. They found no energetically significant proton population in the \mbox{FR-II} lobes and found the magnetic field strengths to be at a median ratio of 40 per cent of the equipartition magnetic field strengths, consistent with the previous studies. Hence, for realistic magnetic fields, we used a factor 0.4 of our estimated equipartition magnetic fields. Single injection indices were estimated in \textsc{BRATS} for each source. Following this, the source spectral ages were modelled. We initially modelled the spectral age in fragments of the sources separately (lobes, wings, jets, etc.) with individual magnetic field estimates. However, we find the results are negligibly different from averaging the magnetic field and using that for the whole source structure. Thus, to save on compute resources, we followed the latter approach for all single host radio sources.

\subsection{XRG candidates}

We discuss each of the bona fide XRGs and XRG candidates here, which include the radio morphology, a brief summary of the host galaxy features, and the radio spectral index and spectral age distributions. Table~\ref{tab:X-list} summarises the properties of each of our XRG candidates, such as the identified host galaxy IAU name; redshift; main and wing extension lengths (in projection); the wing-to-jet ratio; the flux density scaled to 1.4~GHz; the integrated spectral index $\alpha_{\textrm{int}}$; the logarithmic power at 1.4~GHz, and realistic magnetic fields throughout the extended radio sources. Each XRG candidate listed is presented in Fig.~\ref{fig:X1} through Fig.~\ref{fig:X14}. The main lobes and wings extensions were measured to a factor of $3$ times the local rms noise. The $\alpha_{\textrm{int}}$ was measured using the integrated radio spectrum in the range 580--1000~MHz, calculated as
\begin{equation}
    \alpha = - \partial \textrm{log\;}S_\nu \;/\; \partial \textrm{log\;} \nu.
\end{equation} 
The 1.4~GHz flux density was scaled using the respective $\alpha_{\textrm{int}}$, and the 1.4~GHz logarithmic power was calculated using,
\begin{equation}
    P_{1.4} = 4\pi \cdot D_{\textrm{L}}^2 \cdot S_\nu \cdot (1+z)^{-(1-\alpha)},
\end{equation}
where $D_{\textrm{L}}$ is the luminosity distance and $S_\nu$ is the integrated flux density. Table~\ref{tab:optical} presents the properties of the optical host galaxies residing in our XRG candidates, in the order presented in Table~\ref{tab:X-list}. These include: the host IAU name; redshift; optical isophote PA; the PA offset of the main jets axis from the host elliptical major axis; the PA offset of the wing axis from the host elliptical major axis; ellipticity of the host; apparent and absolute \textit{r}-band magnitude; and the logarithmic stellar mass and logarithmic \textit{r}-band luminosity. Apart from the redshift, PA, and ellipticity, these optical features were obtained from the \citet{Zou2019} DESI catalogue.

\begin{table*}
    \begin{threeparttable}
    \centering
    \caption{Properties of the XRG candidates presented in this paper.}
    \begin{tabular}{l|l|l|l|l|l|l|l|l|l|l}
    \hline
    \hline
    Host IAU Name & Name & Redshift $z \pm \Delta z$ & Validity & Main jets & Wings & W/J & $S_{1.4}$ & $\alpha_{\textrm{int}}$ & log $P_{1.4}$ & $B_{\rm real}$ \\
     & & & & [kpc] & [kpc] & & [mJy] & & [W Hz$^{-1}$] & [$\mu$G] \\
    (1) & (2) & (3) & (4) & (5) & (6)  & (7) & (8) & (9) & (10) & (11) \\
    \hline
    J2301$-$5920 & X$-1$ & $0.441 \pm 0.327$\tnote{*} & Bona fide & $554$& $874$ & $1.58$  & $104$ & $0.89$ & $25.9$ & 1.30 \\
    J2345$-$5459 & X$-2$ & $0.393 \pm $--\tnote{\textdagger} & Bona fide & $394$ & $583$ & $1.48$ & $54.6$ & $0.95$ & $25.5$  & 0.963\\
    J2358$-$5456 & X$-3$ & $0.293 \pm 0.02$\tnote{*} & Bona fide & $542$ & $458$ & $0.85$ & $249$ & $1.06$ & $25.9$ & 1.20 \\
    J2350$-$5942 & X$-4$ & $0.277 \pm 0.032$\tnote{*} & Candidate & $400$ & $233$ & $0.58$ & $65.9$ & $0.67$ & $25.2$ & 1.05 \\
    J0012$-$5148 & X$-5$ & $0.327 \pm 0.035$\tnote{*} & Candidate & $-$ & $-$ & $-$ & $61.1$ & $0.88$ & $25.4$ & 1.31 \\
    J2359$-$6055 & X$-6$ & $0.0963 \pm 0.00008$\tnote{\textdagger} & Candidate & $784$ & $307$ & $0.39$ & $26300$ & $0.98$ & $26.8$ & 3.94 \\
    J2308$-$5456 & X$-7$ & $1.883 \pm 0.253$\tnote{*} & Candidate & $1140$ & $530$ & $0.47$ & $46.2$ & $1.06$ & $27.1$ & 1.79 \\
    J2256$-$5348 & X$-8$ & $0.325 \pm 0.018$\tnote{*} & Candidate & $198$ & $565$ & $2.86$ & $15.7$ & $0.78$ & $24.7$ & 0.678 \\
    J2254$-$5812 & X$-9$ & $0.1764 \pm 0.00015$\tnote{\textdagger} & Candidate & $878$ & $207$ & $0.236$ & $131$ & $0.84$ & $25.1$ & 0.857 \\
    J0003$-$5851 & X$-10$ & $0.480 \pm 0.092$\tnote{*} & Candidate & $999$ & $569$ & $0.57$ & $10.5$ & $0.99$ & $25.0$ & 0.574\\
    J2259$-$5647 & X$-11$ & $0.230 \pm 0.038$\tnote{*} & Candidate & $1480$ & $295$ & $0.20$ & $31.1$ & $0.86$ & $24.7$ & 0.595 \\
    J2317$-$5852 & X$-12$ & $0.528 \pm 0.058$\tnote{*} & Candidate & $2160$ & $693$ & $0.32$ & $38.1$ & $1.02$ & $25.7$ & 0.763 \\
    J2249$-$5451 & X$-13$ & $1.125 \pm 0.303$\tnote{*} & Candidate & $608$ & $411$ & $0.68$ & $49.7$ & $0.98$ & $26.6$ & 1.41 \\
    J2327$-$5123 & X$-14$ & $0.334 \pm 0.019$\tnote{*} & Candidate & $380$ & $229$ & $0.60$ & $31.6$ & $1.16$ & $25.1$ & 1.15 \\ 
    \hline
    \end{tabular}
    \begin{tablenotes}
    \item{*} DESI Photometric \citep{Duncan2022,Zou2019}.
    \item{\textdagger} WISEA Spectroscopic \citep{Butler2019,Jones2009}.
    \end{tablenotes}
    \par\smallskip
    \noindent
    
    \begin{minipage}{\linewidth}{\small
    \textbf{Notes.} Column (1): Optical host galaxy names. Column (2): Name designation of the radio structures presented. Column (4): the validity or genuineness of the source being 'X-shaped'. Columns (5) and (6): The $3\sigma$ straight line measurement of the radio jet and wing extensions from edge to edge. Column (7): the ratio of the total wing length to the total main jet length. Column (8): the 1.4~GHz flux density presented in units of mJy. Column (9): The integrated spectral index in the range $580-1000$~MHz, calculated as $S_\nu \propto \nu^{-\alpha}$. Column (10): the associated logarithmic spectral power at 1.4~GHz. Column (11): Realistic magnetic field, $B_{\rm real}$ calculated as 0.4 of the equipartition magnetic field, $B_{\rm eq}$.}
    \end{minipage}
    \label{tab:X-list}
    \end{threeparttable}
\end{table*}

\begin{table*}
    \begin{threeparttable}
    \centering
    \caption{Photometry for XRG candidate hosts from DESI.}
    \begin{tabular}{l|l|l|l|l|l|l|l|l|l}
    \hline
    \hline
    Host IAU Name & $z$ & PA & $\Delta$PA (main) & $\Delta$PA (wings) & $\epsilon$ & \textit{r} & $M_R$ & log(M$_{\odot}$) & log($L_R$)\\
     & & [deg] & [deg] & [deg] & & & &  \\
    (1) & (2) & (3) & (4) & (5) & (6)  & (7) & (8) & (9) & (10) \\
    \hline
    J2301$-$5920 &  0.441 & 83.5 & 52.0 & 81.3 & 0.4 & $-$ & $-$ & $-$ & $-$ \\
    J2345$-$5459 &  0.393 & 56.0 & 78.0 & 19.6 & 0.04 & 18.53 & $-23.838$ & 11.72 & 10.49 \\
    J2358$-$5456 &  0.293 & 37.0 & 53.0 & 37.0 & 0.2 & 18.25 & $-22.736$ & 11.41 & 10.05 \\
    J2350$-$5942 &  0.277 & 59.3 & 87.6 & 8.3 & 0.21 & 17.88 & $-23.001$ & 11.51 & 10.15 \\
    J0012$-$5148 &  0.327 & 59.6 & $-$ & $-$ & 0.17 & 17.34 & $-23.999$ & 11.76 & 10.53 \\
    J2359$-$6055 &  0.096 & 174.7 & 37.7 & 84.2 & 0.17 & 15.56 & $-23.101$ & 11.06 & 10.89 \\
    J2308$-$5456 &  1.883 & 139.9 & 50.0 & 40.0 & 0.43 & $-$ & $-$ & $-$ & $-$ \\
    J2256$-$5348 &  0.325 & 29.9 & 60.1 & 69.3 & 0.34 & 18.01 & $-23.482$ & 11.61 & 10.34 \\
    J2254$-$5812 &  0.176 & 59.9 & 16.1 & 30.6 & 0.05 & $-$ & $-$ & $-$ & $-$ \\
    J0003$-$5851 &  0.480 & 70.6 & 64.4 & 25.6 & 0.1 & 19.62 & $-24.087$ & 11.55 & 10.55 \\
    J2259$-$5647 &  0.230 & 168.0 & 71.9 & 18.1 & 0.38 & 17.49 & $-23.251$ & 11.01 & 10.91 \\
    J2317$-$5852 &  0.528 & 141.0 & 34.5 & 73.0 & 0.12 & 19.87 & $-23.372$ & 11.4 & 10.29 \\
    J2249$-$5451 &  1.125 & 15.9 & 17.4 & 72.6 & 0.35 & $-$ & $-$ & $-$ & $-$ \\
    J2327$-$5123 &  0.334 & 78.1 & 78.1 & 10.7 & 0.15 & 19.3 & $-22.376$ & 11.11 & 9.90 \\
    \hline
    \end{tabular}
    \par\smallskip
    \noindent
    
    \begin{minipage}{\linewidth}{\small
    \textbf{Notes.} Column (1): Optical host galaxy names. Column (2): Host galaxy redshifts as shown in Table~\ref{tab:X-list}. Column (3): Host galaxy position angle, measured in degrees from north to east. Columns (4) and (5): PA offset from the radio primary jet and wing axes, respectively.  Column (6): The ellipticity of the optical galaxy in \textit{r}-band. Column (7): apparent \textit{r} band magnitude. Column (8): The absolute \textit{r}-band magnitude. Column (9): The $M_{\odot}$ logarithmic stellar mass. Column (10): The $L_{\odot}$ logarithmic \textit{r}-band luminosity.}
    \end{minipage}
    \label{tab:optical}
    \end{threeparttable}
\end{table*}

\subsubsection{X--1}

\noindent The radio structure of \textbf{J2301$-$5920} features a prominent X-shape with a wing-to-jet ratio of $1.57$. It is a double radio source with clear wings, with the southern wing being more prominent (see Fig.~\ref{fig:X1}). Both jet pairs are within $\sim 51^{\circ}$ of the optical host minor axis. Its $874$~kpc wing extension means that the source falls under the classification of giant radio galaxies. The Sérsic index of the optical host is $n\sim4$, typical of an elliptical galaxy. The centres of both the primary jets and the lobes show spectral indices $\alpha$ ranging $0.75$ to $0.85$, consistent with young plasma. The southern wing continues this trend towards the edge, while the northern wing $\alpha$ steepens to $\sim 1.0$. Ignoring the odd artefact, the spectral age varies overall from 0 to 35~Myr. The primary jet and the core show a younger plasma age ranging 0 to 20~Myr, with the south wing seeing a mild variation of $\sim 10$ to 20~Myr, and a sharp rise in the northern wing at 30 to 35~Myr.

\subsubsection{X--2}

\noindent The radio structure of \textbf{J2345$-$5459} has the secondary jet-pair at $90^{\circ}$ to the primary lobes, and the wings show plasma deflected at the core, giving this source a prominent X-shape (see Fig.~\ref{fig:X2}). It is spectroscopically identified by WISEA and has a redshift of 0.393 \citep{Butler2019}. The optical host has a nearly spherical shape, with its ellipticity $\epsilon = 0.04$. The Sérsic index of the host galaxy is 3.40. The spectral index is consistent with the backflow hypothesis as the $\alpha$ is flatter in the primary lobes at $\sim 0.9$ with a smooth steeping toward the wing edges, showing $\alpha \approx 1.3$ to 1.5. The age map corroborates this behaviour, with the lobe centres at 18~Myr while the wings vary from 23~Myr to 30~Myr. 

\subsubsection{X--3}

\noindent \textbf{J2358$-$5456} has classical FR-II primary lobes but with wings emerging from the lobes (see Fig.~\ref{fig:X3}). The primary lobes are inflated broadly. The wings do not lie on the same axis, but are parallel to each other. The wings emerge from the lobes in a similar manner to those of NGC~326 \citep{Hardcastle2019}. The optical core has an $\epsilon$ of 0.20. The \textit{r}-band image used for Sérsic fitting had a poor background subtraction, with our fit producing $n=1.0$; thus, we quote the \citet{Duncan2022} catalogue and report that the host galaxy is a de Vaucouleurs type galaxy. The $\alpha$ profile suggests hydrodynamical backflow as the mechanism behind the radio source morphology. The primary lobes have the flattest $\alpha$ that steepens slowly towards the core and onwards in the wings. The southern wing edge shows the steepest $\alpha$ at $\sim 2.0$, which is consistent with a plasma depleted of its energetic electrons. Young plasma can be seen near the lobe hotspots in the age map at 25~Myr which rises to 50~Myr in the northern wing and 60~Myr in the southern wing.

\subsubsection{X--4}

\noindent \textbf{J2350$-$5942} features a radio-bright core alongside the bright primary lobes. The wing plasma does not seem to be responsible for the bright core as their backflows are deflected before reaching it (see Fig.~\ref{fig:X4}). The wings of this source are not parallel and are much fainter than the primary lobes. The $\alpha$ is flattest at the core at 0.4, with the primary lobes at 0.9. The Sérsic index of the host galaxy is 4.0. The optical source to the south west of the host galaxy is $2.6$~arcsec ($11.3$~kpc) away and is unidentified in the DESI catalogue. The eastern wing overall has a mean $\alpha = 0.93$ and the western wing has $\alpha = 0.72$. The core shows the youngest plasma age at 0~Myr as can be expected. The primary lobes have a mean age of 33~Myr. From the radio map alone, the backflow model seems best to explain the source morphology; however, the spectral behaviour cannot support this model with any certainty.

\subsubsection{X--5}

\noindent \textbf{J0012$-$5148} exhibits a complex radio morphology that appears to be a blend of multiple structures (see Fig.~\ref{fig:X5}). It is cross-identified with the radio source PMN~J0012$-$5149 \citep{Intema2017}. The region encompassing the radio emission contains multiple host candidates: two de~Vaucouleurs-type galaxies at photometric redshifts ($z_{\rm photo}$) of $0.318$ and $0.327$, and one exponential disk galaxy at $z_{\rm photo} = 0.351$, all of which belong to the galaxy cluster ACO~S~16 \citep{Abell1989}. Based on the radio morphology and the positions of these optical galaxies, we propose three possible scenarios:
(i) the source consists of two bent-tail radio galaxies, one with jets bent northwards and the other with jets bent southwards, noting that bent-tail sources typically peak in brightness near the host galaxy where the jet-to-tail transition occurs \citep{ODonoghue1990,Hardcastle2004};
(ii) the observed structure is a line-of-sight projection of distinct radio sources, whose emission is enhanced by their cluster membership; or
(iii) the source is an XRG candidate, with jets that have been bent and deflected to produce an overall X-shaped appearance.
The spectral index map of the source supports these scenarios, as the bright regions exhibit a flatter spectral index characteristic of active radio cores and particle re-acceleration within the radio lobes. Due to its ambiguous classification, this source is omitted from Figures~\ref{fig:xrg_lum_z},~\ref{fig:lum_abs_mag},~and \ref{fig:hist_pa}, though we still classify it as a tentative XRG candidate based on its projected morphology.

\subsubsection{X--6}

\noindent \textbf{J2359$-$6055} is a double radio galaxy consisting of a pair of edge-brightened lobes, a pair of centre-brightened lobes, and a one-sided secondary lobe that is misaligned to the primary jet axis (see Fig.~\ref{fig:X6}). It is cross-identified with source PKS~2356$-$61, described by \citet{Massardi2008} as an FR-II galaxy with four bright emission regions. Our MeerKAT image of the source shows an extended emission in the west wing not seen in a previously deep 2.1~GHz ATCA image by \citet{Malarecki2013}. The structure resembles that of \textbf{J0011$+$3217} presented by \citet{Kumari2024} in that only one secondary jet is visible. The optical core has a WISEA spectroscopic redshift of 0.0963 \citep{Jones2009}. Although our Sérsic fitting reports $n=1.40$, we note that the image used had a poor background subtraction, and we rely on the \citet{Duncan2022} catalogue for the host galaxy type, which is reported as a de Vaucouleurs type galaxy. The bright radio source with a $S_{1.4}$ of 26.3~Jy has a primary jet extension of $784.0$~kpc, deeming it a giant radio galaxy. The central boxy structure suggests a rapid reorientation of the jet axis, as the 3D relativistic magnetohydrodynamic simulations by \citet{Giri2023} show this structure. It is unclear if there is a second faint wing invisible in this observation as a consequence of either or both of the following reasons: (1) $>26$~Jy the bright primary lobes, or (2) insufficient observation time to increase the image dynamic range to reveal fainter emissions in the wing. The radio source is $100$~arcmin from the field phase centre, which results in unreliable spectral index and age modelling. The variations in the $\alpha$ and spectral ages make local region analysis difficult, so we quote the mean values throughout the radio structure: $\alpha = 0.86$ and 47~Myr. A more detailed study of this XRG will be published in a separate paper.

\subsubsection{X--7}

\noindent \textbf{J2308$-$5456} is an XRG with a pair of FR-II lobes and a pair of misaligned but parallel wings deflected $90^{\circ}$ from the main jet axis (see Fig.~\ref{fig:X7}). The wings are shorter in extension than the primary lobes. The bright radio emission appearing to extend northward from the east lobe has an optical counterpart and is unrelated to the discussed XRG morphology. Therefore, we masked it out prior to measuring the spectral index. The host galaxy is an elliptical one, with a Sérsic index of 4.0. The lobes show a $\alpha$ of 1.0, and the wings reveal a shallow steepening to 1.5. The spectral age failed to be modelled due to its high redshift of 1.883 and low flux density. Thus, we rely on the $\alpha$ and postulate a relatively younger plasma in the lobes and older plasma in the wings.

\subsubsection{X--8}

\noindent \textbf{J2256$-$5348} is a peculiar radio source -- featuring a pair of bright radio lobes near the host and a pair of centre-brightened radio lobes (see Fig.~\ref{fig:X8}). The radio jet pair is misaligned to the primary lobe axis and is prominent. With a wing-to-jet ratio of 2.86, it has the highest ratio in this sample. The host galaxy at \textit{r}-band has a Sérsic index of 3.34. The spectral index map shows the inner hotspot pair to have flattened spectra, at $\alpha \approx 0.4$. The $\alpha$ remains relatively flat throughout the bright radio lobes, with sections of steepening to a range 1.1 to 1.3 toward the edges. The spectral age map reveals that the young plasma of the radio lobes to be $<5$~Myr old and the jets to range from 20~Myr to 30~Myr. This puts the radio source among the youngest sources in our sample.

\subsubsection{X--9}

\noindent \textbf{J2254$-$5812} appears as another one-sided secondary lobe XRG. It features a bright core and a pair of edge-brightened lobes. The western wing emerges from the lobe, which lies closer to the core in projection compared to the eastern wing (see Fig.~\ref{fig:X9}). The host galaxy has a redshift of 0.176 measured spectroscopically by WISEA \citep{Jones2009}. The optical source east of the host is $\sim11$~kpc away and has a photometric redshift of 0.165; thus, it is not in interaction with the host. The jet axis is closely aligned with the optical host major axis, with a $\Delta$PA of $13.1^{\circ}$, the smallest in the sample. The host galaxy is elliptical ($n=4.0$). The core has a very flat $\alpha$, under 0.1. A sharp steepening of the radio spectra occurs in the jets, which have a mean $\alpha = 0.86$. The lobes are not distinct from their jets in the spectral index map of this source. The flat core $\alpha$ means that the plasma age is low, as shown in the spectral age map. The core plasma age is $\sim1$~Myr, whereas the jets have a mean age of 40~Myr.

\subsubsection{X--10}

\noindent \textbf{J0003$-$5908} is a double-double radio galaxy consisting of edge-brightened lobes and wings emerging from the lobes, resembling a ZRG in an early phase. The northern wing has a longer but fainter extension compared to the southern wing (see Fig.~\ref{fig:X10}). The optical host has a low ellipticity and its major axis is not aligned with the axis of the primary jets; however, it has visible radio emission. Our Sérsic fit produced $n=3.4$, implying that the host galaxy is an elliptical one.  The faint lobes and wings make it difficult to model and analyse the spectral index and age over the whole source. The core has a flat $\alpha$ under $0.25$, while the lobes and wings experience a steepening to a range 0.96 to 0.97. The spectral age map shows the whole source plasma to be under 20~Myr.

\subsubsection{X--11}

\noindent \textbf{J2259$-$5647} features a radio-bright core and edge-brightened lobes. The $90^{\circ}$ deflected wings are much shorter in extension compared to the main jet axis and give an impression of an early-stage XRG (see Fig.~\ref{fig:X11}). The wing deflection occurs closer to the core. The optical core has prominent radio emission, and its major axis is not aligned with the radio jet axis. Our Sérsic fit of the optical host produced $n=2.75$. The western wing is much fainter to be properly modelled for its spectral index distribution. The core has a flatter $\alpha$, being under 0.5, while the jets show a steeper $\alpha$ at a mean of 0.87. The spectral age map shows the core plasma to be under 10~Myr, with the jets having a mean age of 26-28~Myr.

\subsubsection{X--12}

\noindent \textbf{J2317$-$5852} has a pair of edge-brightened lobes and a pair of faint short-extension wings emerging from the lobes (see Fig.~\ref{fig:X12}).  The jets appear separated from the optical core, whose major axis is $\sim 34^{\circ}$ from the jet axis. The Sérsic index of the core is 2.91. The $\alpha$ at the core is $\sim 0.7$ and the lobes and wings have a mean $\alpha$ of $1.1$. The core plasma spectral age is under 4~Myr, and the lobes and wings have a low mean age of $\sim 12$~Myr.

\subsubsection{X--13}

\noindent \textbf{J2249$-$5451} has very faint wings that form an X-shaped morphology (see Fig.~\ref{fig:X13}). Due to the fact that the radio source is only $\sim 6$ times the size of the Point Spread Function (PSF), it is not well resolved in our data. However, bright lobes are visible and the full wing extension appears at $1$ $\sigma$. The host galaxy was chosen as the optical host closest to the radio centroid. The brighter optical sources closer to our chosen host galaxy are stars. Our Sérsic fit of the chosen host gave us $n=4.0$, implying an elliptical core. The primary jets are closely aligned with the optical host major axis. We report only the mean spectral index and ages for the source as variations occur on scales smaller than the PSF. The mean spectral index and age are 1.0 and 20~Myr, respectively.

\subsubsection{X--14}

\noindent \textbf{J2327$-$5123} appears to have a continuous bright radio emission, with a short deflection of the jets near the core (see Fig.~\ref{fig:X14}). Its $\sim 8 \times$PSF extension means that the radio structure is not sufficiently resolved to be deciphered in depth. The secondary jet axis is closely aligned with the major axis of the optical host. The \textit{r}-band host has a Sérsic index of 3.76. For the same reason as with X--13, we report only the mean spectral index and age: 1.2 and 28~Myr, respectively.

\section{XRG Candidate Sample Radio Properties} \label{sec:xrg_candidate_properties}

\subsection{Radio luminosity -- redshift distribution}

\begin{figure}
    \centering
    \includegraphics[width=1.0\linewidth]{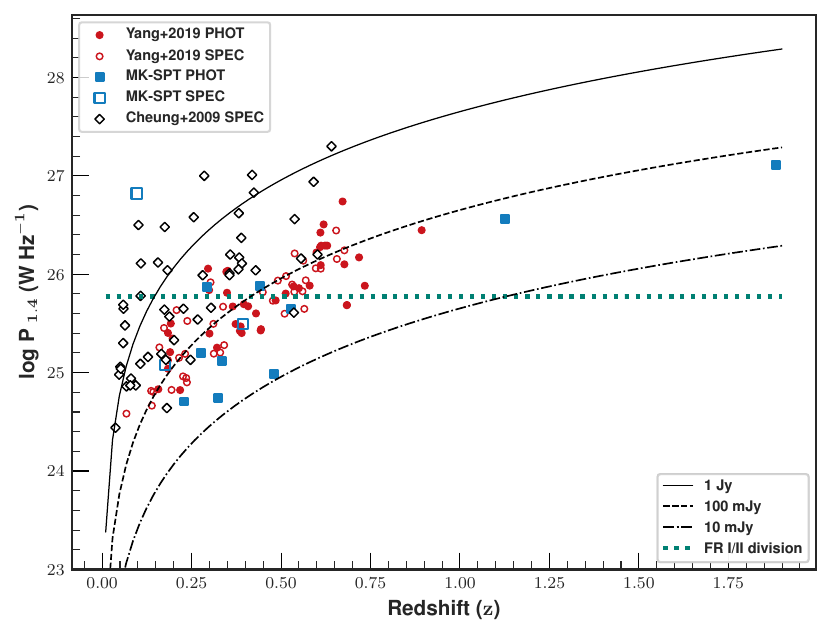}
    \caption{Radio luminosity--redshift diagram for the XRG candidate sample whose radio luminosity has been scaled to 1.4~GHz. The red circles and black diamond markers represent the \citet{Yang2019} and \citet{Cheung2009} XRG candidate samples, respectively, with the blue square markers being our candidate sample. The closed markers are of sources with photometric redshifts while the open ones are of spectroscopic redshifts. The dot-dashed, dashed, and solid curves are the 10~mJy, 100~mJy, and 1~Jy flux densities at 1.4~GHz, respectively. The horizontal dotted line represents the canonical \mbox{FR-I/II} division line (Reported as $P_{178\;\textrm{MHz}}$\;$\approx 2\times 10^{25}\;\textrm{W\;Hz}^{-1}\;\textrm{sr}^{-1}$, \citealp{FR}; hence, \mbox{$P_{1.4\;\textrm{GHz}}$\;$\approx 5.9\times 10^{25}\;\textrm{W\;Hz}^{-1}$}).}
    \label{fig:xrg_lum_z}
\end{figure}

\noindent We probe the presented XRG candidate sample for their observed radio powers and how these evolve with redshift in Fig.~\ref{fig:xrg_lum_z}. We put these in context of the published data in the literature by invoking the \citet{Cheung2007} and \citet{Yang2019} samples. \citet{Cheung2007} presented XRG candidates in the FIRST survey and later with additional spectroscopic redshifts \citep{Cheung2009}. \citet{Yang2019} expanded on this catalogue and provided 150~MHz TIFR GMRT ADR \citep{Intema2017} counterparts. Furthermore, \citet{Yang2019} added data from 1.4~GHz NRAO VLA Sky Survey \citep{Condon1998}; 4.85~GHz / 5~GHz Parkes-MIT-NRAO \citep{Griffith1995}; MIT-Green Bank 5~GHz Survey \citep{Bennet1986}; and the 4.85~GHz Green Bank survey \citep{Becker1991}. These results from \citet{Yang2019} and \citet{Cheung2009} are shown in conjunction with ours in Figures~\ref{fig:xrg_lum_z}~and~\ref{fig:lum_abs_mag}. We observe that the spread of our data on the luminosity--redshift plot is in general agreement with those in the literature \citep{Cheung2007,Yang2019}, in that they follow similar curves. Moreover, the \citet{Yang2019} radio powers are lower than those of \citet{Cheung2009}, with a large number of them closer to the $\sim100$~mJy reference curve (at 1.4~GHz). Most of our candidates exhibit radio powers comparable to those reported in the literature, but are located at higher redshifts, implying lower observed flux densities; a few, however, lie closer to the 10~mJy 1.4~GHz reference curve. The fitted curves to the data yields mean flux densities $580 \pm 10$~mJy for the \citet{Cheung2009} sample; $97\pm 7$~mJy for the \citet{Yang2019} sample; and $54\pm 14$~mJy for our sample, excluding the high radio power outlier J2359$-$6055 (log $(\,P_{1.4}/\textrm{W}\,)=26.82$).

\subsection{Optical--Radio Luminosity Relationship}

\noindent Literature studies of XRGs have shown that a majority of them possess FR-II primary jets \citep{LeahyandParma1992,Merritt2002,Saripalli2018,Bera2020} or have jet radio powers that are near the canonical FR-I/II division line \citep{Cheung2009}. Furthermore, radio morphology has been linked to the host's optical luminosity; a distinct boundary in the radio-optical plane separates FR-I and FR-II sources, with the latter occurring at higher radio powers for a given absolute magnitude \citep{Ledlow1996}. The theoretical work for this assertion was then put forth by \citet{Bicknell1995} and has shown that sources near the FR-I/FR-II division originate with moderate relativistic jets that decelerate to transonic speeds near an optical core radius. The absolute optical magnitude of an elliptical galaxy can be used as a proxy for the central black hole mass, as presented by \citet{Ghisellini2001} (and explored in later studies, such as \citealp{Joshi2019}). \citet{Ghisellini2001} also proposed that the transition between FR-I and FR--II can be interpreted as a ratio of the black hole mass and the jet power. It should be emphasised that the use of the absolute optical magnitude as a proxy for the black hole mass is coarse, and there are caveats revealed in more in-depth studies.

Moving the discussion to radio galaxies with an X-shaped morphology, XRG radio luminosities have been found to nest around the FR-I/FR-II division \citep{LeahyandParma1992,Dennett-Thrope2002}. The \citet{Cheung2009} XRG candidates were placed on the Owen--Ledlow diagram and it was found that most of them were at or above the FR division line. The expanded sample provided by \citet{Yang2019} showed that $\sim90$~per cent of the candidates are situated in the FR-II domain. All this evidence further reiterates the increased likelihood that XRGs possess powerful FR-II jets that are able to produce the secondary jet axis. 

\begin{figure}
    \centering
    \includegraphics[width=1.0\linewidth]{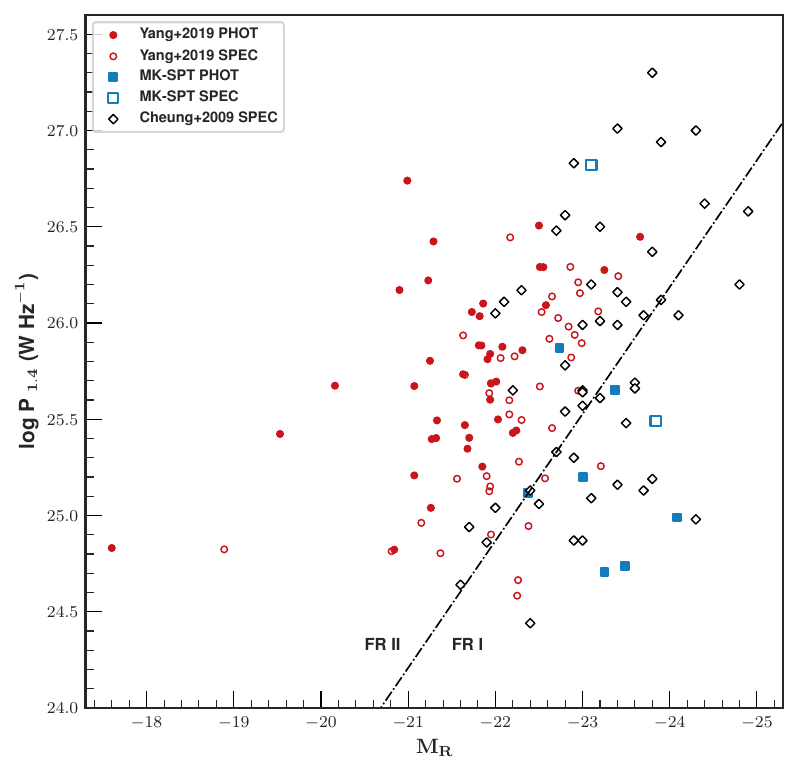}
    \caption{The 1.4~GHz radio luminosity of the XRG candidate sample plotted against their absolute \textit{r}-band magnitude. The red circles and black diamond markers represent the \citet{Yang2019} and \citet{Cheung2009} XRG candidate samples, respectively, with the blue square markers being our candidate sample. The closed markers are of sources with photometric redshifts while the open ones are of spectroscopic redshifts. The Owen--Ledlow FR-I/FR-II division line was extrapolated directly from \citet{Ledlow1996}.}
    \label{fig:lum_abs_mag}
\end{figure}

However, a source having a jet power to absolute \textit{r} magnitude ratio below the FR-II-to-FR-I transition does not automatically qualify as an FR-I; lower-powered FR-IIs can exhibit FR-I characteristics, as evidenced by sources with FR-II morphologies lying below the division line \citep{Ledlow1996, Scarpa2001, Saripalli2009}. Additionally, the resultant morphology of a radio source can be subject to the density of the environment. 
\noindent Figure~\ref{fig:lum_abs_mag} presents our XRG sample (with available optical magnitude measurements) along with the FIRST XRG sample in the literature \citep{Cheung2009, Yang2019} on the Owen--Ledlow plot, the relation between the logarithmic radio power of the jets and the absolute \textit{r} magnitude of the host galaxy. The division line was extrapolated from \citet{Ledlow1996} to find,
\begin{equation}
    \textrm{log}\;(\,P_{1.4} / \textrm{W}\,) = -0.66 M_R + 10.36,
\end{equation}
where $P_{1.4}$ is the 1.4~GHz power of the radio source in Watts and $M_R$ is the absolute \textit{r}-band magnitude of the optical host galaxy. Based on radio power and absolute \textit{r} magnitude, seven of our candidates lie in the FR-I domain, one lies on the division line (X-14) and two above it (X-3 and X-6). Our sample is consistent with the \citet{Cheung2009} data, particularly at and below the division line. 

\subsection{Radio--Optical Axial Alignment}

\noindent In investigating the structures of the radio sources and their optical host galaxies, we look at the alignment of the radio primary jet axis and wings with the elliptical optical host major axis. \citet{Capetti2002} studied the orientation of the wings of XRGs and the axes of host galaxies and found that the wings preferentially aligned with the optical minor axis. \citet{Joshi2019} studied this phenomenon using the larger \citet{Yang2019} sample and reported similar findings, with a few exceptions. \citet{Giri2026} used 3D relativistic magnetohydrodynamic simulations to test radio galaxy morphological evolution, varying the jet propagation angle relative to the host's major and minor axes. They found that an X-shape forms when the primary jet aligns with the host's major axis.

\begin{figure}
    \centering
    \begin{subfigure}{0.95\columnwidth}
        \centering
        \includegraphics[width=\linewidth]{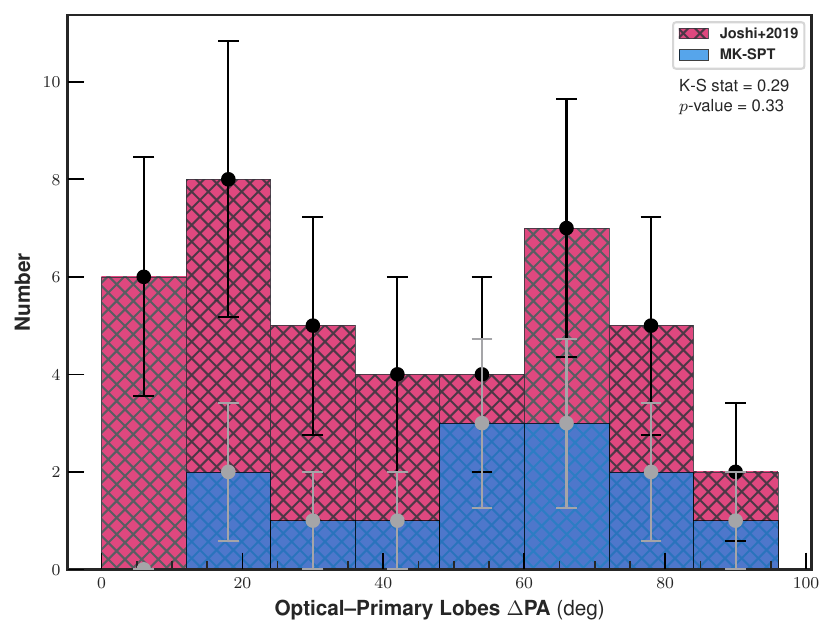}
    \end{subfigure}
    \hspace{1mm}
    \begin{subfigure}{0.95\columnwidth}
        \centering
        \includegraphics[width=\linewidth]{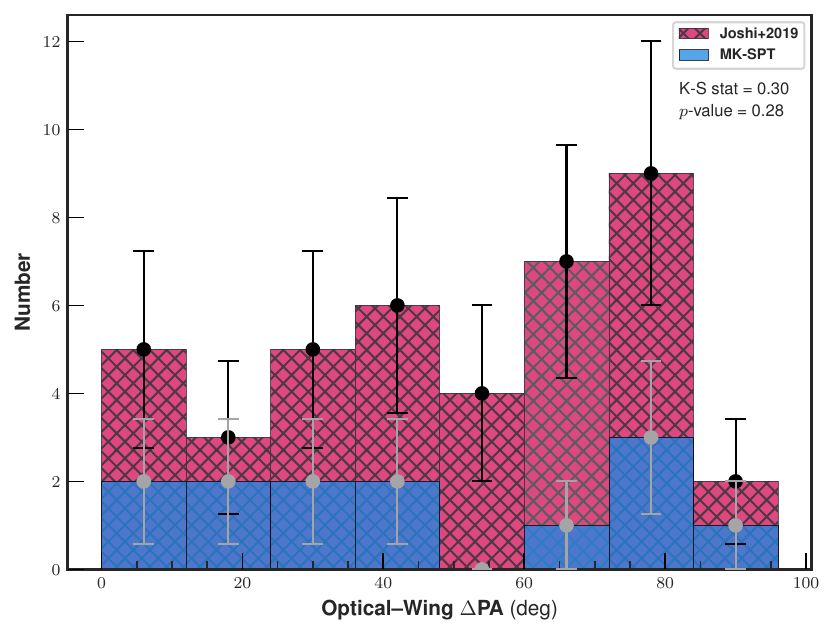}
    \end{subfigure}
    \caption{Distribution of the primary jet axis and wing position angle offset from the optical host galaxy major axis. The hatched, maroon bars are the data from \citet{Joshi2019} and the solid, blue ones are of the XRG candidates presented in this paper.}
    \label{fig:hist_pa}
\end{figure}

As mentioned in Section~\ref{XRG_sample}, our Sérsic fitting of DES \textit{r}-band optical images produced PA and ellipticities of the host galaxies. We also measured the PA of the primary lobes and wings of our candidates presented from edge to edge (to $3\sigma$ of the local rms noise), treating the axes as linear (Table~\ref{tab:optical} columns 4 and 5). To put these into context, we use the sample from Table~1 of \citet{Joshi2019}, treating them also as linear by averaging, for each source, the primary (quoted as active) PA, as most are almost collinear. The same was done for the secondary (quoted as passive) jets/wings. These results are shown in a histogram in Fig.~\ref{fig:hist_pa}. Poisson distribution errors are included for the histograms. Our results show no preferential alignment of the primary jets with the optical major axis, with $>\,70$~per cent of candidates having $\Delta$PA $>30$~deg and peaking around $65$~deg from the major axis. No clear correlations are visible with the wings and either of the optical host axes, as our data is fairly well-distributed among the different angular offsets. Using the Kolmogorov--Smirnov test for goodness of fit (K-S statistic and its $p$-value), we find $\textrm{K-S statistic} = 0.29, p\textrm{-value}=0.33$ for the optical--primary lobes $\Delta$PA, and $\textrm{K-S statistic} = 0.30, p\textrm{-value} = 0.28$ for the optical--wing $\Delta$PA. Based on these results, we fail to reject the null hypothesis -- the distributions are statistically consistent. This lack of correlation of the optical to primary lobes or wings alignment in our data compared to the literature then likely stems from our limited sample size.

\section{Discussion} \label{sec:xrg_discussion}

\subsection{The radio morphologies} \label{sec:radio_morphologies}

\noindent Our sample of fourteen bona fide XRG and XRG candidates shows various XRG morphologies, with secondary jets / wings manifested in unique ways. It appears that a single model for production of the X-shape cannot explain all observed radio morphologies, which is unsurprising for a small sample size such as this. However, the strength of the sample is the uniform selection and lower power. Based on geometries alone, the majority of our candidates' primary jets exhibit an \mbox{FR-II} morphology. This is an expected result, as most XRGs in the literature are shown to have FR-II primary jets. Considering giant radio galaxies (GRGs) as those with a primary jet axis of length $\gtrsim 700$~kpc, six of our candidates are thus GRGs, and all these have low wing-to-jet ratios (0.20 -- 0.57). The rest of the candidates have larger W/J ratios, with X--8 having the highest ratio (2.86). Five of the sources in our candidate list have discernable radio cores in the MeerKAT maps. Three of the fourteen sources in our sample exhibit a clear X-shape morphology and are thus deemed `bona fide', whereas the rest do not meet the criteria and are defined as candidates.

\hfill

Save for X--6 with $S_{1.4} = 26$~Jy, most of our candidates have lower flux densities ($\overline{S}_{1.4}=54.1$~mJy) when compared to the \citet{Cheung2009} ($\overline{S}_{1.4}=579$~mJy) and \citet{Yang2019} ($\overline{S}_{1.4}=96.7$~mJy) samples. This becomes apparent when viewed in context, as in Fig.~\ref{fig:xrg_lum_z},  it is clear that lower luminosity XRGs are made detectable with the combination of the use of lower observing frequencies, high sensitivity, and high dynamic range telescopes. Without this combination, the faint wings become challenging to identify in surveying exotic radio morphologies. Thus, one can postulate that XRGs may be more numerous but currently inaccessible to observations until they can be dedicated multi-wavelength (with emphasis on the lower frequencies) and longer observation time.

\subsection{Optical host effects on the source morphology} \label{sec:optical_effects}

\noindent We preface this sub-section by mentioning that while some have dual galaxies in the core region, no close binary SMBHs were found in the cores of the XRG candidates with the currently available optical data. In Fig.~\ref{fig:lum_abs_mag}, we show the distribution of our XRG candidates' radio powers with respect to their host galaxies' absolute \textit{r} magnitude. We find that our candidates have fainter absolute magnitudes and are in agreement with the results of the literature, particularly with the \citet{Cheung2009} sample. While the sample size precludes a robust statistical analysis, most candidates reside within FR-I regime of the Ledlow--Owen diagram. As noted earlier, most of our candidates present morphological FR-II primary jets (edge-brightened, $>0.5$ peak-to-peak over total jet length ratio). This result suggests potential tension with the literature-defined, radio power-based FR-I/FR-II divisions, which were derived from less sensitive, higher-frequency observations. Work by \citet{Mingo2019} cements this argument: Following their large sample study of 5,805 extended radio-loud AGN using the LOFAR Two-Metre Sky Survey (LoTSS), they found a significant population of FR-IIs with radio powers much lower than the canonical FR luminosity break and showed that radio luminosities alone are not an indicator of the FR class. \citet{Mingo2019} also demonstrated that hybrid morphologies (those with FR-I and FR-II morphologies on either side) and restarted candidates were present in large quantities in their sample. With XRGs long known to be near the FR luminosity break and having this hybrid morphology (such as the prototypical NGC~326, \citealp{Hardcastle2019}), the results of \citet{Mingo2019} are thus important when classifying XRGs. 

\hfill

In probing the optical host galaxy major axis position angles and comparing them with the observed radio morphology, we studied the distribution of the radio-optical PA offsets (Fig.~\ref{fig:hist_pa}). Our results do not appear consistent with those reported in the literature (e.g., \citealp{Capetti2002}, \citealp{Joshi2019}, \citealp{Giri2026}), with the offsets between the optical host major axis and the primary jets or wings showing a uniform distribution from parallel to perpendicular orientations. It is therefore difficult to draw overarching conclusions in regard to the optical host geometries.

\subsection{Spectral index profiles}

\noindent In general, the spectral indices of all the candidates show a behaviour that is to be expected from active jets. Active jets have a spectral index range of 0.6 to 1.0 in various regions of the jets, indicative of cooling electrons in optically thin synchrotron structures. Flattening of the spectral index is observed in the primary lobes, where reacceleration of the synchrotron plasma occurs. The steepening of $\alpha$ is seen in the secondary jets/wings, whose $\alpha$ ranges from 1.0 to 1.4, on average, which is to be expected for older plasma depleted of its high-energy electrons and having cooled off electrons. The wing tips are where the steepest $\alpha$ are seen, more so closer to the plasma at $3\sigma$ of the local rms noise. Sources with distinct radio cores present the flattest spectral indices, barely exceeding $\alpha \approx 0.5$, indicative of the youngest plasma in each radio map and where synchrotron self-absorption or free-free absorption is significant. The general classification of flat, steep, and inverted radio spectral slopes $\alpha$ is summarised by \citet{Zajacek2019}.

\subsection{Spectral age profiles}

\noindent The spectral ages mirror the spectral indices in each source in that they predict what the spectral index entails. Looking over the anomalous features explained in Section~\ref{sec:xrg_spectral_analysis}, the youngest plasma is seen in the radio cores (where they are clearly distinguishable), followed by the primary jets, with increasing age as it approaches the terminating lobes. The lobes themselves show younger ages in comparison to the jets as a consequence of synchrotron re-acceleration occurring in inflated, plasma-rich lobes often seen in hotspots, for example, in J0011+3217 \citep{Kumari2024} and NGC~326 \citep{Murgia2001}. Following that, the oldest plasma is then seen in the secondary jets, with the sharpest rise of spectral ages visible at the edges. 

\subsection{Favoured formation model}

\noindent The possible formation models were probed for with the use of the optical major axis to primary lobe and wing alignments (see Fig.~\ref{fig:hist_pa}) and the spectral index maps of each source (see Figures~\ref{fig:X1}--~\ref{fig:X14}). With regards to lack of correlation between optical minor axis and wing angles, and the K-S test showing that our data is from a similar distribution as that of \citet{Joshi2019}, there is an absence of sufficient evidence in whether the hydrodynamical backflow model is the predominant mechanism in which the XRGs in our sample are formed. This does not disqualify it as a formation mechanism, but rather that the linking to the model using the optical minor axis to wing alignment is not sufficient in our data.

\subsection{Scarcity of XRGs}

\noindent We have demonstrated that our sample of both bona fide and candidate XRGs consists of lower flux densities compared to the previously studied XRGs, where the secondary jets/wings are almost always an order of magnitude lower compared to the primary lobes in flux density. In the 100~deg$^2$ field of the MeerKAT--SPT survey, if all of our candidates are classified as XRGs, then this would imply that XRGs contribute $4.1$~per cent of extended radio sources in the field. This is within the 3--10~per cent range seen in previous studies \citep{Leahy1984, LeahyandParma1992, Joshi2019}. As we explained in Section~\ref{sec:radio_morphologies}, systematic sub-GHz investigations and high-dynamic range imaging of these exotic radio sources are needed, as the faint wings require deep images to have a visible contrast to the background. The large-scale faint extensions of wings of the prototypical XRG, NGC~326, were long invisible in 1--14~GHz VLA maps \citep{Murgia2001} before the 13~arcmin extension of the northern wing became visible to the 144~MHz LOFAR observation \citep{Hardcastle2019}; therefore, there may be currently regular extended radio sources whose wings are hidden from us either masked by insufficient dynamic range, sensitivity, or angular resolution, which translates to a difficult to quantify selection effort.

\section{Conclusions} \label{sec:xrg_conclusion}

In this work, we presented XRG candidates with a wide redshift range ($z = 0.0963 -1.883$) in the relatively under-explored southern radio sky, in the MeerKAT--SPT 100~deg$^2$ survey at UHF band. We explored their radio morphologies, host galaxy properties, and radio spectral characteristics. Despite the limited sample size, the high sensitivity, low observing frequency, uniformity, and image fidelity of MeerKAT enable the detection of faint secondary jet structures that are essential for identifying and interpreting X-shaped morphologies.

The radio morphological diversity observed among the candidates indicates that no single formation mechanism can account for all XRGs. Most sources exhibit FR-II–type primary jets, consistent with previous studies, while the presence of both low and high wing-to-jet ratios suggests that the primary jet pair size alone does not determine the extent of wing development. These results may point to a combination of jet dynamics, environmental influences, and possible reorientation or restarting processes in shaping XRG morphologies.

The mean lower flux densities of the sources when compared to the literature samples highlight the strong observational bias against detecting XRGs in shallower or higher-frequency surveys, implying that the true XRG population may be underestimated. The lower luminosity XRGs we found continue on a trend first seen with \citet{Yang2019} candidates having slightly lower luminosities compared to the preceding \citet{Cheung2009} sample. Optical host galaxy properties place the sources near the traditional FR luminosity divide, reinforcing the view that radio power alone is insufficient for FR classification. No clear correlation is found between radio–optical position angle offsets and host galaxy ellipticity. We re-iterate that this result is strongly subject to the small size of the candidates; however, at the same time we have selected them with uniform sensitivity and image quality over a defined area.

The spectral index analysis showed expected behaviour of twin jet radio-loud AGNs in the primary jets of the candidate XRGs, and expected, steeper slopes in the wings of said candidates. 

This work demonstrates that deep, low-frequency radio observations are crucial for revealing the full population and complexity of X-shaped radio galaxies, and that XRGs represent a heterogeneous class shaped by a range of physical processes. Additionally, the results of this study expand existing XRG catalogues by contributing a low flux density sample characterised by unconventional jet-host galaxy alignments and atypical wing-to-jet ratios. Populating this previously under-explored parameter space allows for a more comprehensive comparison with historical, higher flux density samples, thereby providing a more representative baseline for statistical and morphological studies of these exotic sources.

\hfill

\section*{Acknowledgements}

William Rasakanya (WR) and Roger Paul Deane (RPD) acknowledge the financial support of the South African Radio Astronomy Observatory (SARAO), which is a facility of the National Research Foundation (NRF), an agency of the Department of Science, Technology and Innovation (DSTI). WR and RPD's research is funded by the South African Research Chairs Initiative of the DSTI/NRF (Grant ID 77948). Manuel Aravena (MA) is supported by FONDECYT grant number 1252054, and gratefully acknowledges support from ANID Basal Project FB210003,  ANID MILENIO NCN2024\_112 and ANID + Vinculaci\'on Internacional + FOVI250261.
The MeerKAT telescope is operated by SARAO, a facility of the National Research Foundation (NRF), which is an agency under the Department of Science, Technology and Innovation (DSTI). We also express our gratitude to the SARAO science commissioning and operations team for their assistance. We also acknowledge the use of the ilifu cloud computing facility (\url{www.ilifu.ac.za}), a partnership between the University of Cape Town, the University of the Western Cape, Stellenbosch University, Sol Plaatje University, and the Cape Peninsula University of Technology. The ilifu facility is supported by contributions from the Inter-University Institute for Data Intensive Astronomy (IDIA), a partnership between the University of Cape Town, the University of Pretoria, and the University of the Western Cape; the Computational Biology division at UCT; and the Data Intensive Research Initiative of South Africa (DIRISA). \\\
Additionally, this work made use of the CARTA (Cube Analysis and Rendering Tool for Astronomy) software (DOI: \url{10.5281/zenodo.3377984} – \url{https://cartavis.github.io})

\section*{Data Availability}

The MeerKAT raw data used in this study are publicly available (Project IDs SCI-20220822-JV-02 and SCI-20230907-JV-01) in accordance with the South African Radio Astronomy Observatory data release policy, while calibrated and advanced data products are available upon reasonable request.

\bsp	

\bibliographystyle{mnras}
\bibliography{references} 

\appendix
\section{XRG figures} 

\noindent The bona fide XRG and XRG candidates listed in Table~\ref{tab:X-list} are shown here in this section. For each XRG, we show the DES \textit{r}-band, MeerKAT 816~MHz, radio spectral index, and spectral age maps, with the MeerKAT 816~MHz contours overlaid.

\renewcommand{\thefigure}{A\arabic{figure}}
\renewcommand{\thetable}{A\arabic{table}}
\setcounter{figure}{0}

\renewcommand{\thefigure}{\thesection\arabic{figure}}
\renewcommand{\thetable}{\thesection\arabic{table}}

\begin{figure*}
\centering
\begin{minipage}{0.48\textwidth}
    \centering
    \includegraphics[width=\linewidth]{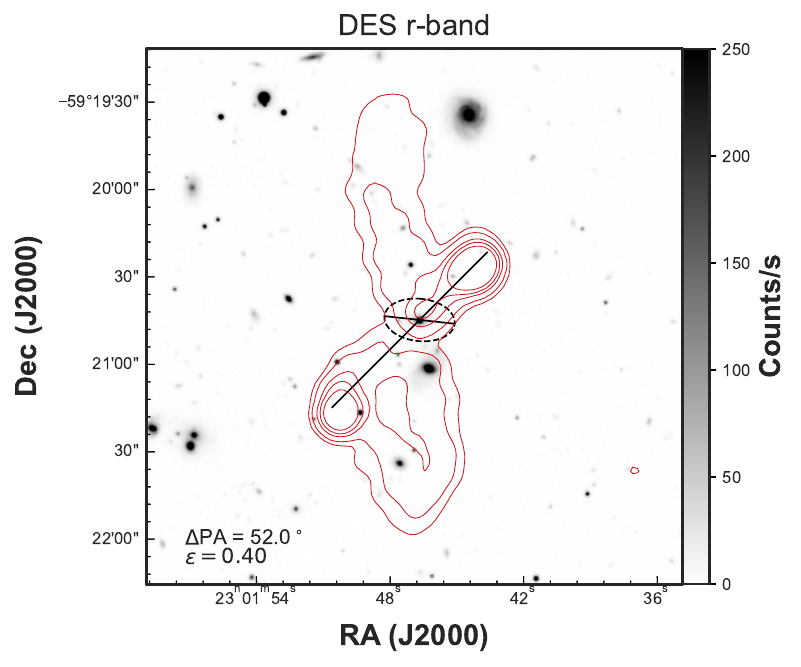}
     
\end{minipage}\hfill
\begin{minipage}{0.48\textwidth}
    \centering
    \includegraphics[width=\linewidth]{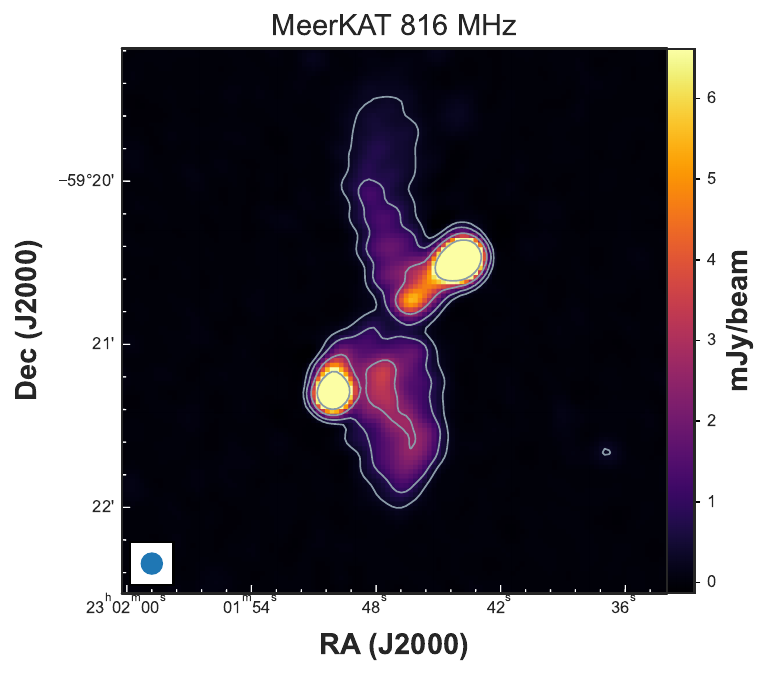}
     
\end{minipage}
\vspace{0.5cm}
\begin{minipage}{0.48\textwidth}
    \centering
    \includegraphics[width=\linewidth]{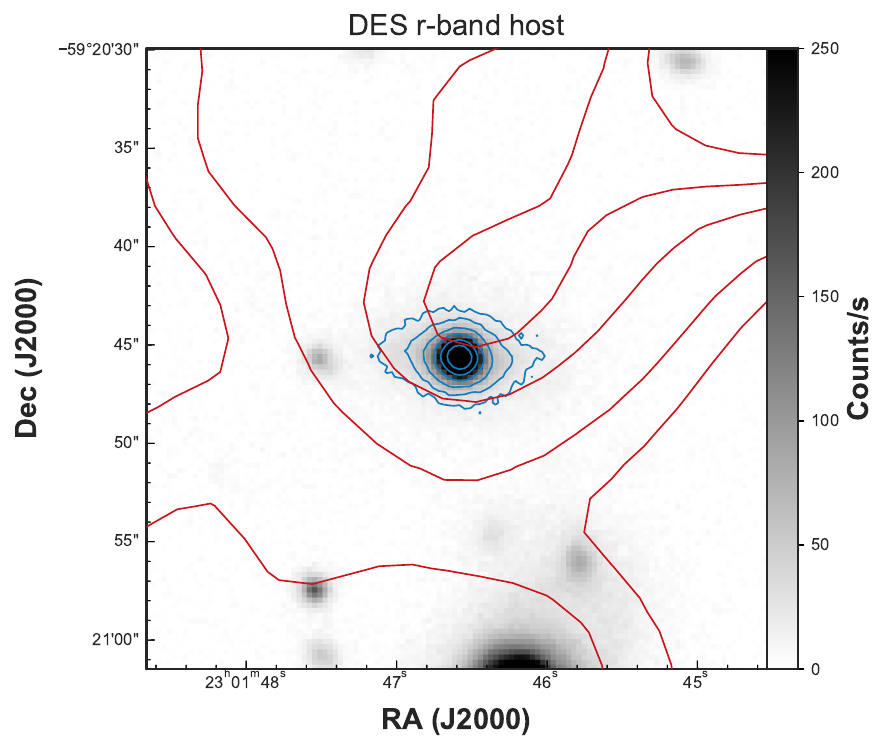}
     
\end{minipage}\hfill
\begin{minipage}{0.48\textwidth}
    \centering
    \includegraphics[width=\linewidth]{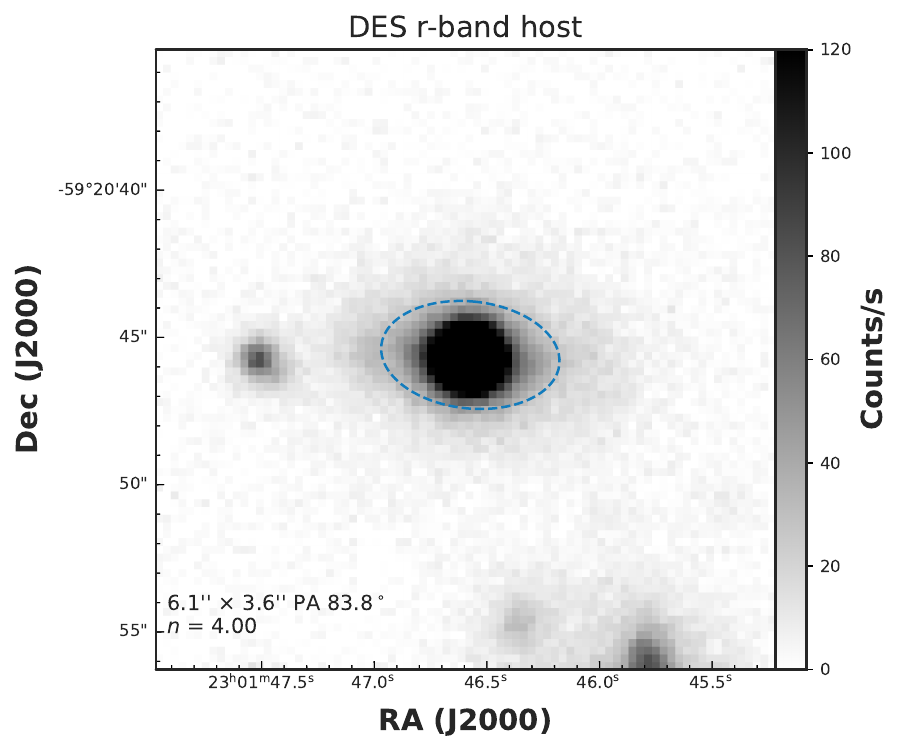}
     
\end{minipage}
\vspace{0.5cm}
\begin{minipage}{0.48\textwidth}
    \centering
    \includegraphics[width=\linewidth]{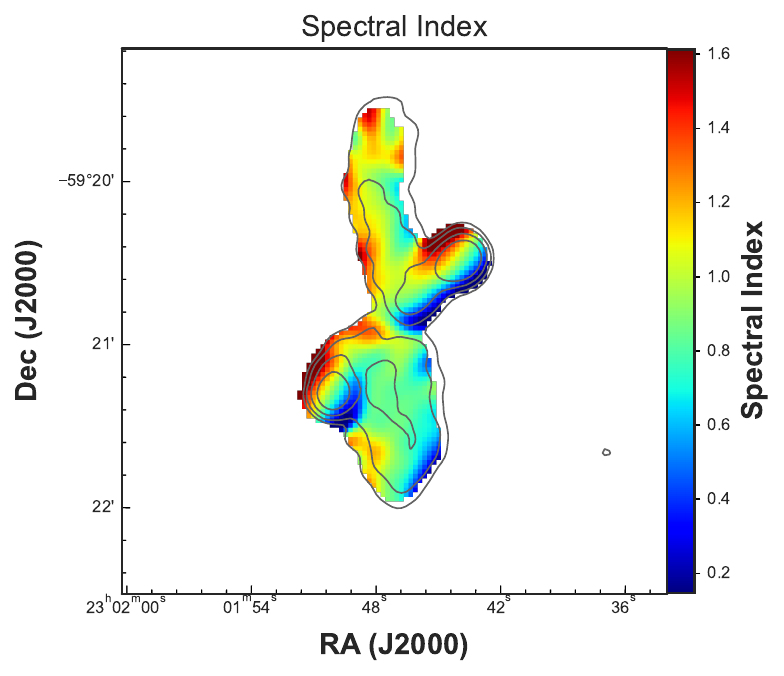}
     
\end{minipage}
\begin{minipage}{0.48\textwidth}
    \centering
    \includegraphics[width=\linewidth]{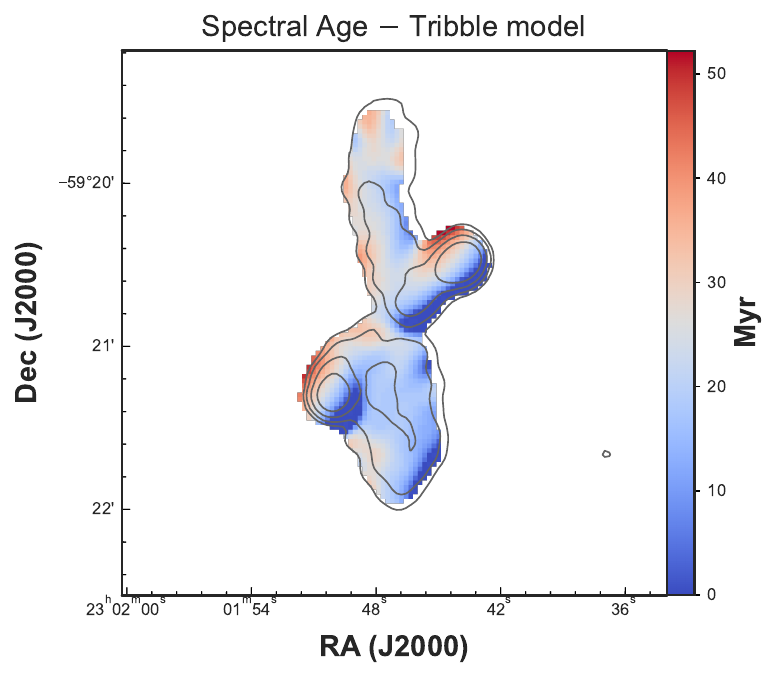}
\end{minipage}
\caption{\textbf{J2301$-$5920} (X--1). The grey and red MeerKAT 816~MHz contours shown on the DES \textit{r}-band, MeerKAT, spectral index and spectral age maps are drawn at levels 0.10~mJy~beam$^{-1}$ $\times$ $3^1, 3^2, 3^3$ and $3^4$. The $8.3$~arcsec~$\times \: 8.3$~arcsec synthesised beam is shown in the lower-left corner of the radio image. The blue DES optical host contours are drawn at $2.3$ counts s$^{-1}$ $\times$ $2^3, 2^4, .., 2^8$.}
\label{fig:X1}
\end{figure*}

\begin{figure*}
\centering
\begin{minipage}{0.48\textwidth}
    \centering
    \includegraphics[width=\linewidth]{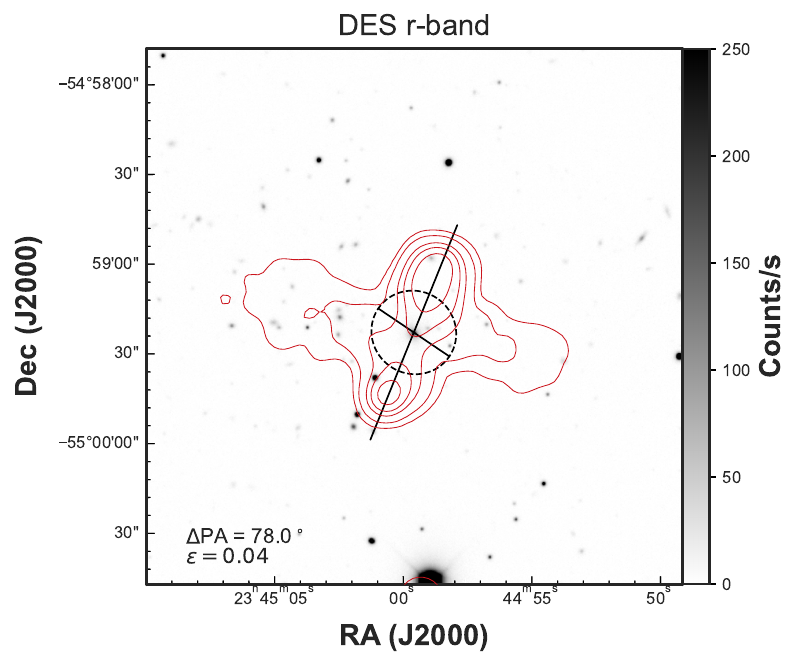}
     
\end{minipage}\hfill
\begin{minipage}{0.48\textwidth}
    \centering
    \includegraphics[width=\linewidth]{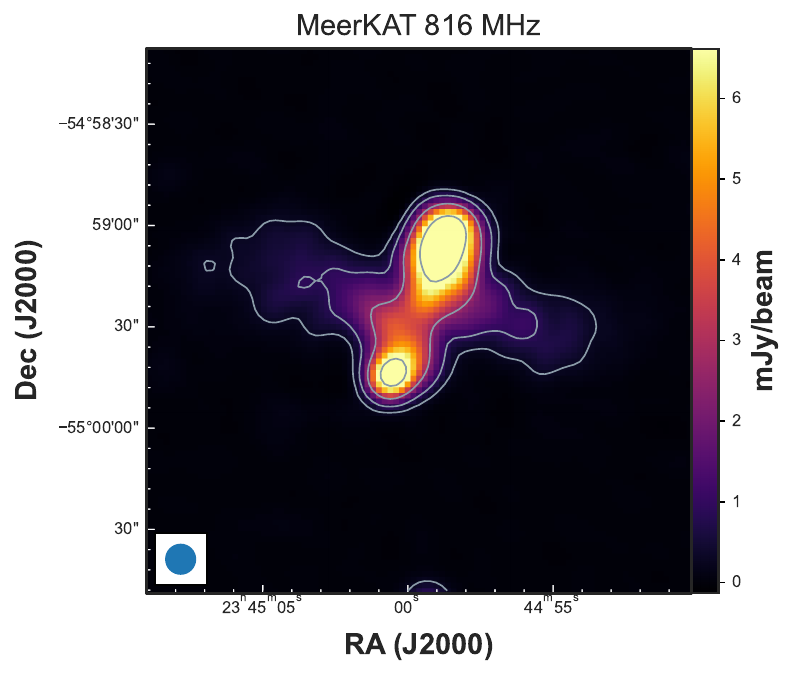}
     
\end{minipage}
\vspace{0.5cm}
\begin{minipage}{0.48\textwidth}
    \centering
    \includegraphics[width=\linewidth]{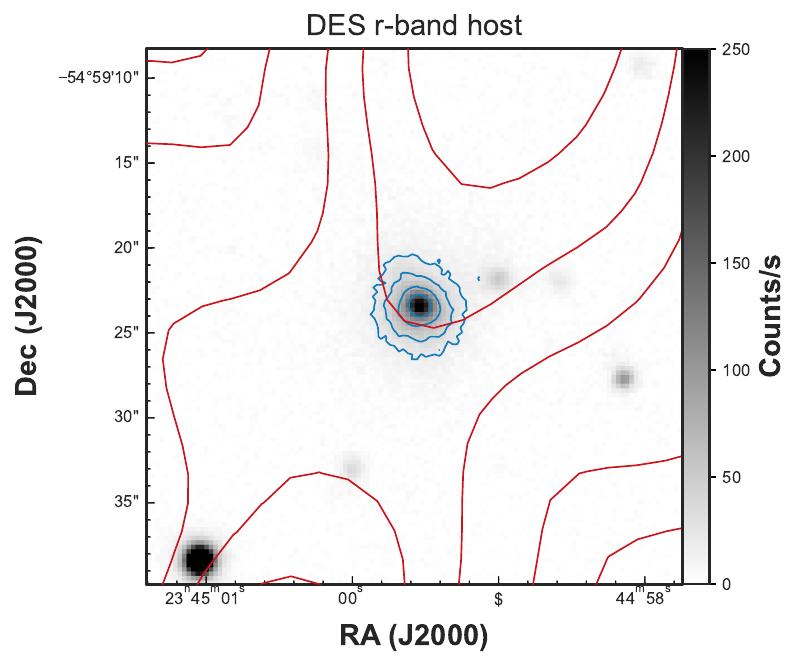}
     
\end{minipage}\hfill
\begin{minipage}{0.48\textwidth}
    \centering
    \includegraphics[width=\linewidth]{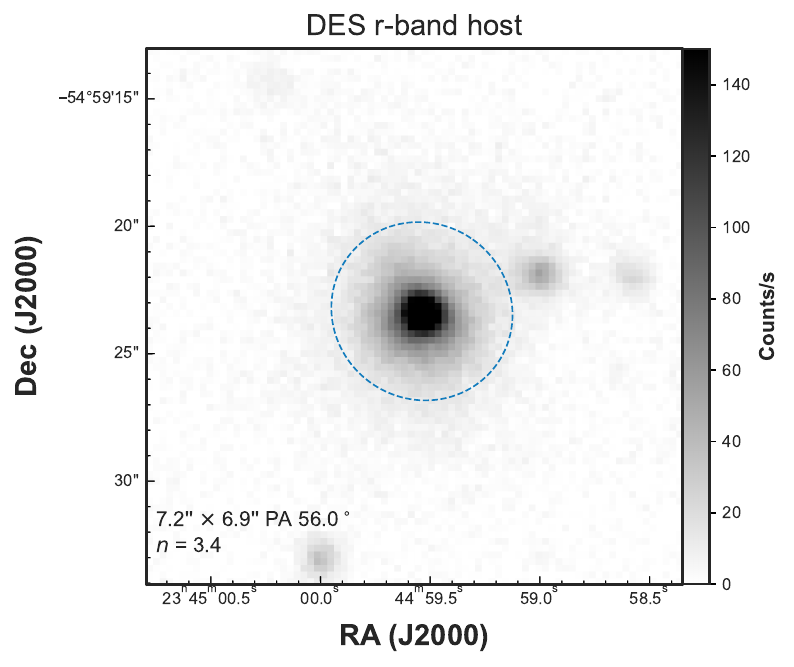}
     
\end{minipage}
\vspace{0.5cm}
\begin{minipage}{0.48\textwidth}
    \centering
    \includegraphics[width=\linewidth]{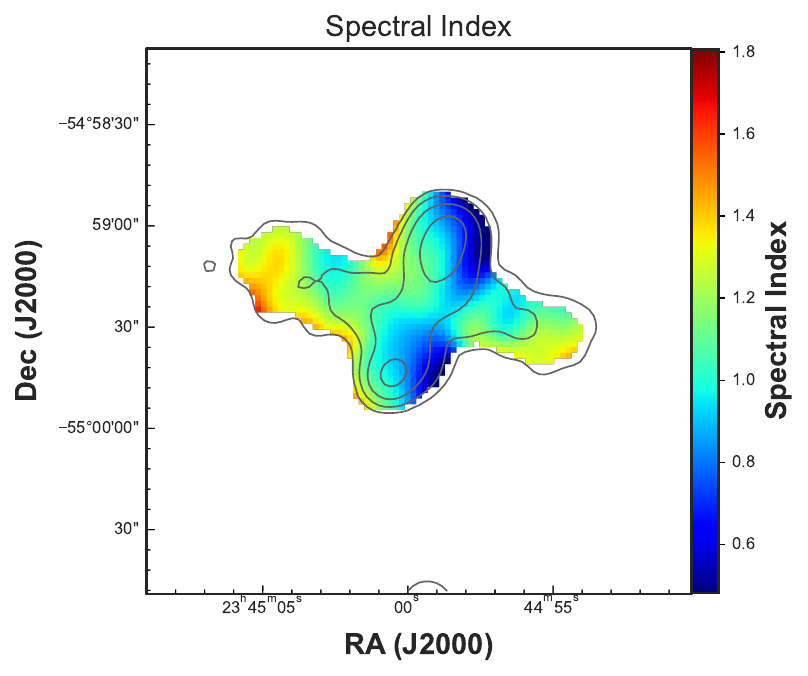}
     
\end{minipage}
\begin{minipage}{0.48\textwidth}
    \centering
    \includegraphics[width=\linewidth]{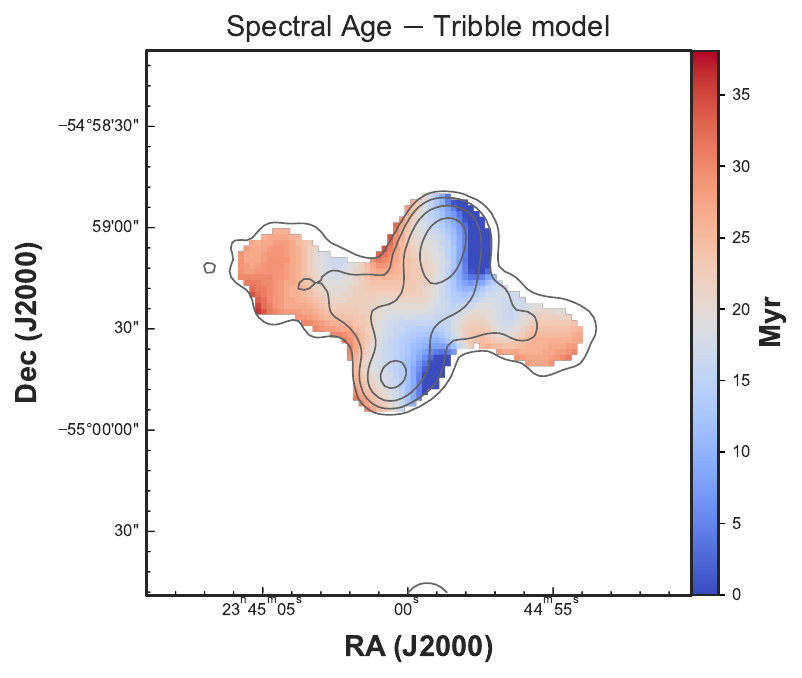}
\end{minipage}
\caption{\textbf{J2345$-$5459} (X--2). The grey and red MeerKAT 816~MHz contours shown on the DES \textit{r}-band, MeerKAT, spectral index and spectral age maps are drawn at levels 0.10~mJy~beam$^{-1}$ $\times$ $3^1, 3^2, 3^3$ and $3^4$. The $9.2$~arcsec~$\times \: 9.2$~arcsec synthesised beam is shown in the lower-left corner of the radio image. The blue DES optical host contours are drawn at $2.4$ counts s$^{-1}$ $\times$ $2^3, 2^4, .., 2^8$.}
\label{fig:X2}
\end{figure*}

\begin{figure*}
\centering
\begin{minipage}{0.48\textwidth}
    \centering
    \includegraphics[width=\linewidth]{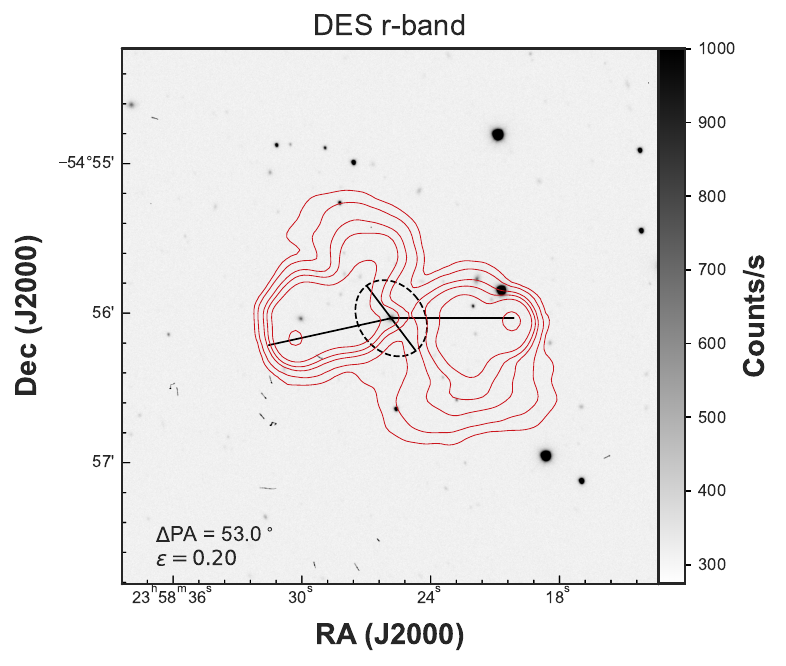}
     
\end{minipage}\hfill
\begin{minipage}{0.48\textwidth}
    \centering
    \includegraphics[width=\linewidth]{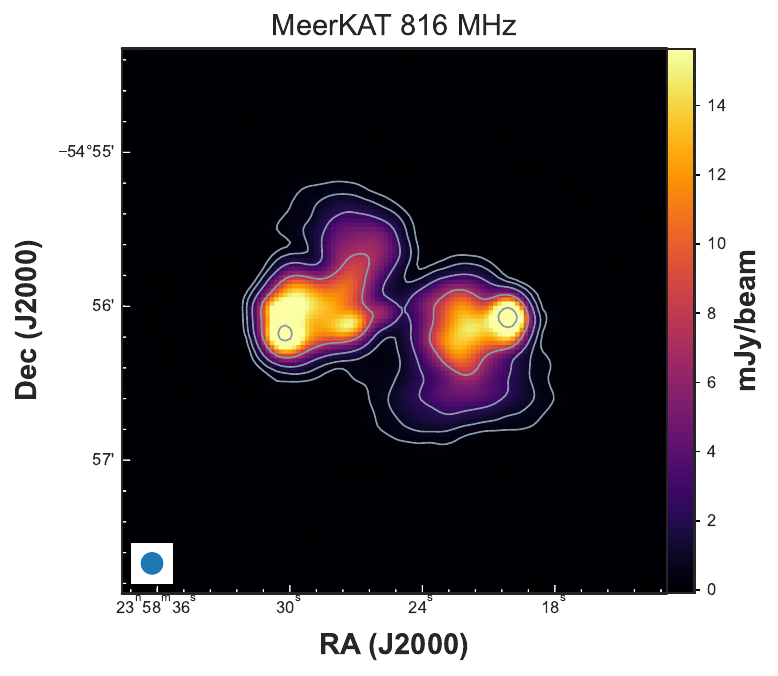}
     
\end{minipage}
\vspace{0.5cm}
\begin{minipage}{0.48\textwidth}
    \centering
    \includegraphics[width=\linewidth]{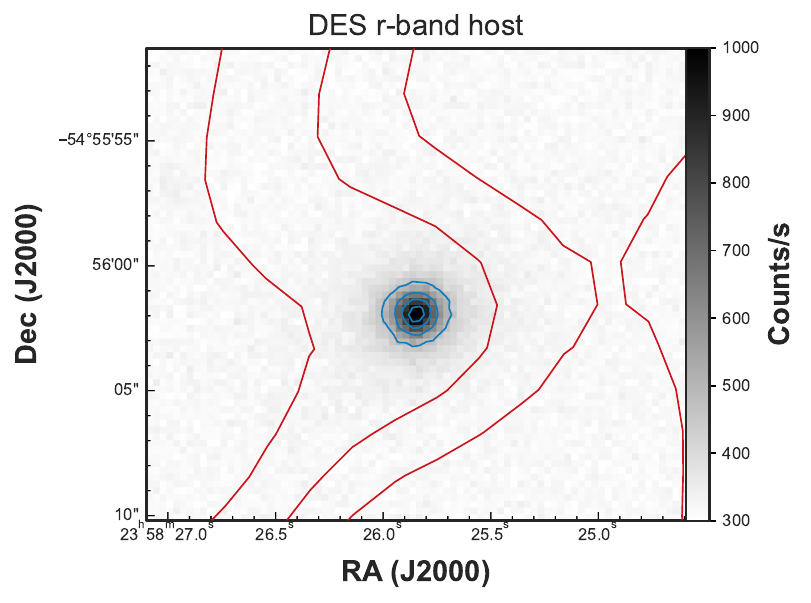}
     
\end{minipage}\hfill
\begin{minipage}{0.48\textwidth}
    \centering
    \includegraphics[width=\linewidth]{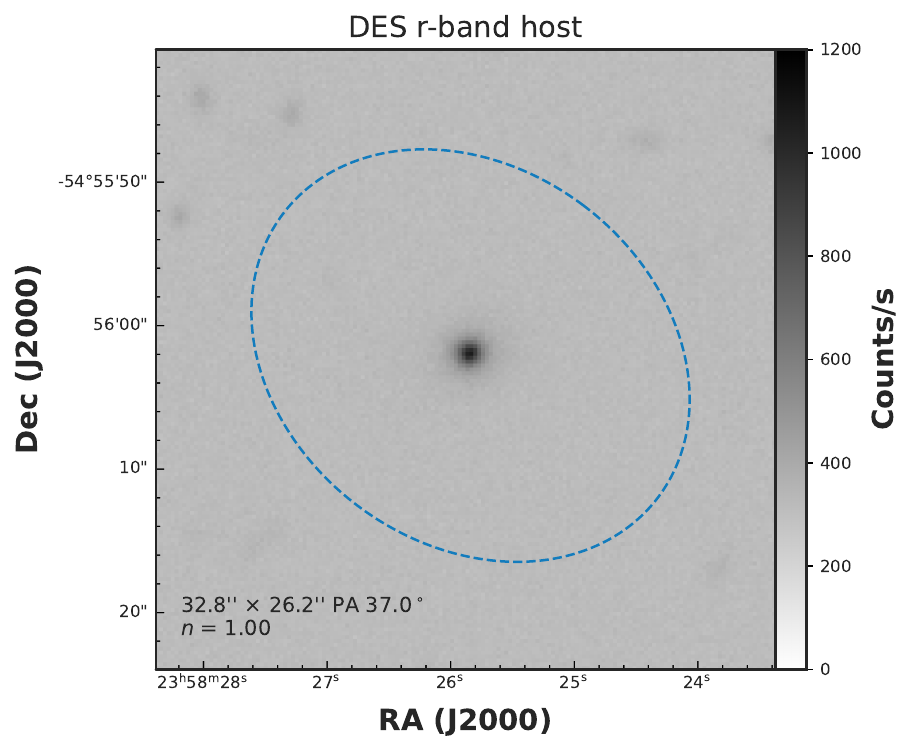}
     
\end{minipage}
\vspace{0.5cm}
\begin{minipage}{0.48\textwidth}
    \centering
    \includegraphics[width=\linewidth]{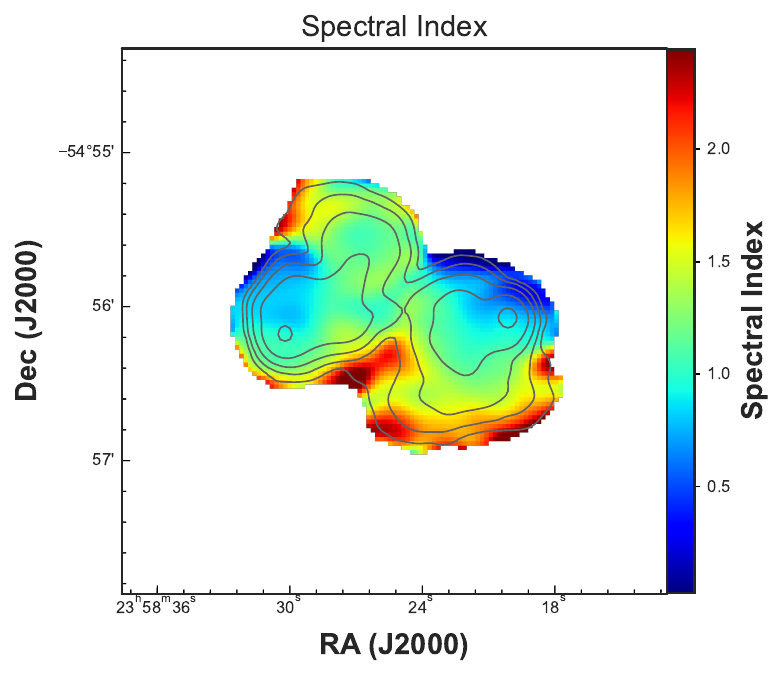}
     
\end{minipage}
\begin{minipage}{0.48\textwidth}
    \centering
    \includegraphics[width=\linewidth]{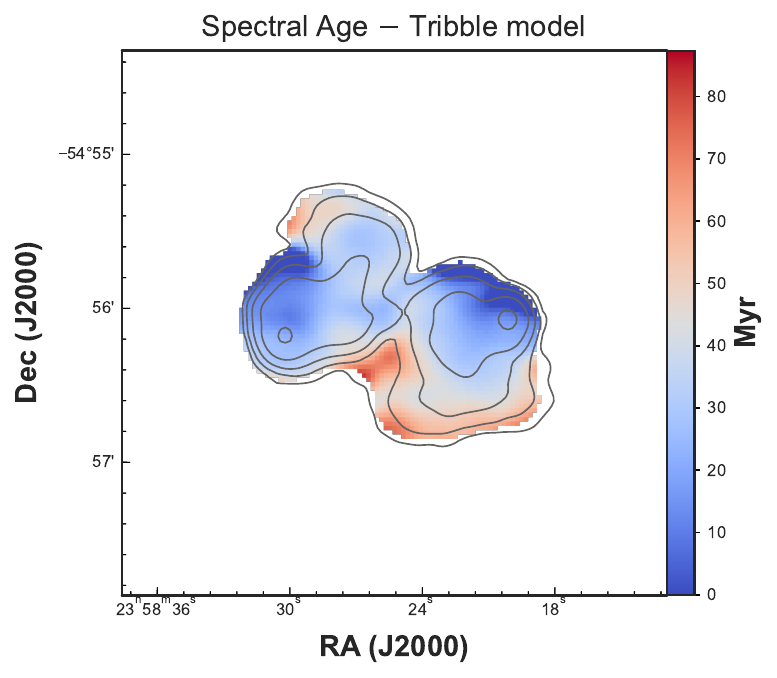}
\end{minipage}
\caption{\textbf{J2358$-$5456} (X--3). The grey and red MeerKAT 816~MHz contours shown on the DES \textit{r}-band, MeerKAT, spectral index and spectral age maps are drawn at levels 0.10~mJy~beam$^{-1}$ $\times$ $3^1, 3^2, 3^3, 3^4$ and $3^5$. The $9.0$~arcsec~$\times \:9.0$~arcsec synthesised beam is shown in the lower-left corner of the radio image. The blue DES optical host contours are drawn at $159$ counts s$^{-1}$ $\times$ $3, 4, 5$ and $6$.}
\label{fig:X3}
\end{figure*}

\begin{figure*}
\centering
\begin{minipage}{0.48\textwidth}
    \centering
    \includegraphics[width=\linewidth]{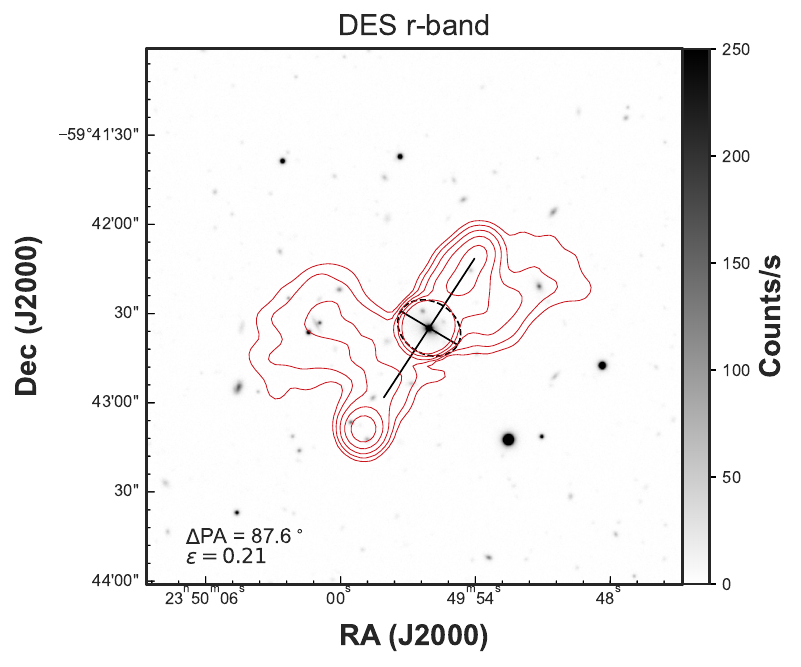}
    
\end{minipage}\hfill
\begin{minipage}{0.48\textwidth}
    \centering
    \includegraphics[width=\linewidth]{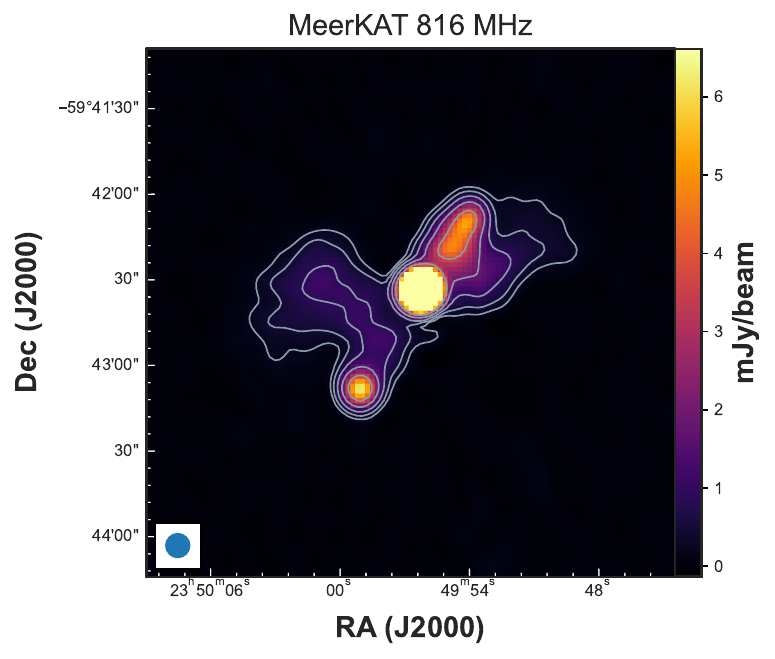}
     
\end{minipage}
\vspace{0.5cm}
\begin{minipage}{0.48\textwidth}
    \centering
    \includegraphics[width=\linewidth]{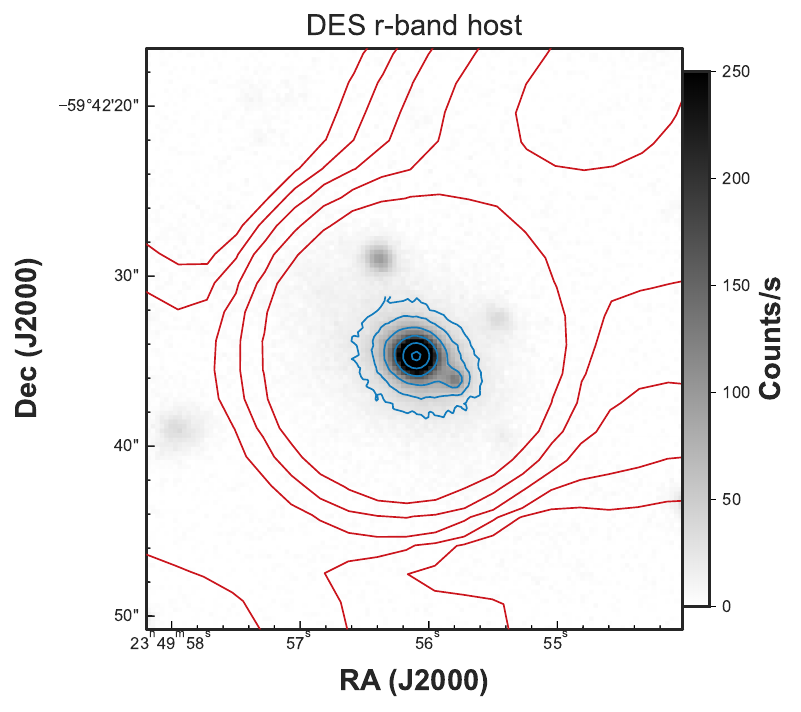}
     
\end{minipage}\hfill
\begin{minipage}{0.48\textwidth}
    \centering
    \includegraphics[width=\linewidth]{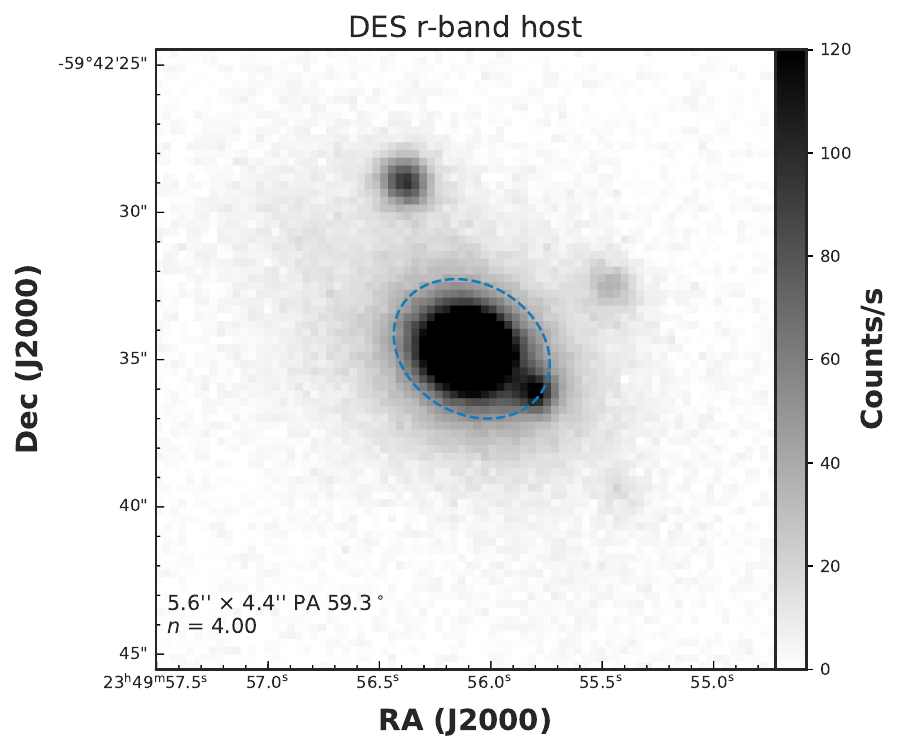}
     
\end{minipage}
\vspace{0.5cm}
\begin{minipage}{0.48\textwidth}
    \centering
    \includegraphics[width=\linewidth]{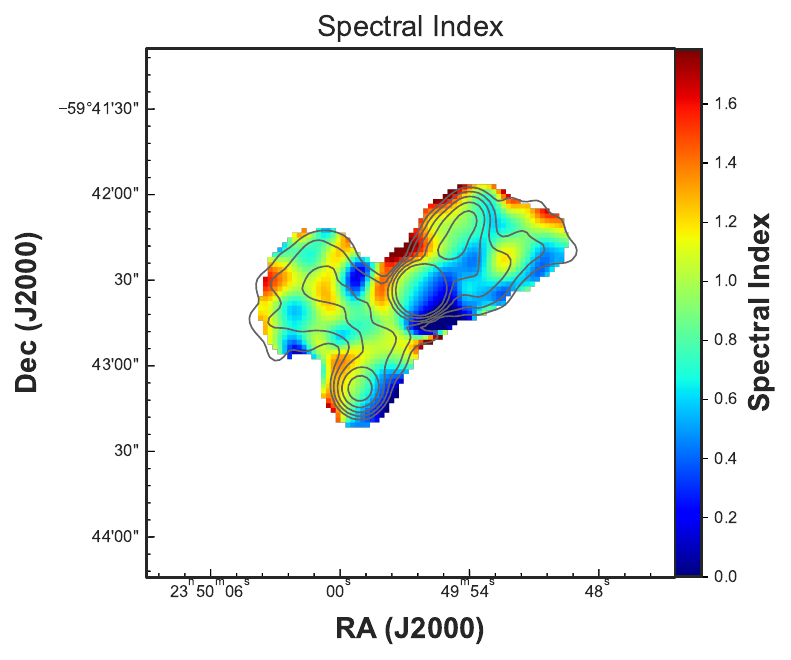}
     
\end{minipage}
\begin{minipage}{0.48\textwidth}
    \centering
    \includegraphics[width=\linewidth]{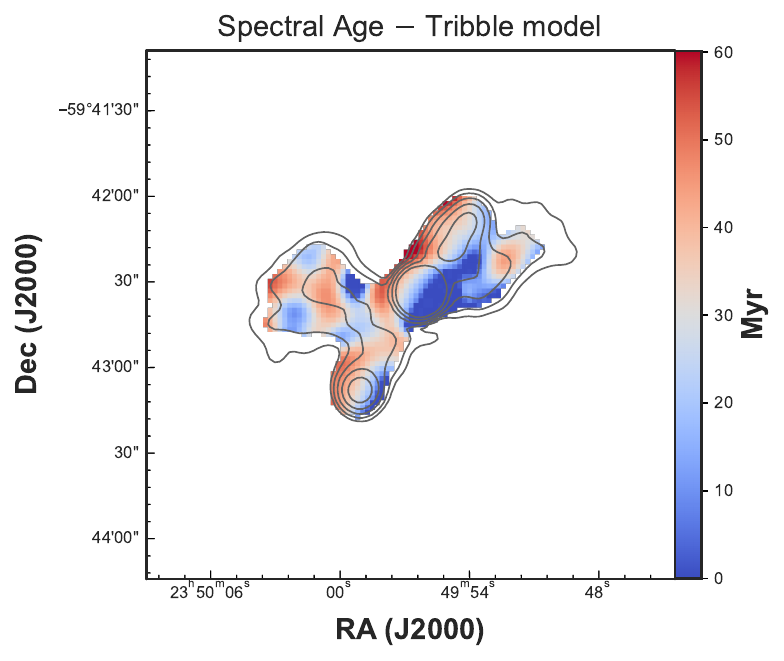}
\end{minipage}
\caption{\textbf{J2350$-$5942} (X--4). The grey and red MeerKAT 816~MHz contours shown on the DES \textit{r}-band, MeerKAT, spectral index and spectral age maps are drawn at levels 0.12~mJy~beam$^{-1}$ $\times$ $2^1, 2^2, 2^3, 2^4$ and $2^5$. The $9.0$~arcsec~$\times \:9.0$~arcsec synthesised beam is shown in the lower-left corner of the radio image. The blue DES optical host contours are drawn at $2.8$ counts s$^{-1}$ $\times$ $2^3, 2^4, .., 2^8$.}
\label{fig:X4}
\end{figure*}

\begin{figure*}
\centering
\begin{minipage}{0.48\textwidth}
    \centering
    \includegraphics[width=\linewidth]{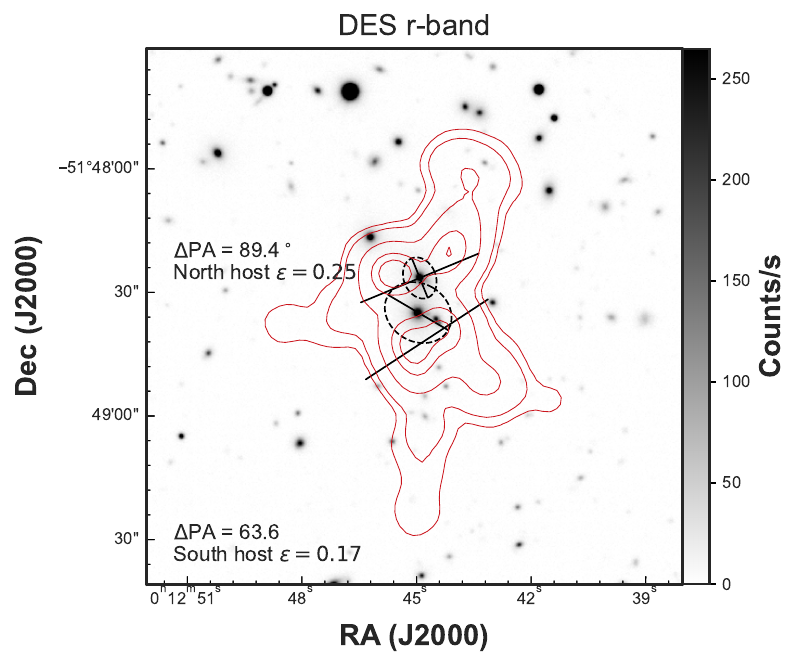}
     
\end{minipage}\hfill
\begin{minipage}{0.48\textwidth}
    \centering
    \includegraphics[width=\linewidth]{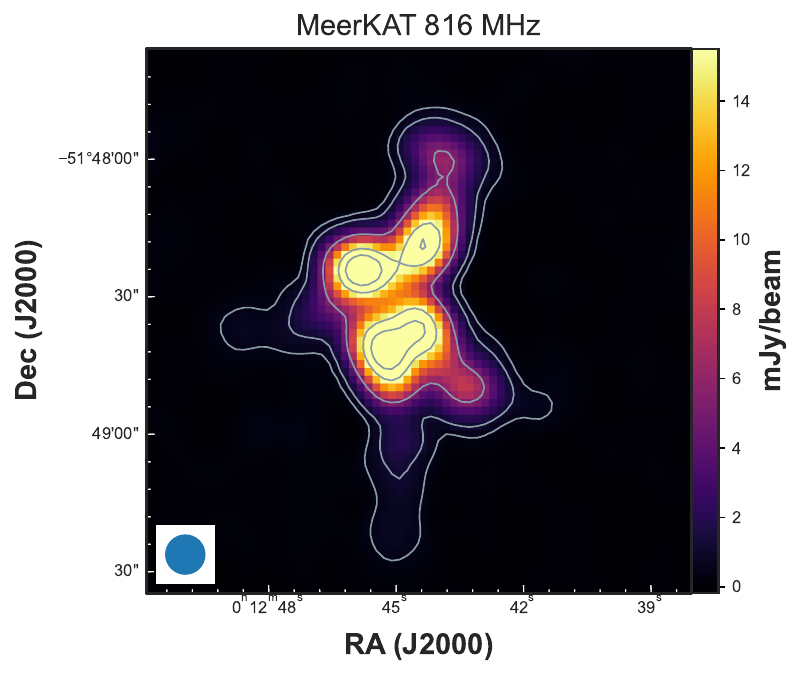}
     
\end{minipage}
\vspace{0.5cm}
\begin{minipage}{0.48\textwidth}
    \centering
    \includegraphics[width=\linewidth]{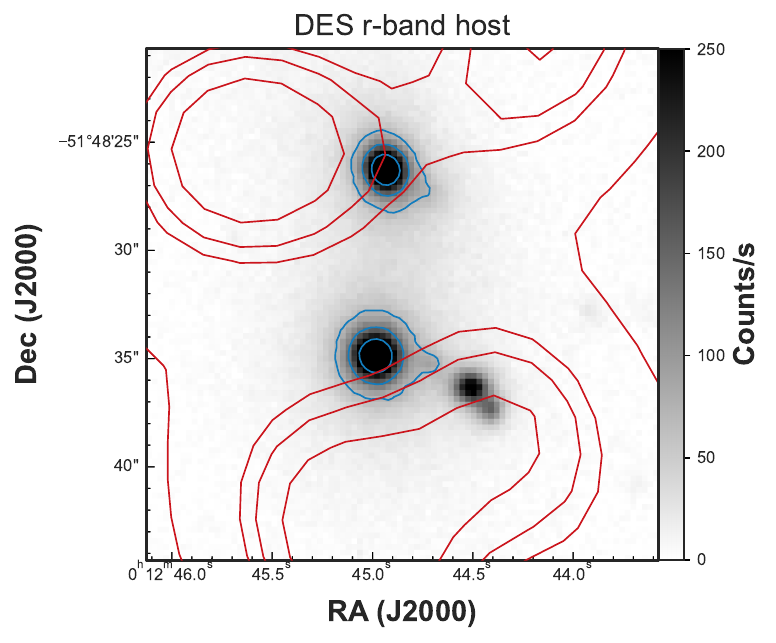}
     
\end{minipage}\hfill
\begin{minipage}{0.48\textwidth}
    \centering
    \includegraphics[width=\linewidth]{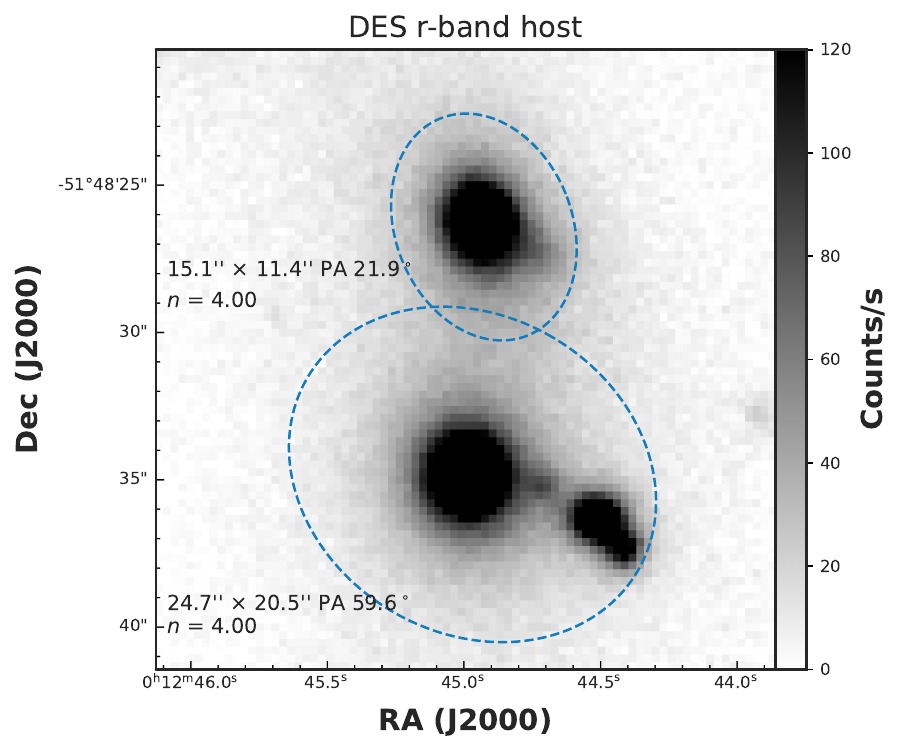}
     
\end{minipage}
\vspace{0.5cm}
\begin{minipage}{0.48\textwidth}
    \centering
    \includegraphics[width=\linewidth]{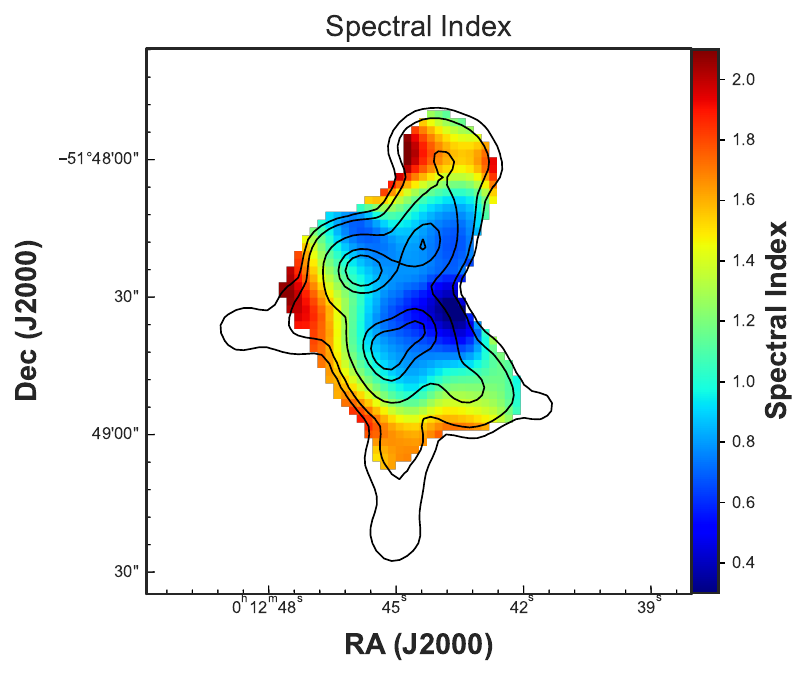}
     
\end{minipage}
\begin{minipage}{0.48\textwidth}
    \centering
    \includegraphics[width=\linewidth]{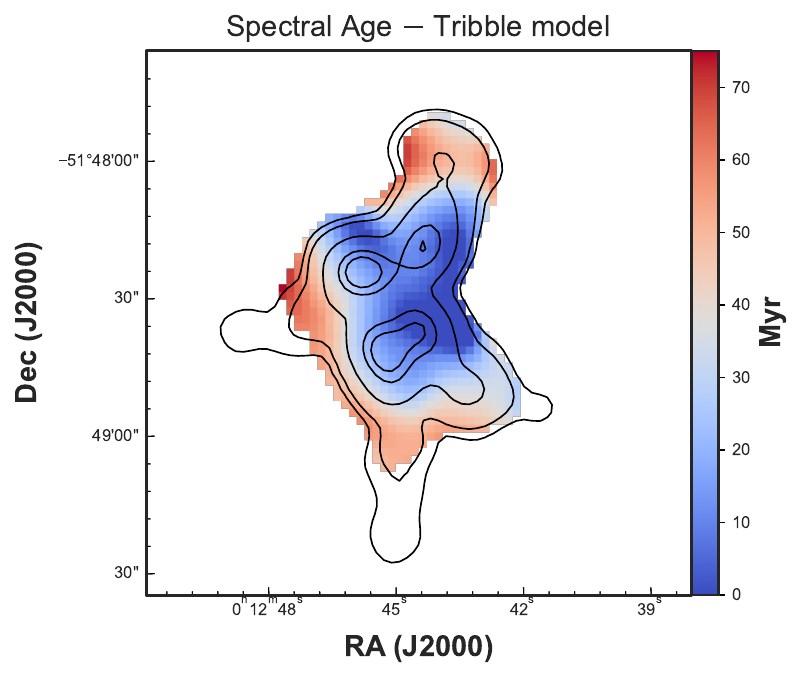}
\end{minipage}
\caption{\textbf{J0012$-$5148} (X--5). The grey and red MeerKAT 816~MHz contours shown on the DES \textit{r}-band, MeerKAT, spectral index and spectral age maps are drawn at levels 0.04~mJy~beam$^{-1}$ $\times$ $10, 25, 125, 375$ and $3525$. The $9.0$~arcsec~$\times \:9.0$~arcsec synthesised beam is shown in the lower-left corner of the radio image. The blue DES optical host contours are drawn at $2.2$ counts s$^{-1}$ $\times$ $2^4, 2^5, .., 2^8$.}
\label{fig:X5}
\end{figure*}

\begin{figure*}
\centering
\begin{minipage}{0.48\textwidth}
    \centering
    \includegraphics[width=\linewidth]{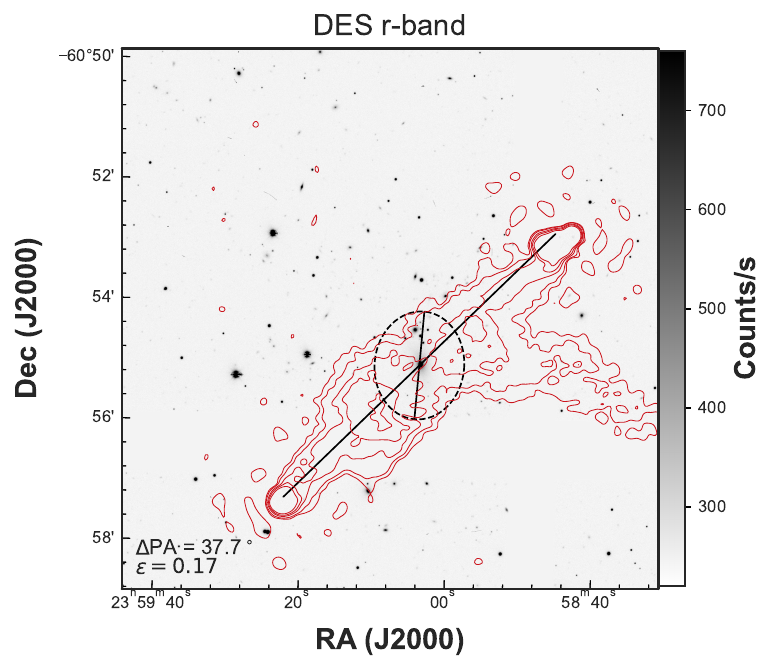}
     
\end{minipage}\hfill
\begin{minipage}{0.48\textwidth}
    \centering
    \includegraphics[width=\linewidth]{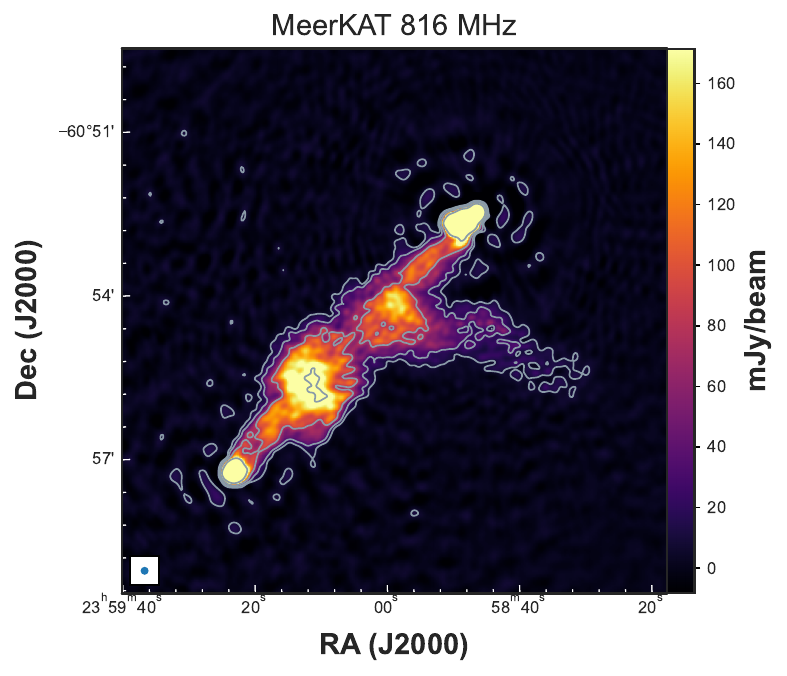}
     
\end{minipage}
\vspace{0.5cm}
\begin{minipage}{0.48\textwidth}
    \centering
    \includegraphics[width=\linewidth]{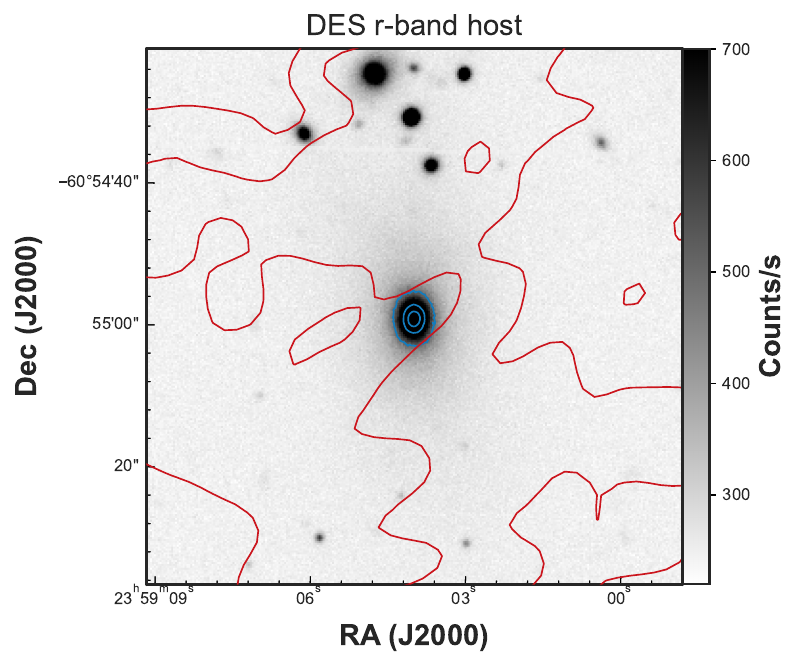}
     
\end{minipage}\hfill
\begin{minipage}{0.48\textwidth}
    \centering
    \includegraphics[width=\linewidth]{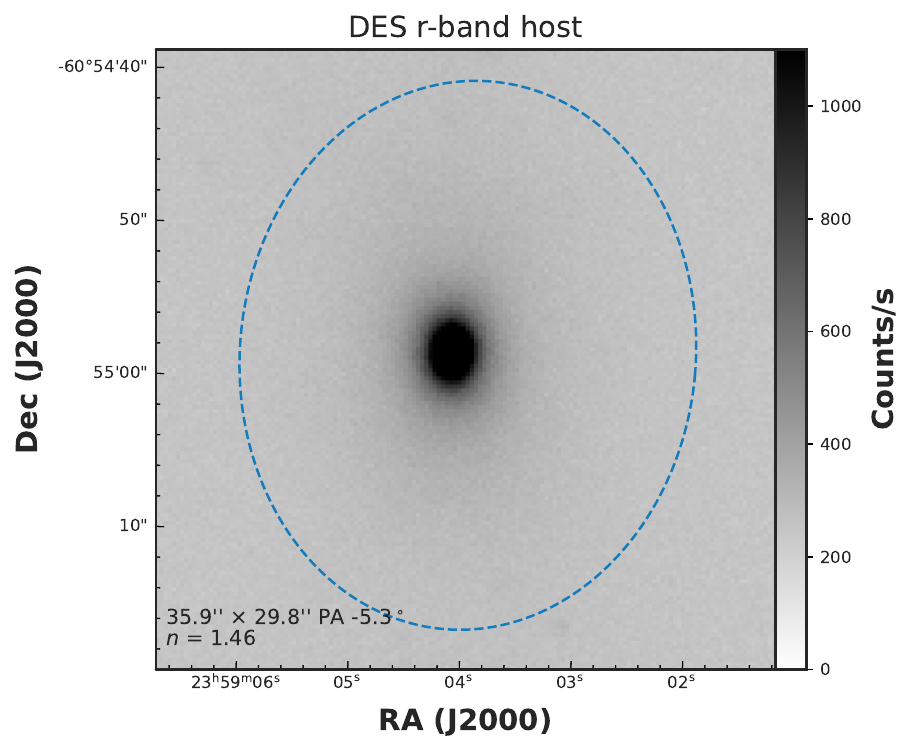}
     
\end{minipage}
\vspace{0.5cm}
\begin{minipage}{0.48\textwidth}
    \centering
    \includegraphics[width=\linewidth]{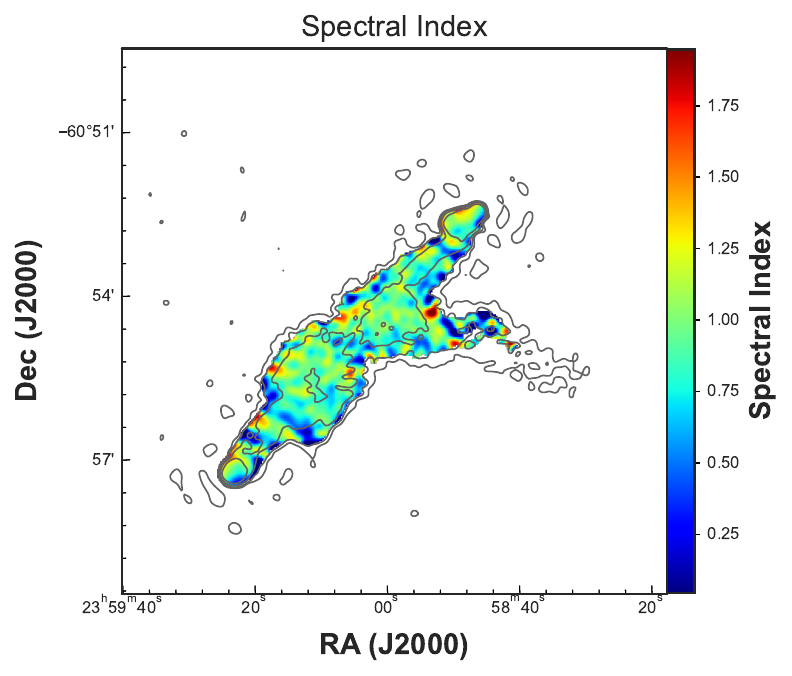}
     
\end{minipage}
\begin{minipage}{0.48\textwidth}
    \centering
    \includegraphics[width=\linewidth]{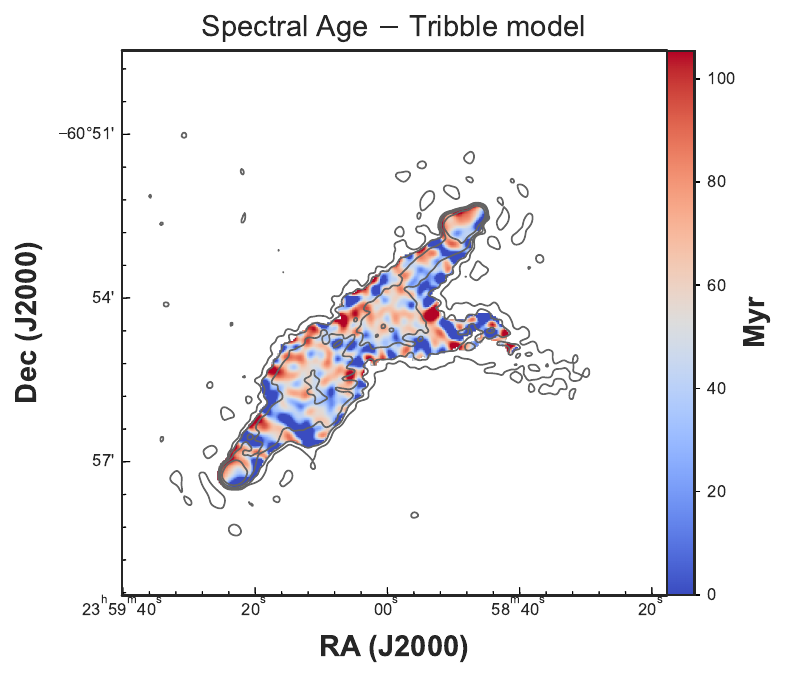}
\end{minipage}
\caption{\textbf{J2359$-$6055} (X--6). The grey and red MeerKAT 816~MHz contours shown on the DES \textit{r}-band, MeerKAT, spectral index and spectral age maps are drawn at levels 3.0~mJy~beam$^{-1}$ $\times$ $3^1, 3^2, 3^3$ and $3^4$. The $9.0$~arcsec~$\times \:9.0$~arcsec synthesised beam is shown in the lower-left corner of the radio image. The blue DES optical host contours are drawn at $2.5$ counts s$^{-1}$ $\times$ $2^2, 2^3, .., 2^8$.}
\label{fig:X6}
\end{figure*}

\begin{figure*}
\centering
\begin{minipage}{0.48\textwidth}
    \centering
    \includegraphics[width=\linewidth]{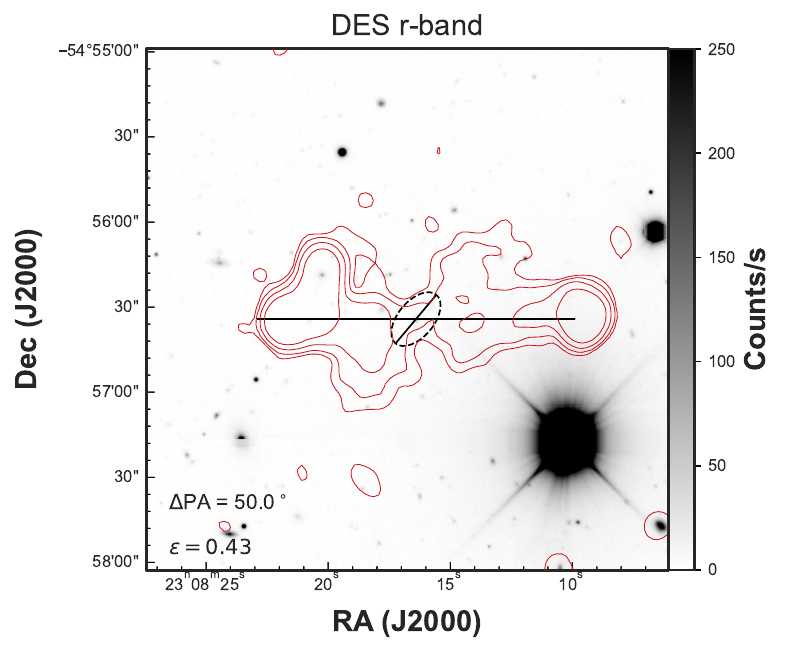}
     
\end{minipage}\hfill
\begin{minipage}{0.48\textwidth}
    \centering
    \includegraphics[width=\linewidth]{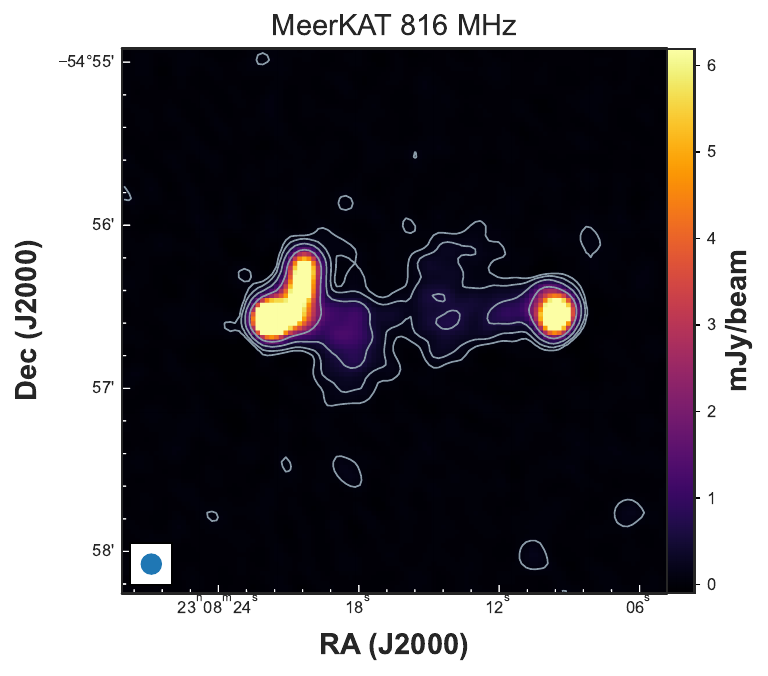}
     
\end{minipage}
\vspace{0.5cm}
\begin{minipage}{0.48\textwidth}
    \centering
    \includegraphics[width=\linewidth]{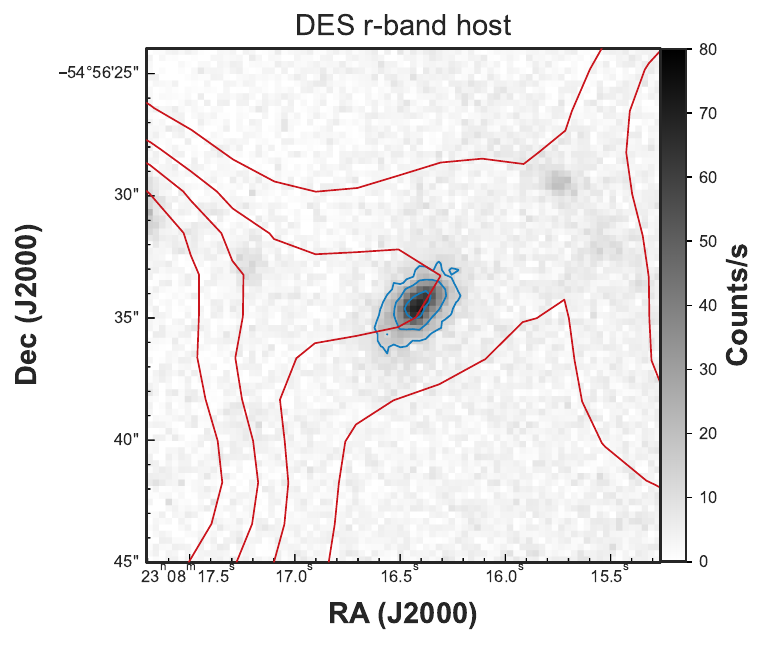}
     
\end{minipage}\hfill
\begin{minipage}{0.48\textwidth}
    \centering
    \includegraphics[width=\linewidth]{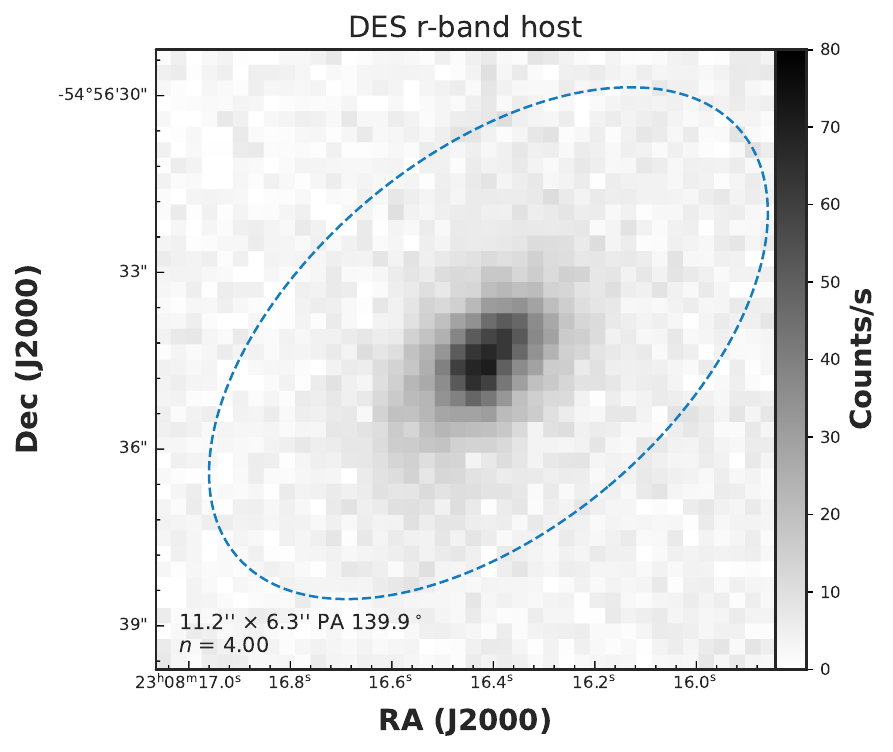}
     
\end{minipage}
\vspace{0.5cm}
\begin{minipage}{0.48\textwidth}
    \centering
    \includegraphics[width=\linewidth]{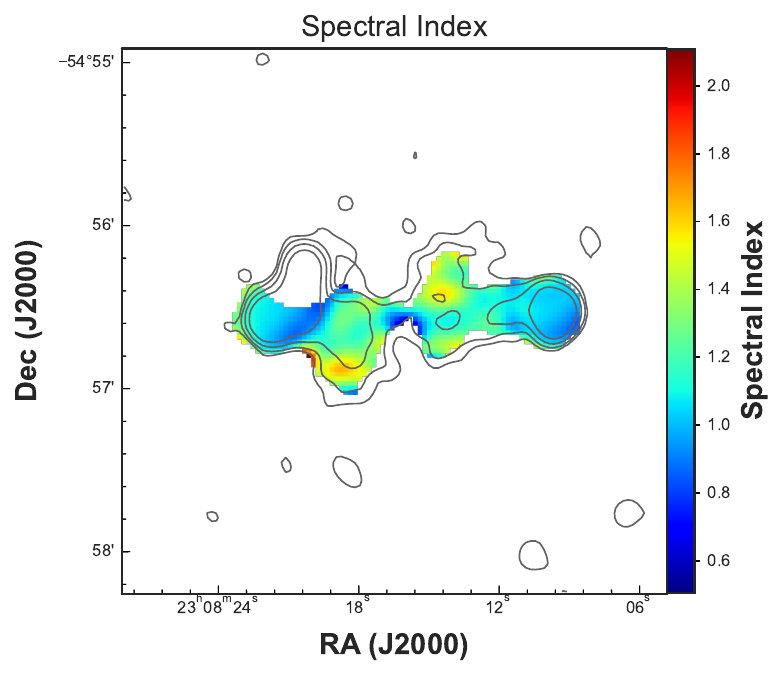}
     
\end{minipage}
\begin{minipage}{0.48\textwidth}
    \centering
    \includegraphics[width=\linewidth]{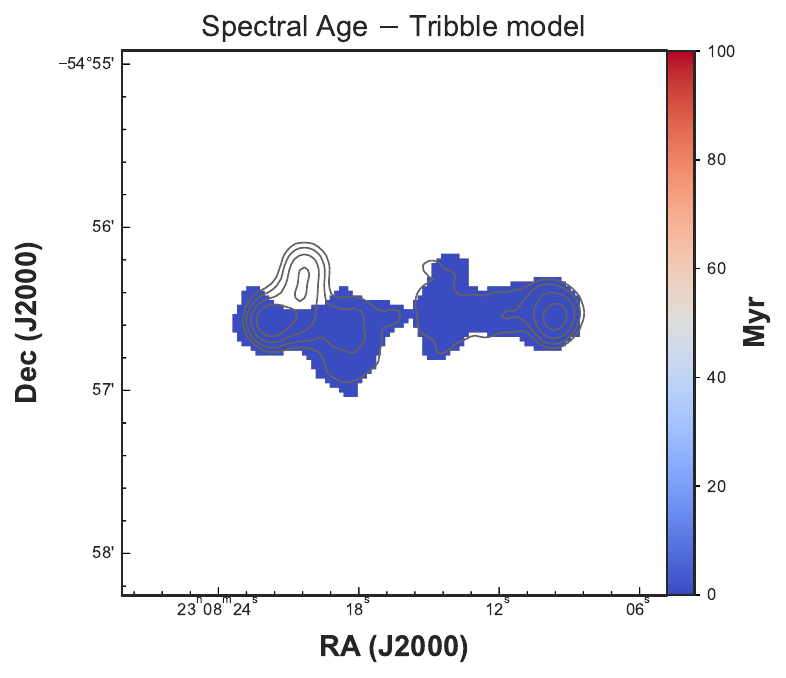}
\end{minipage}
\caption{\textbf{J2308$-$5456} (X--7). The grey and red MeerKAT 816~MHz contours shown on the DES \textit{r}-band, MeerKAT, spectral index and spectral age maps are drawn at levels 0.02~mJy~beam$^{-1}$ $\times$ $3^1, 3^2, 3^3$ and $3^4$. The $8.0$~arcsec~$\times \:8.0$~arcsec synthesised beam is shown in the lower-left corner of the radio image. The blue DES optical host contours are drawn at $3.4$ counts s$^{-1}$ $\times$ $2^2, 2^3$ and $2^4$ counts s$^{-1}$.}
\label{fig:X7}
\end{figure*}

\begin{figure*}
\centering
\begin{minipage}{0.48\textwidth}
    \centering
    \includegraphics[width=\linewidth]{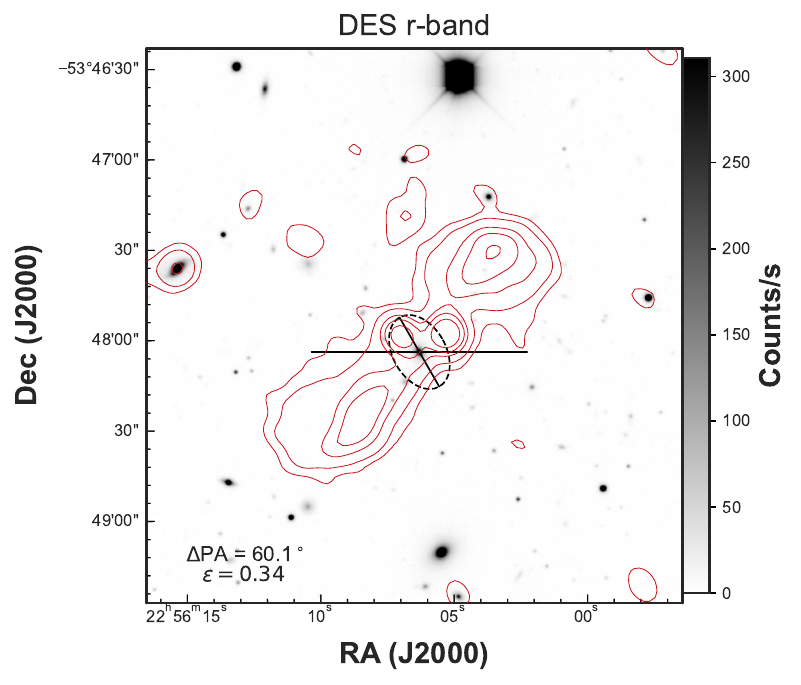}
     
\end{minipage}\hfill
\begin{minipage}{0.48\textwidth}
    \centering
    \includegraphics[width=\linewidth]{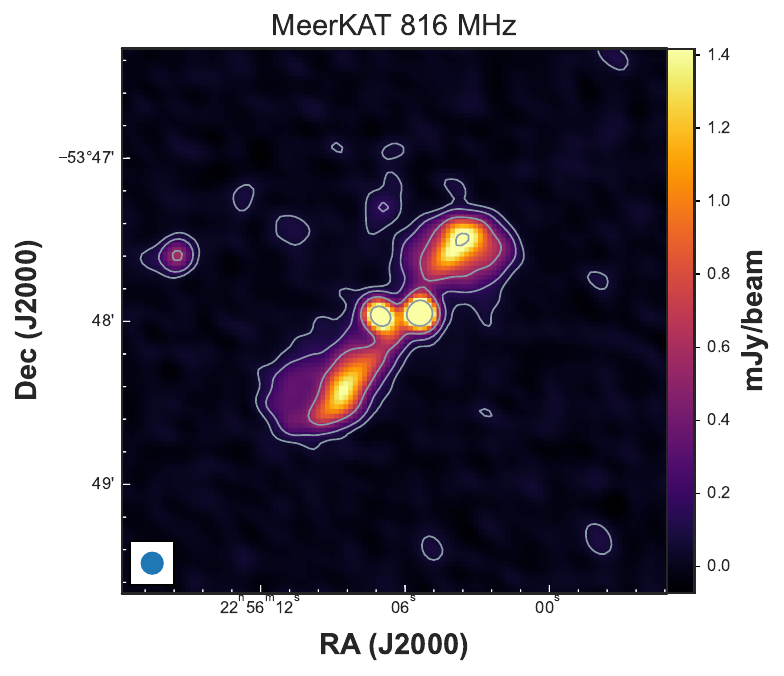}
     
\end{minipage}
\vspace{0.5cm}
\begin{minipage}{0.48\textwidth}
    \centering
    \includegraphics[width=\linewidth]{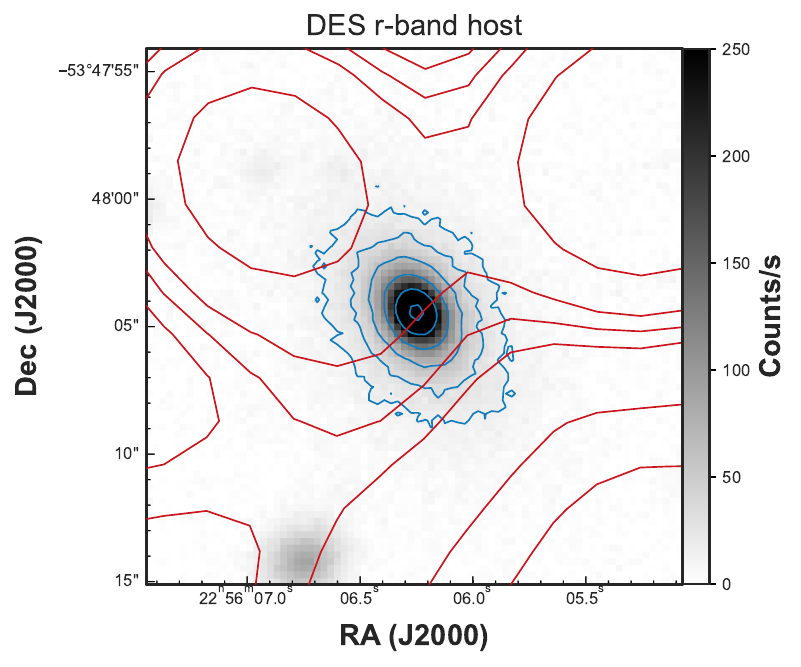}
     
\end{minipage}\hfill
\begin{minipage}{0.48\textwidth}
    \centering
    \includegraphics[width=\linewidth]{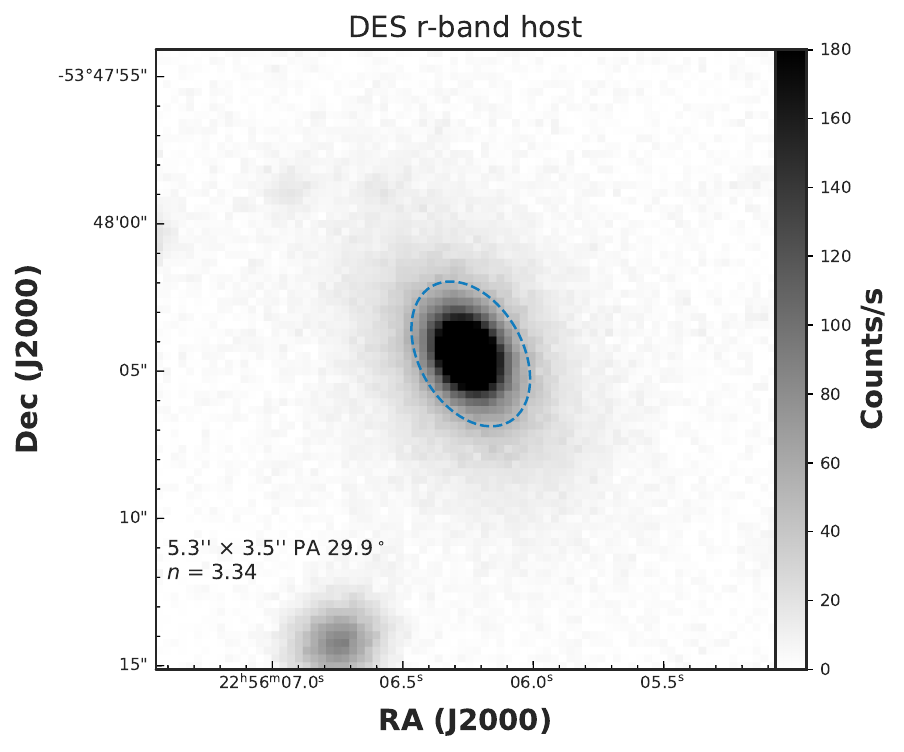}
     
\end{minipage}
\vspace{0.5cm}
\begin{minipage}{0.48\textwidth}
    \centering
    \includegraphics[width=\linewidth]{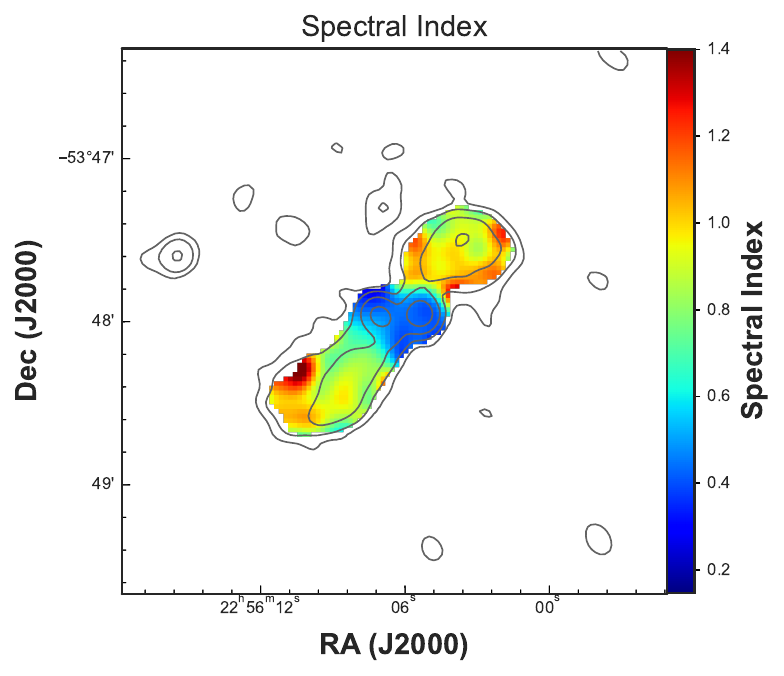}
     
\end{minipage}
\begin{minipage}{0.48\textwidth}
    \centering
    \includegraphics[width=\linewidth]{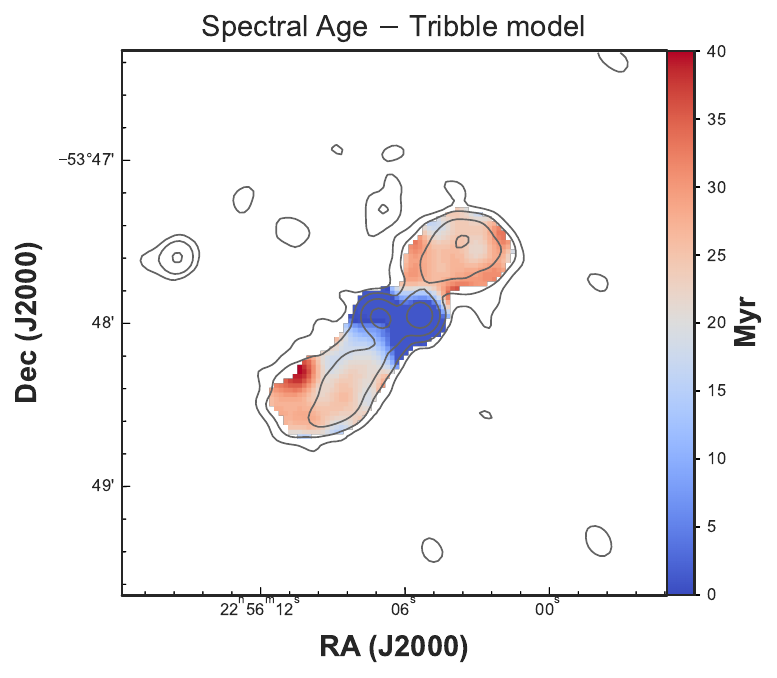}
\end{minipage}
\caption{\textbf{J2256$-$5348} (X--8). The grey and red MeerKAT 816~MHz contours shown on the DES \textit{r}-band, MeerKAT, spectral index and spectral age maps are drawn at levels 0.02~mJy~beam$^{-1}$ $\times$ $3^1, 3^2, 3^3$ and $3^4$. The $8.5$~arcsec~$\times \:8.5$~arcsec synthesised beam is shown in the lower-left corner of the radio image. The blue DES optical host contours are drawn at $4.0$ counts s$^{-1}$ $\times$ $2^2, 2^3, .., 2^8$.}
\label{fig:X8}
\end{figure*}

\begin{figure*}
\centering
\begin{minipage}{0.48\textwidth}
    \centering
    \includegraphics[width=\linewidth]{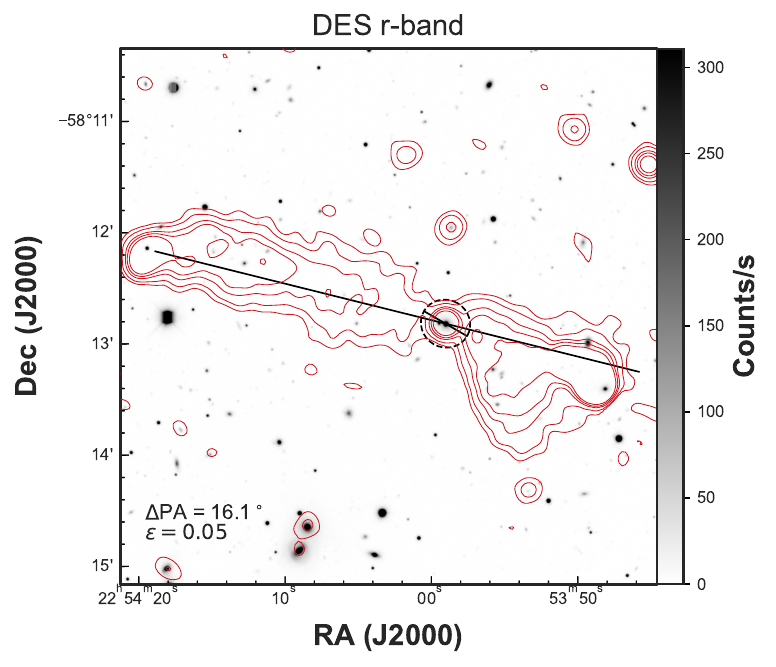}
     
\end{minipage}\hfill
\begin{minipage}{0.48\textwidth}
    \centering
    \includegraphics[width=\linewidth]{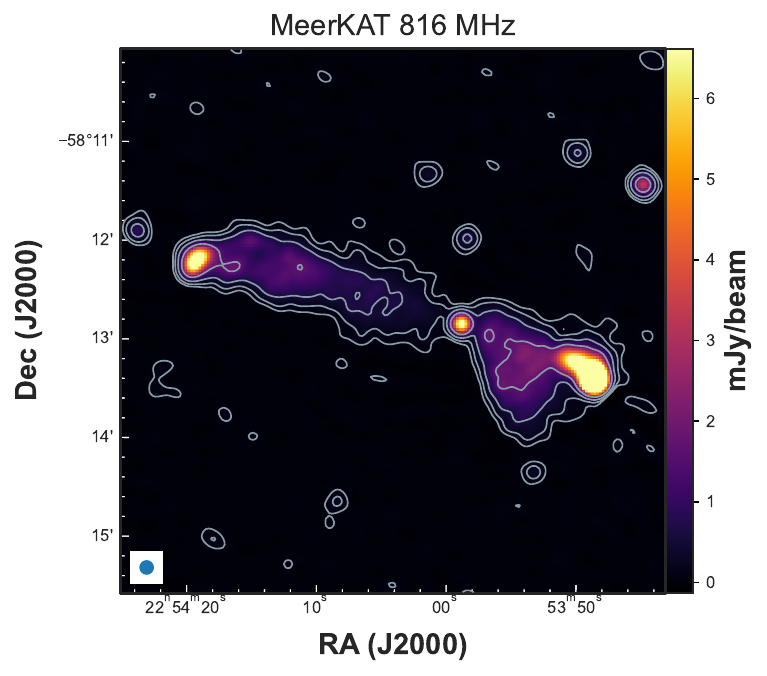}
     
\end{minipage}
\vspace{0.5cm}
\begin{minipage}{0.48\textwidth}
    \centering
    \includegraphics[width=\linewidth]{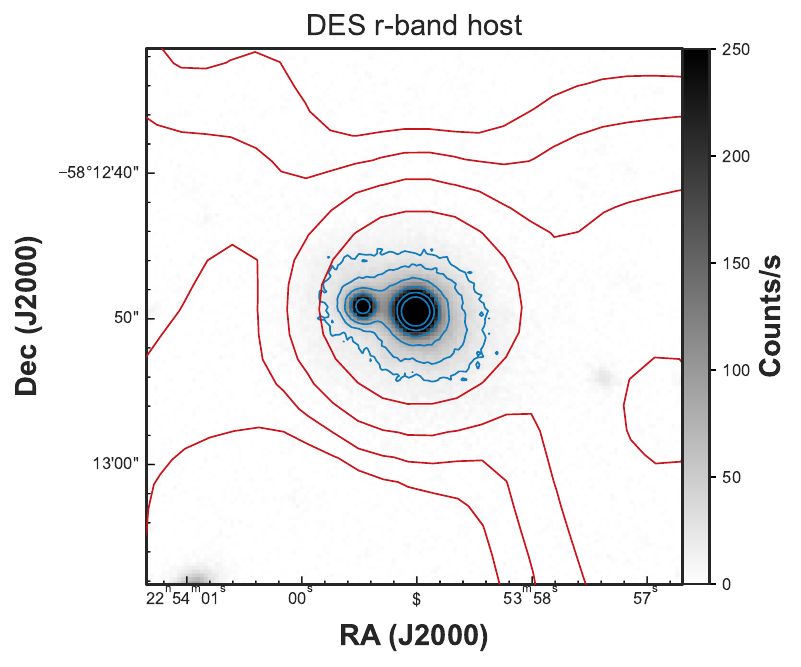}
     
\end{minipage}\hfill
\begin{minipage}{0.48\textwidth}
    \centering
    \includegraphics[width=\linewidth]{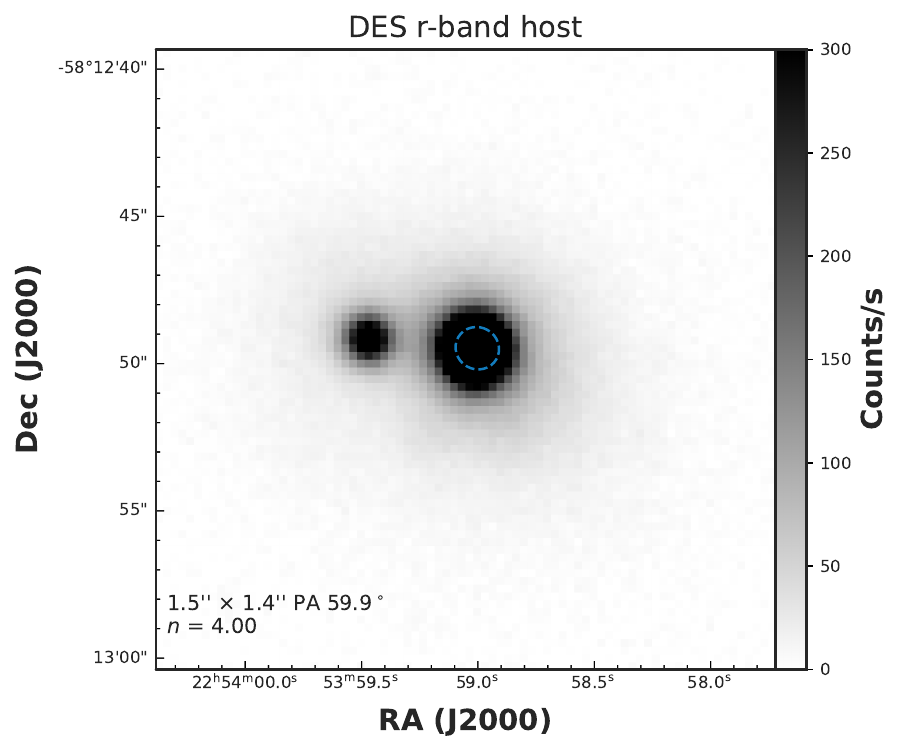}
     
\end{minipage}
\vspace{0.5cm}
\begin{minipage}{0.48\textwidth}
    \centering
    \includegraphics[width=\linewidth]{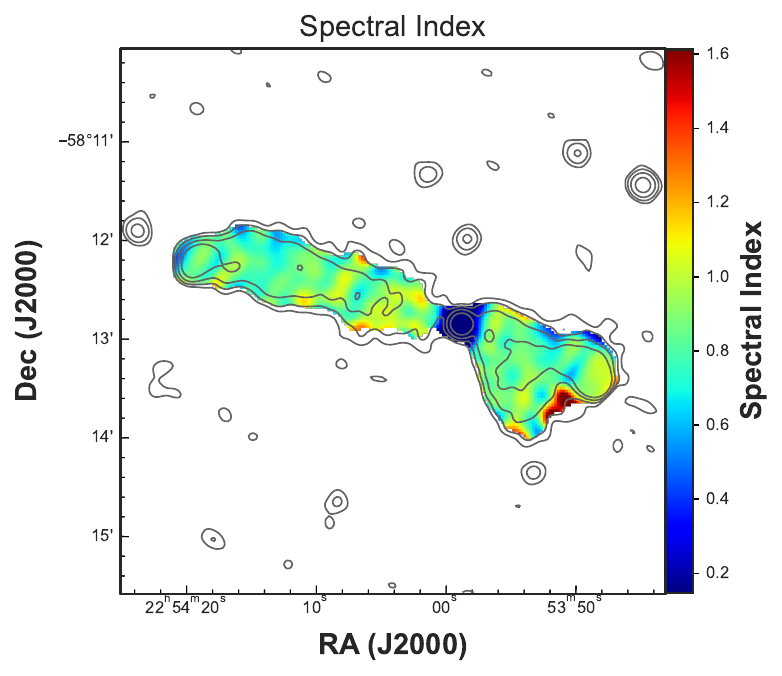}
     
\end{minipage}
\begin{minipage}{0.48\textwidth}
    \centering
    \includegraphics[width=\linewidth]{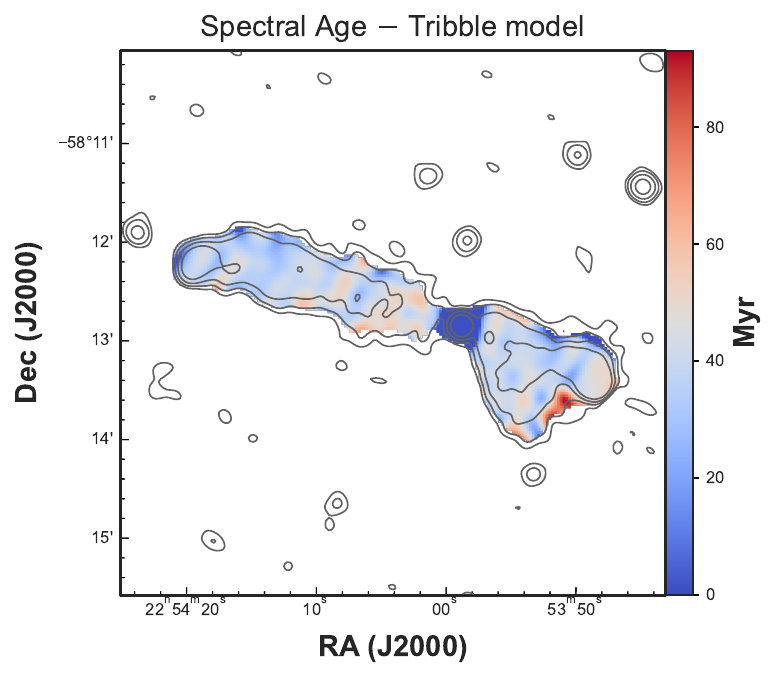}
\end{minipage}
\caption{\textbf{J2254$-$5812} (X--9). The grey and red MeerKAT 816~MHz contours shown on the DES \textit{r}-band, MeerKAT, spectral index and spectral age maps are drawn at levels 0.10~mJy~beam$^{-1}$ $\times$ $3^1, 3^2, 3^3$ and $3^4$. The $9.0$~arcsec~$\times \:9.0$~arcsec synthesised beam is shown in the lower-left corner of the radio image. The blue DES optical host contours are drawn at $2.3$ counts s$^{-1}$ $\times$ $2^3, 2^4, .., 2^8$.}
\label{fig:X9}
\end{figure*}

\begin{figure*}
\centering
\begin{minipage}{0.48\textwidth}
    \centering
    \includegraphics[width=\linewidth]{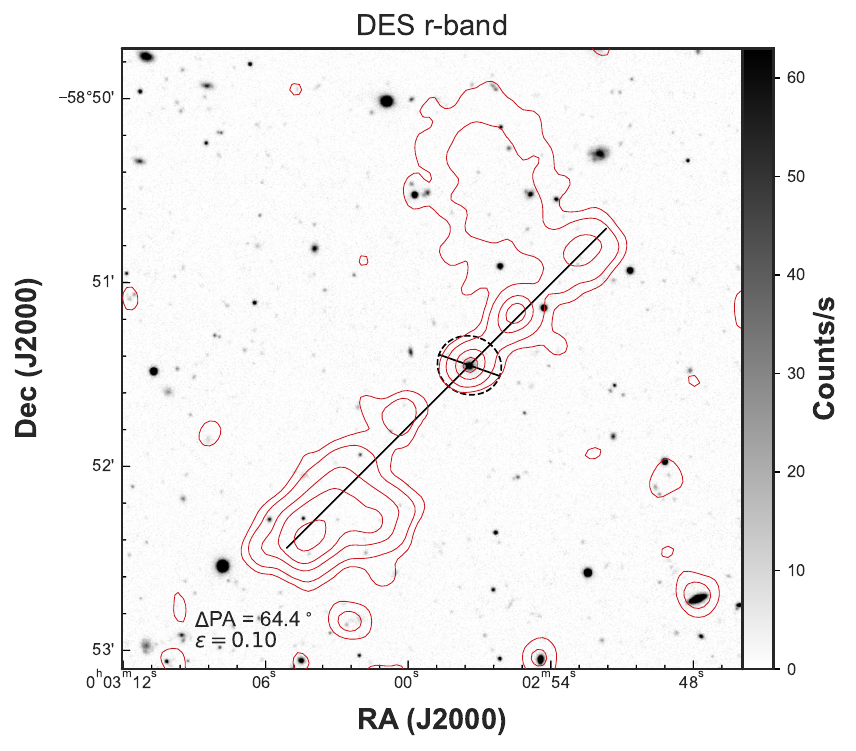}
     
\end{minipage}\hfill
\begin{minipage}{0.48\textwidth}
    \centering
    \includegraphics[width=\linewidth]{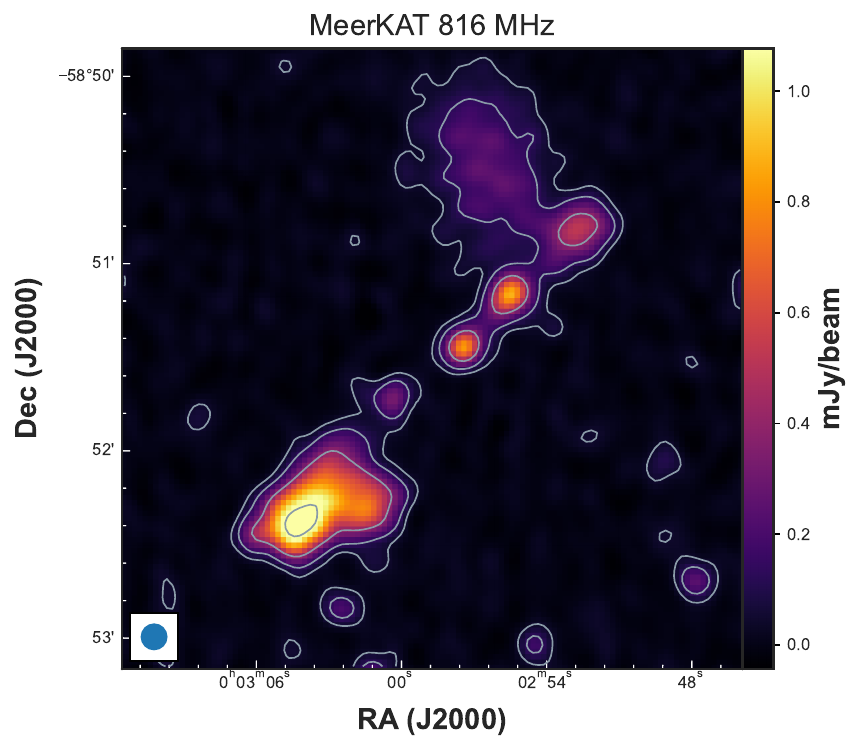}
     
\end{minipage}
\vspace{0.5cm}
\begin{minipage}{0.48\textwidth}
    \centering
    \includegraphics[width=\linewidth]{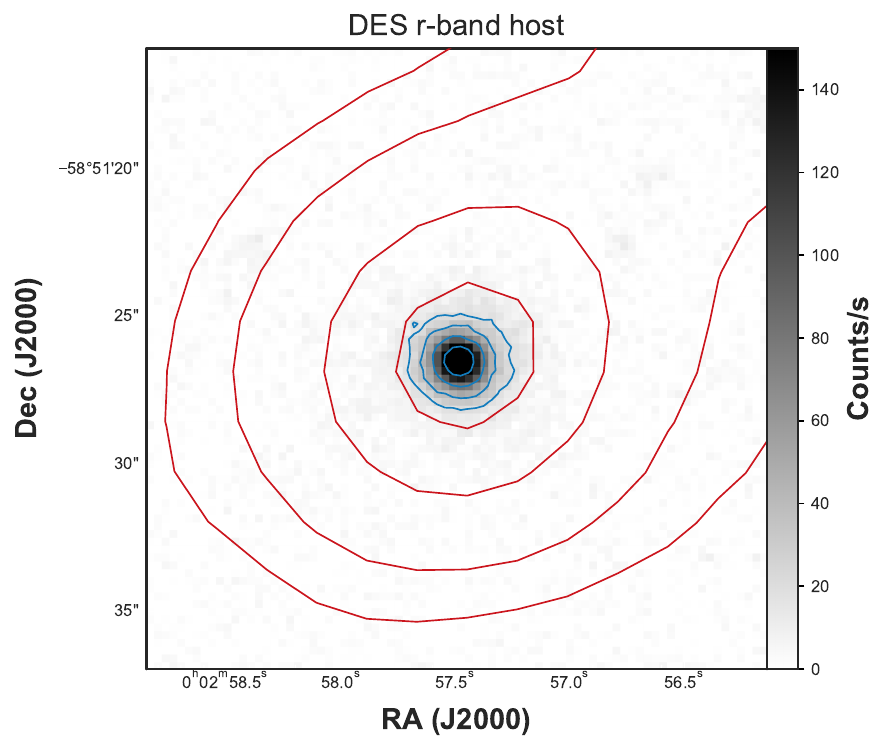}
     
\end{minipage}\hfill
\begin{minipage}{0.48\textwidth}
    \centering
    \includegraphics[width=\linewidth]{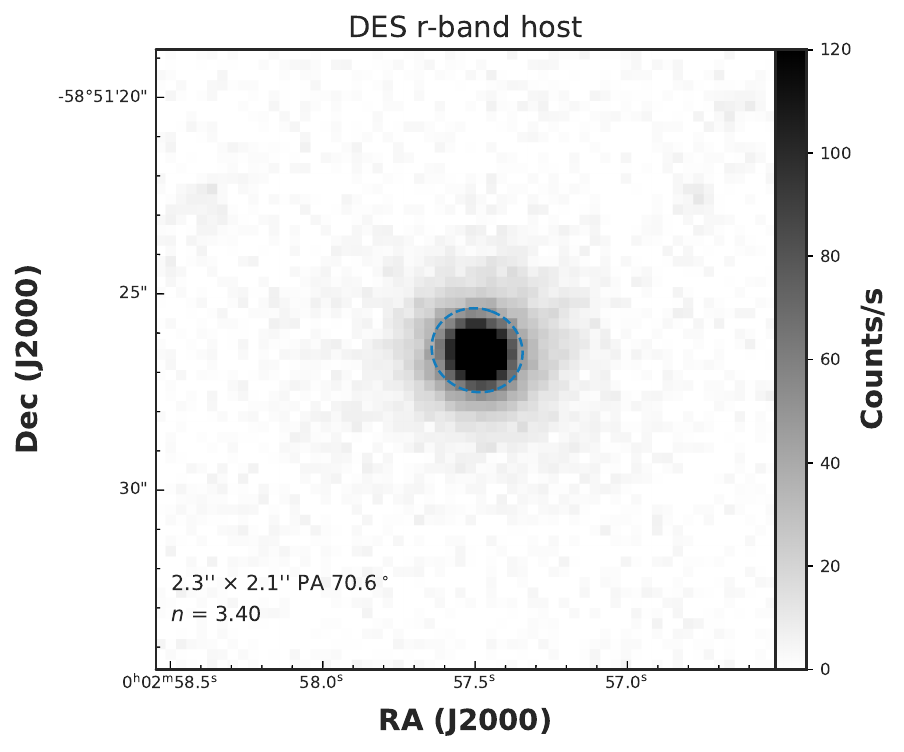}
     
\end{minipage}
\vspace{0.5cm}
\begin{minipage}{0.48\textwidth}
    \centering
    \includegraphics[width=\linewidth]{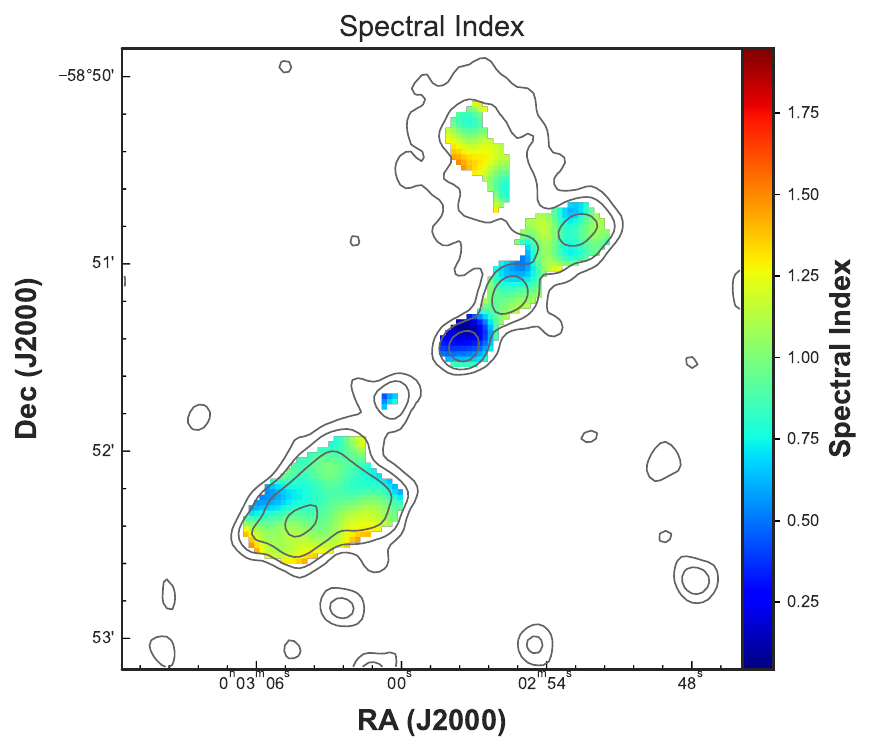}
     
\end{minipage}
\begin{minipage}{0.48\textwidth}
    \centering
    \includegraphics[width=\linewidth]{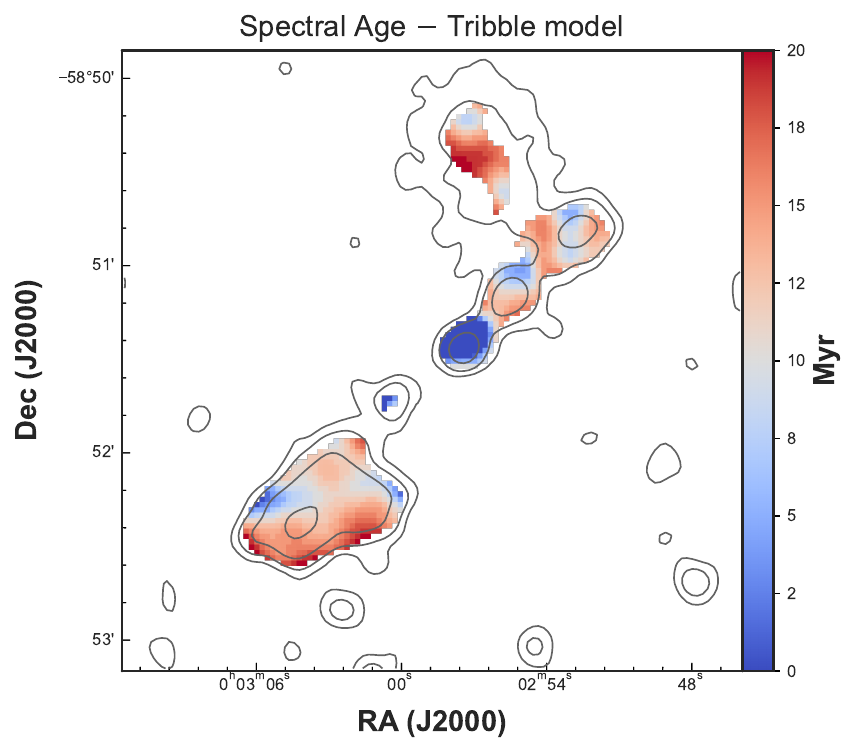} 
\end{minipage}
\caption{\textbf{J0003$-$5908} (X--10). The grey and red MeerKAT 816~MHz contours shown on the DES \textit{r}-band, MeerKAT, spectral index and spectral age maps are drawn at levels 0.01~mJy~beam$^{-1}$ $\times$ $3^1, 3^2, 3^3$ and $3^4$. The $8.7$~arcsec~$\times \:8.7$~arcsec synthesised beam is shown in the lower-left corner of the radio image. The blue DES optical host contours are drawn at $2.5$ counts s$^{-1}$ $\times$ $2^3, 2^4, .., 2^8$.}
\label{fig:X10}
\end{figure*}

\begin{figure*}
\centering
\begin{minipage}{0.48\textwidth}
    \centering
    \includegraphics[width=\linewidth]{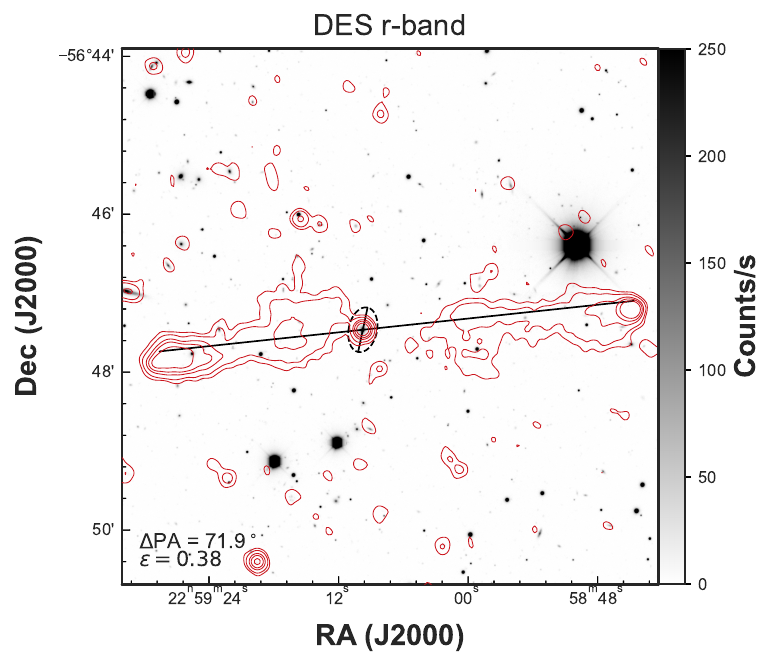}
     
\end{minipage}\hfill
\begin{minipage}{0.48\textwidth}
    \centering
    \includegraphics[width=\linewidth]{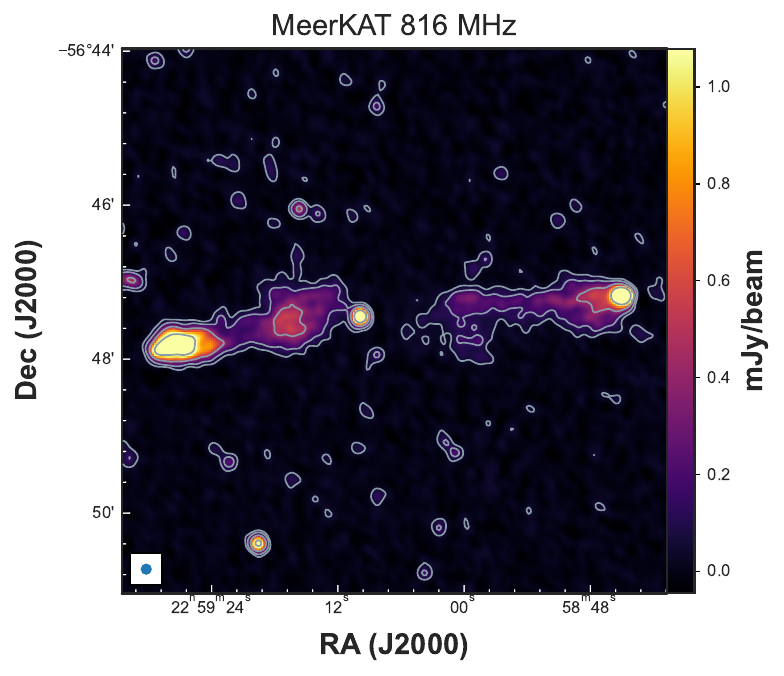}
     
\end{minipage}
\vspace{0.5cm}
\begin{minipage}{0.48\textwidth}
    \centering
    \includegraphics[width=\linewidth]{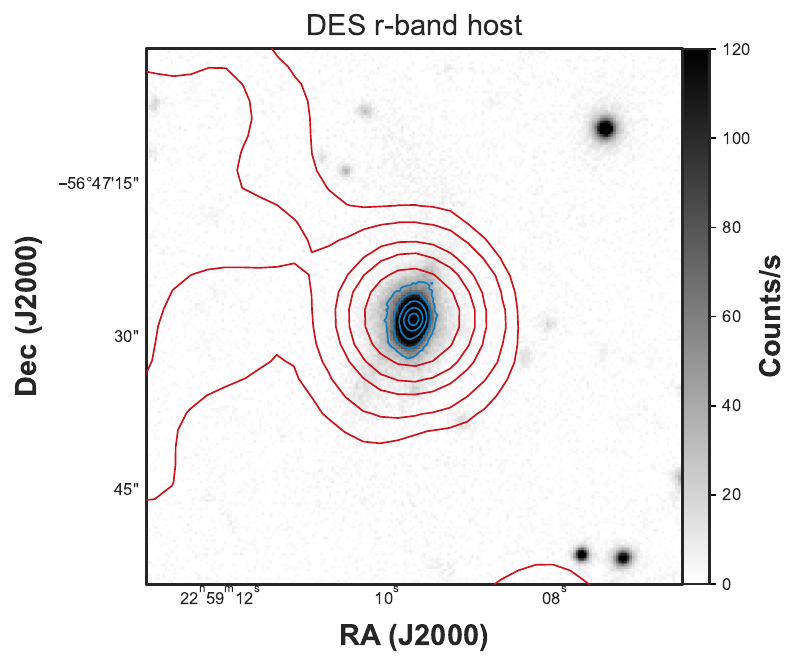}
     
\end{minipage}\hfill
\begin{minipage}{0.48\textwidth}
    \centering
    \includegraphics[width=\linewidth]{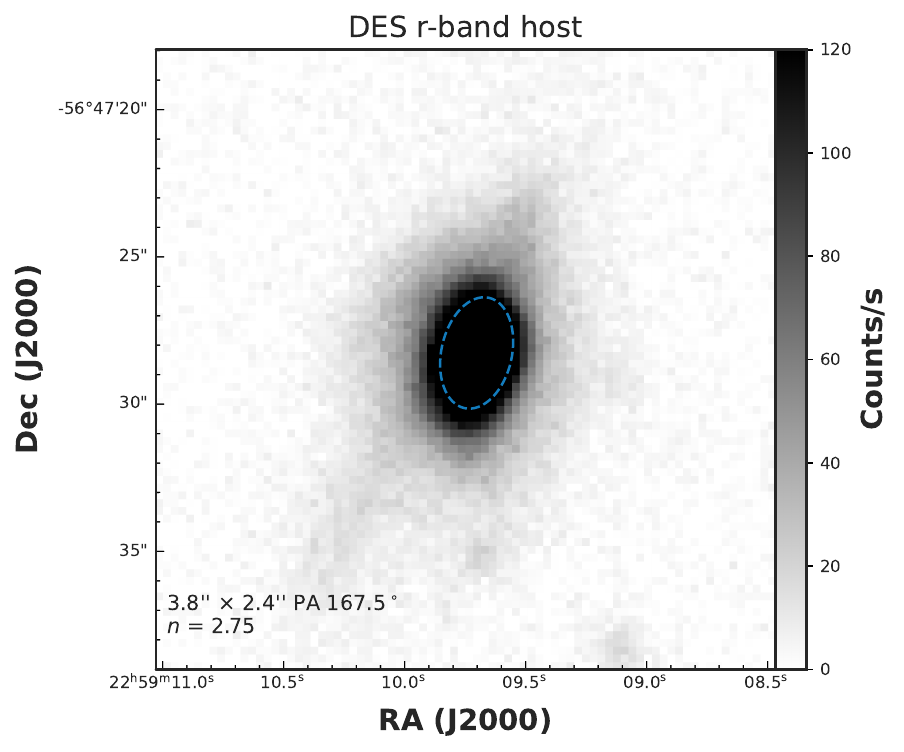}
     
\end{minipage}
\vspace{0.5cm}
\begin{minipage}{0.48\textwidth}
    \centering
    \includegraphics[width=\linewidth]{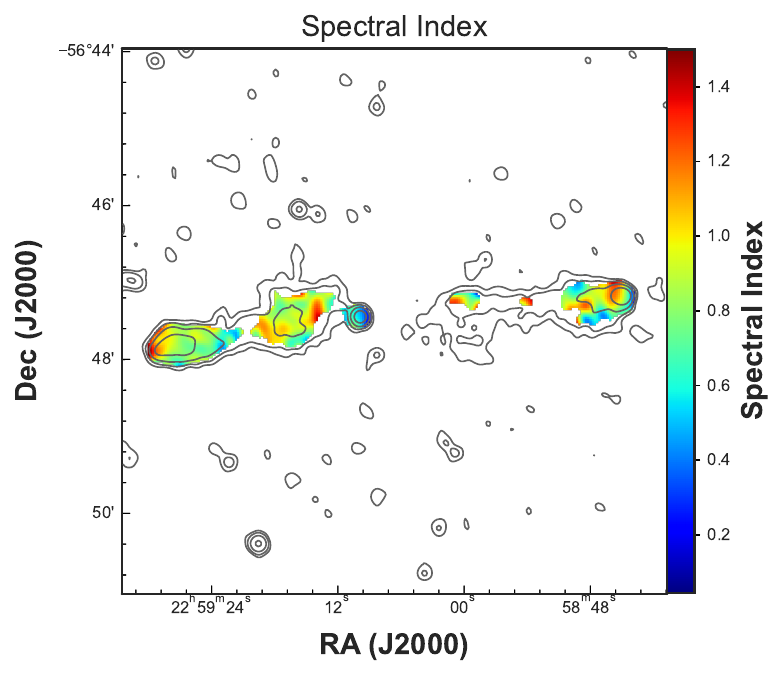}
     
\end{minipage}
\begin{minipage}{0.48\textwidth}
    \centering
    \includegraphics[width=\linewidth]{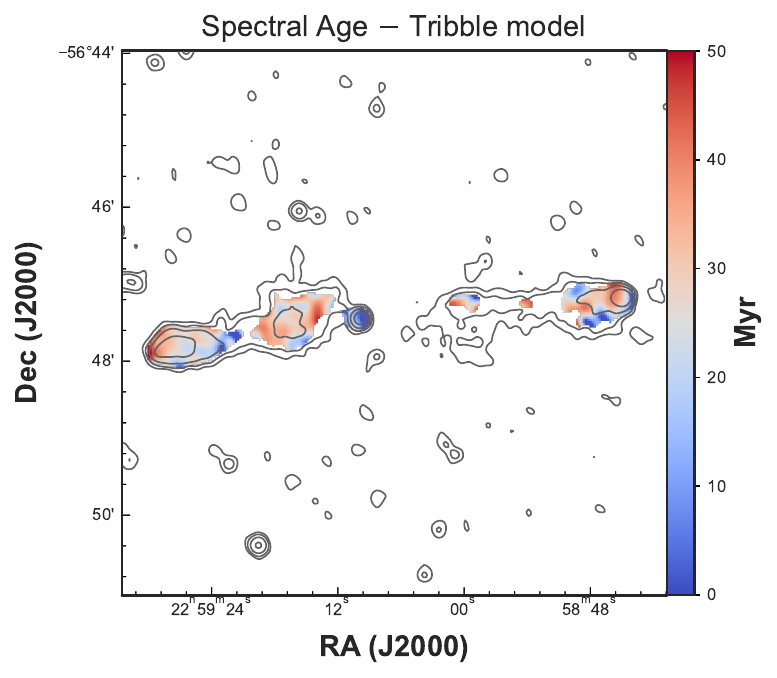}
\end{minipage}
\caption{\textbf{J2259$-$5647} (X--11). The grey and red MeerKAT 816~MHz contours shown on the DES \textit{r}-band, MeerKAT, spectral index and spectral age maps are drawn at levels 0.02~mJy~beam$^{-1}$ $\times$ $3^1, 3^2, 3^3$ and $3^4$. The $9.0$~arcsec~$\times \:9.0$~arcsec synthesised beam is shown in the lower-left corner of the radio image. The blue DES optical host contours are drawn at $2.6$ counts s$^{-1}$ $\times$ $2^4, 2^5, .., 2^8$.}
\label{fig:X11}
\end{figure*}

\begin{figure*}
\centering
\begin{minipage}{0.48\textwidth}
    \centering
    \includegraphics[width=\linewidth]{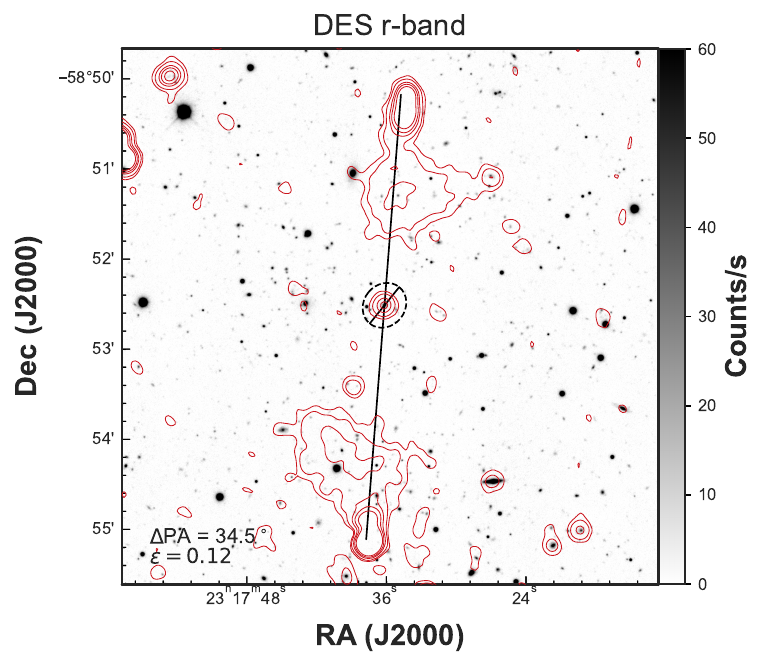}
     
\end{minipage}\hfill
\begin{minipage}{0.48\textwidth}
    \centering
    \includegraphics[width=\linewidth]{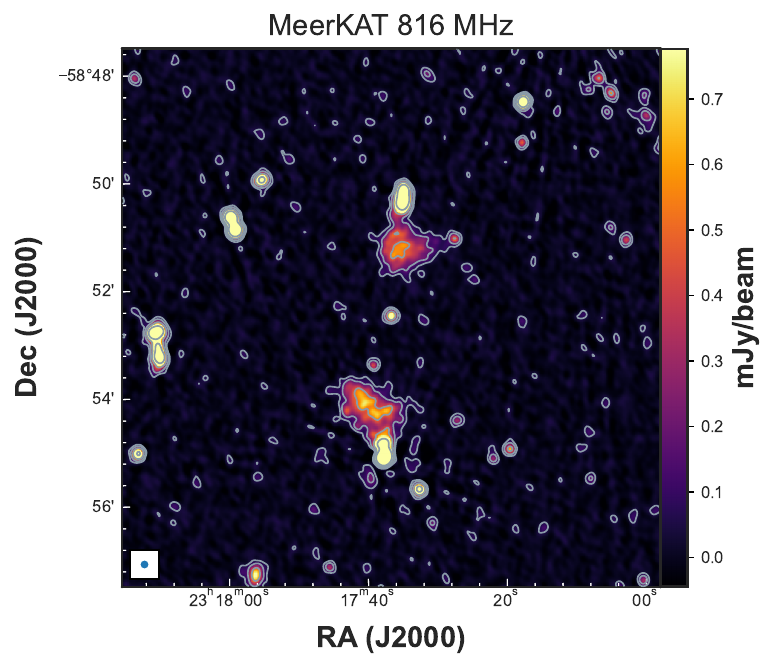}
     
\end{minipage}
\vspace{0.5cm}
\begin{minipage}{0.48\textwidth}
    \centering
    \includegraphics[width=\linewidth]{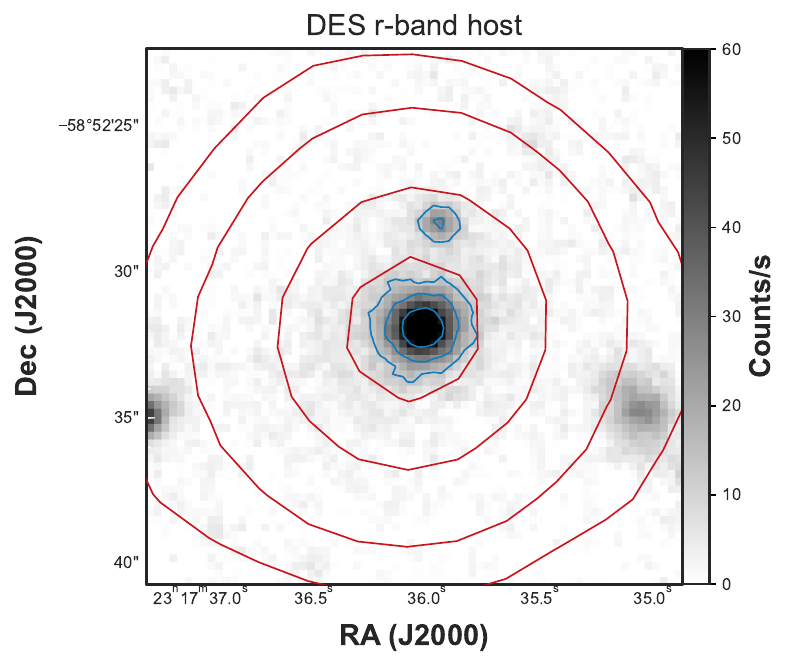}
     
\end{minipage}\hfill
\begin{minipage}{0.48\textwidth}
    \centering
    \includegraphics[width=\linewidth]{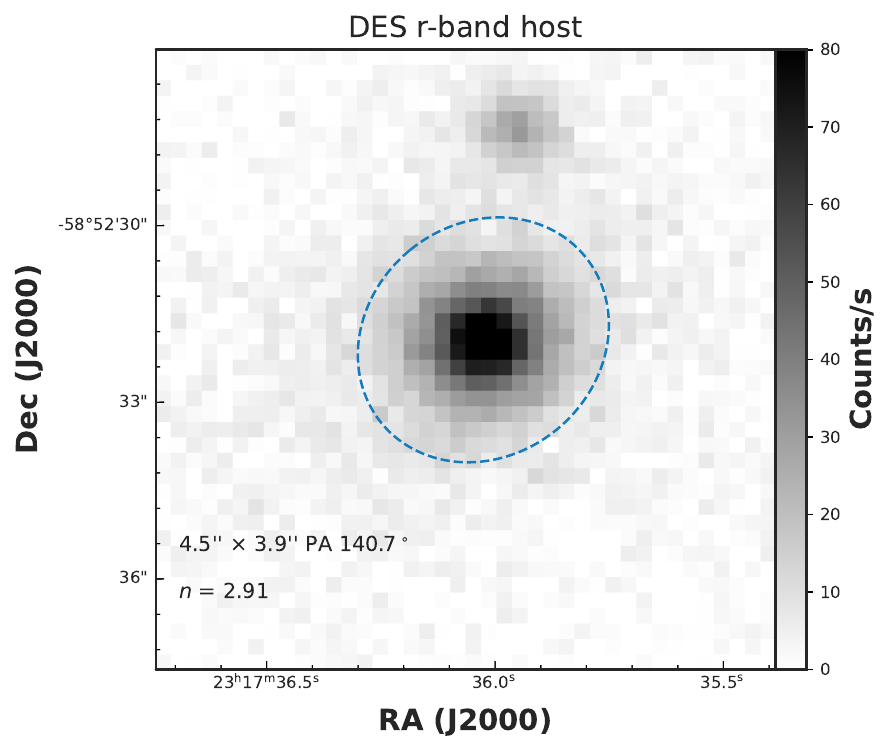}
     
\end{minipage}
\vspace{0.5cm}
\begin{minipage}{0.48\textwidth}
    \centering
    \includegraphics[width=\linewidth]{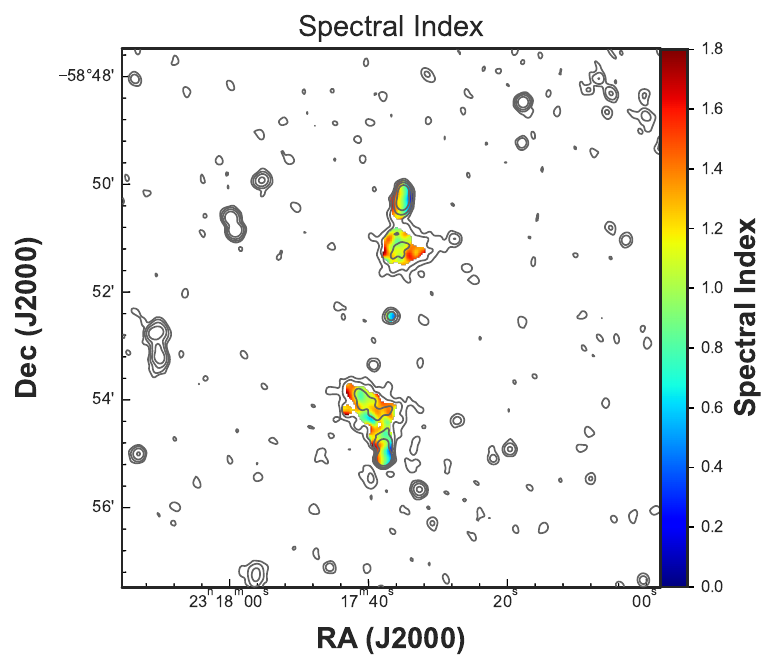}
     
\end{minipage}
\begin{minipage}{0.48\textwidth}
    \centering
    \includegraphics[width=\linewidth]{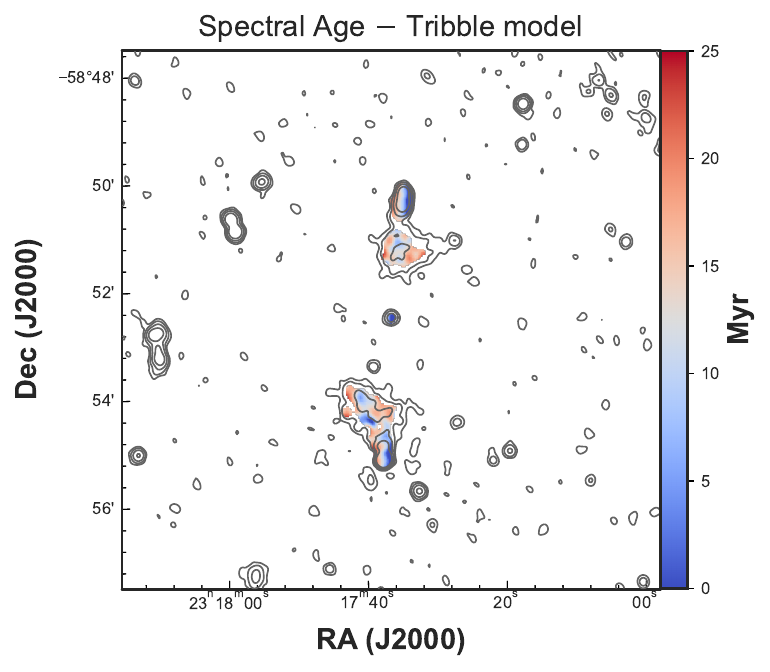}
\end{minipage}
\caption{\textbf{J2317$-$5852} (X--12). The grey and red MeerKAT 816~MHz contours shown on the DES \textit{r}-band, MeerKAT, spectral index and spectral age maps are drawn at levels 0.02~mJy~beam$^{-1}$ $\times$ $3^1, 3^2, 3^3$ and $3^4$. The $8.8$~arcsec~$\times \:8.8$~arcsec synthesised beam is shown in the lower-left corner of the radio image. The blue DES optical host contours are drawn at $1.7$ counts s$^{-1}$ $\times$ $2^3, 2^4, .., 2^8$.}
\label{fig:X12}
\end{figure*}

\begin{figure*}
\centering
\begin{minipage}{0.48\textwidth}
    \centering
    \includegraphics[width=\linewidth]{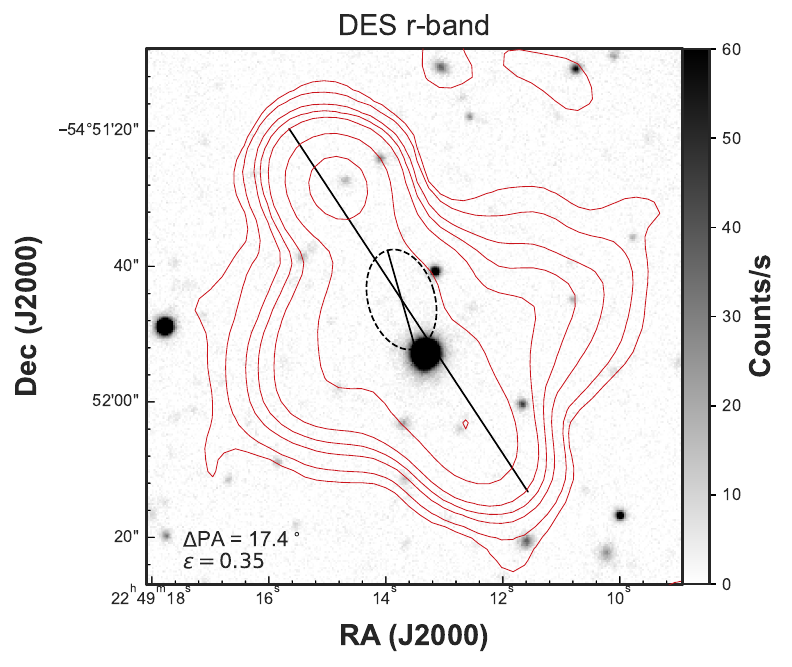}
     
\end{minipage}\hfill
\begin{minipage}{0.48\textwidth}
    \centering
    \includegraphics[width=\linewidth]{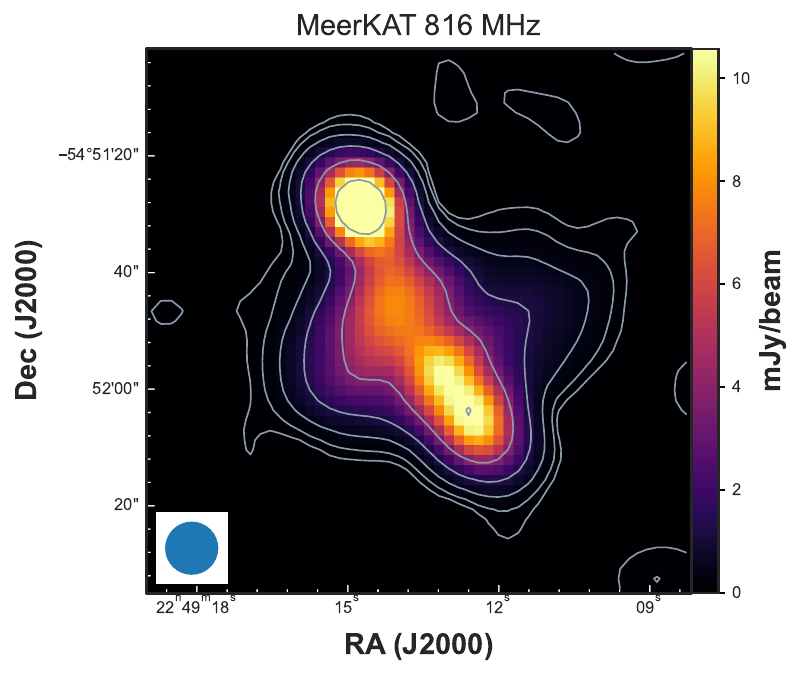}
     
\end{minipage}
\vspace{0.5cm}
\begin{minipage}{0.48\textwidth}
    \centering
    \includegraphics[width=\linewidth]{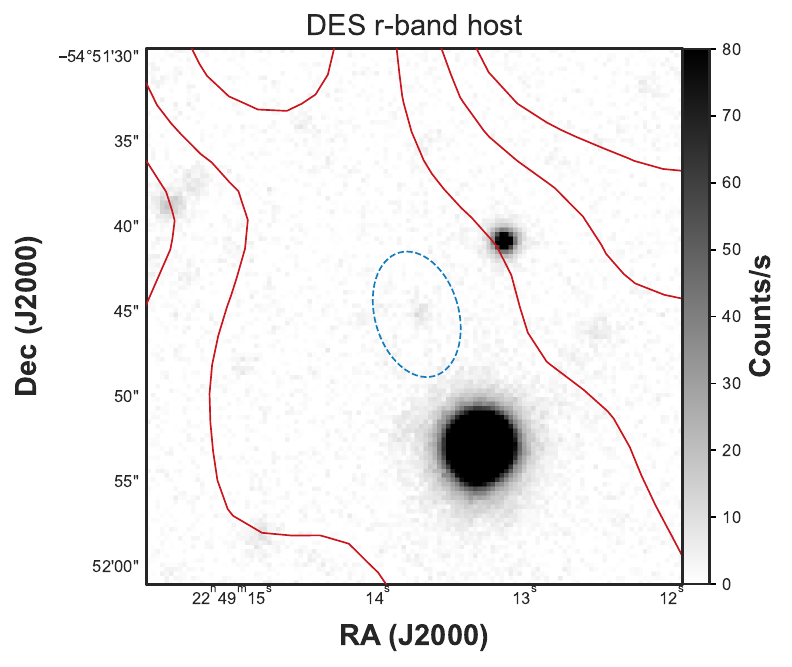}
     
\end{minipage}\hfill
\begin{minipage}{0.48\textwidth}
    \centering
    \includegraphics[width=\linewidth]{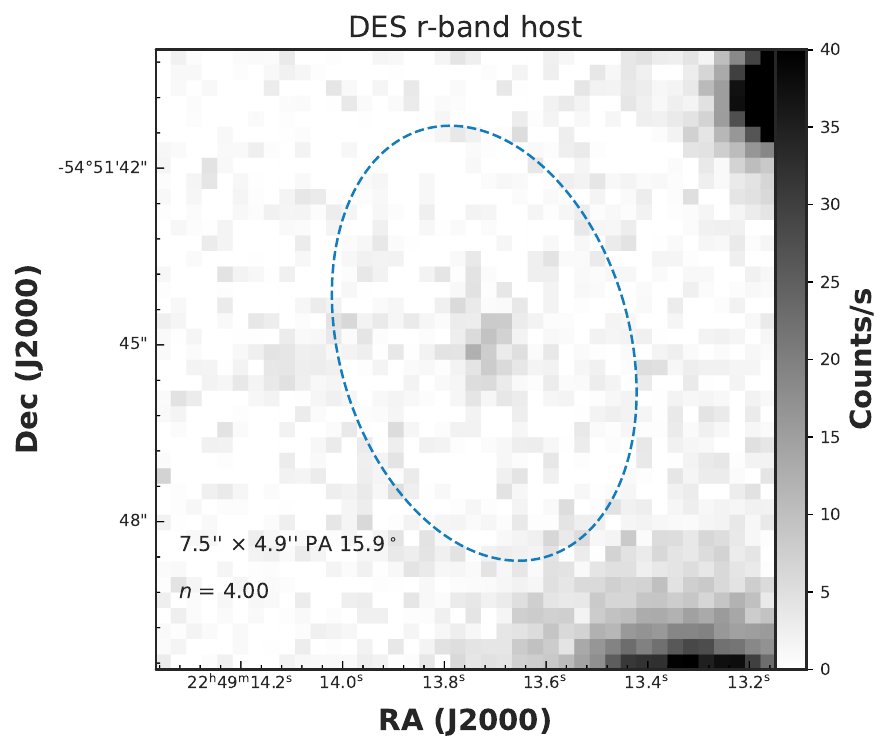}
     
\end{minipage}
\vspace{0.5cm}
\begin{minipage}{0.48\textwidth}
    \centering
    \includegraphics[width=\linewidth]{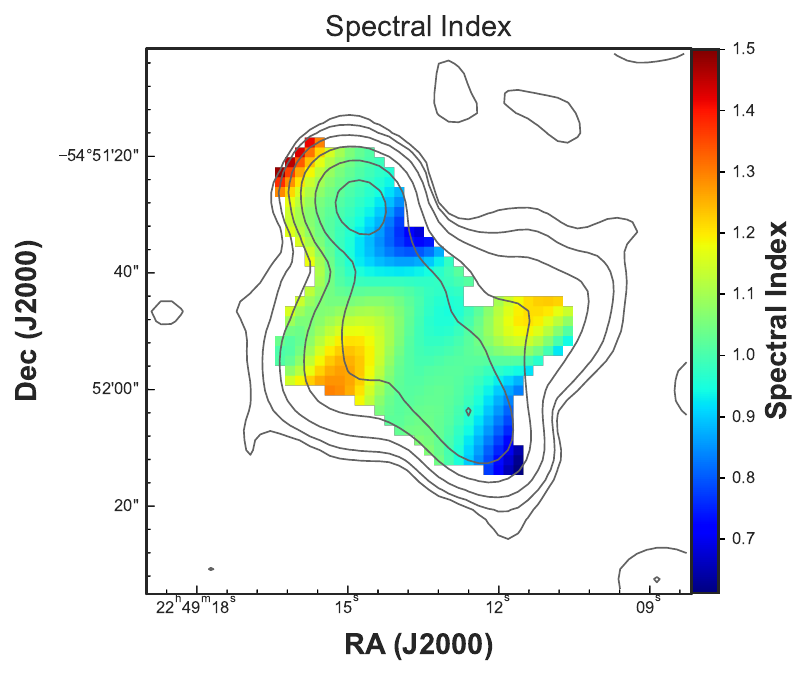}
     
\end{minipage}
\begin{minipage}{0.48\textwidth}
    \centering
    \includegraphics[width=\linewidth]{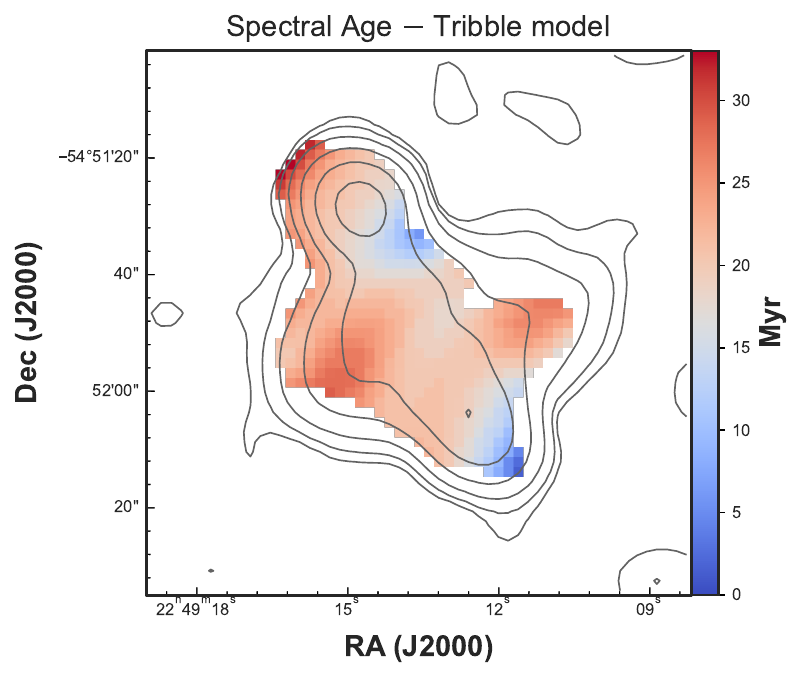}
\end{minipage}
\caption{\textbf{J2249$-$5451} (X--13). The grey and red MeerKAT 816~MHz contours shown on the DES \textit{r}-band, MeerKAT, spectral index and spectral age maps are drawn at levels 0.02~mJy~beam$^{-1}$ $\times$ $3^1, 3^2, 3^3, 3^4, 3^5$ and $3^6$. The $9.2$~arcsec~$\times \:9.2$~arcsec synthesised beam is shown in the lower-left corner of the radio image. The DES optical host is too faint for contours to be drawn over, so the Sérsic fitting results are used to show the shape of the isophotes around the host.}
\label{fig:X13}
\end{figure*}

\begin{figure*}
\centering
\begin{minipage}{0.48\textwidth}
    \centering
    \includegraphics[width=\linewidth]{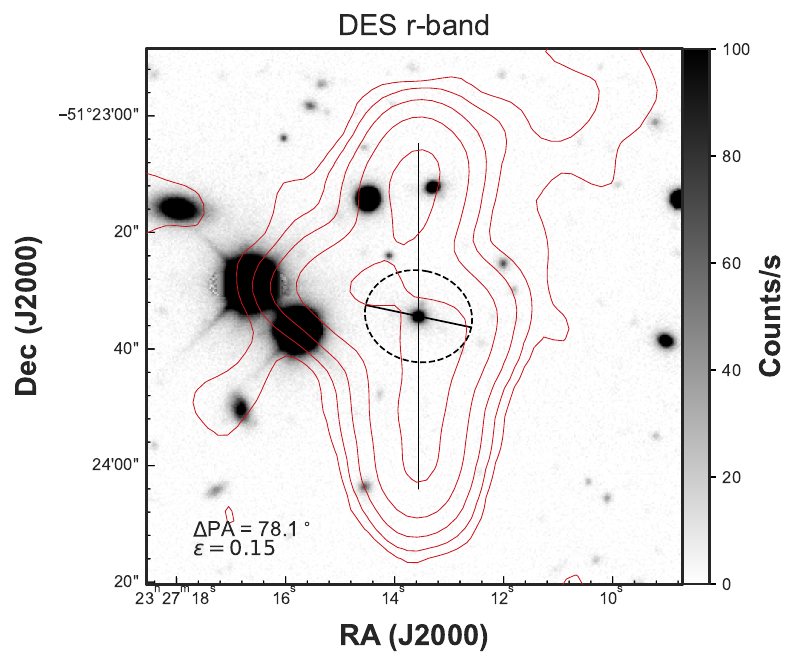}
     
\end{minipage}\hfill
\begin{minipage}{0.48\textwidth}
    \centering
    \includegraphics[width=\linewidth]{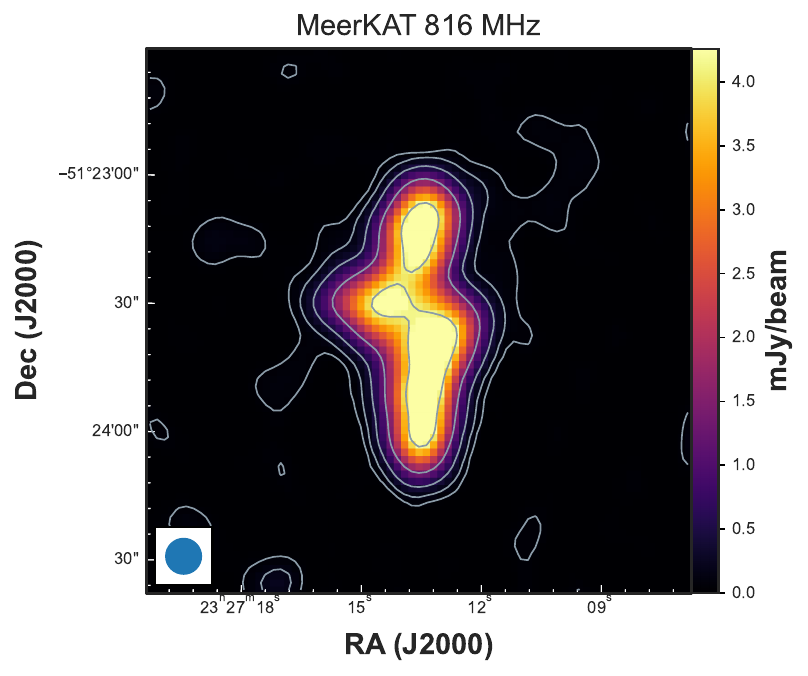}
     
\end{minipage}
\vspace{0.5cm}
\begin{minipage}{0.48\textwidth}
    \centering
    \includegraphics[width=\linewidth]{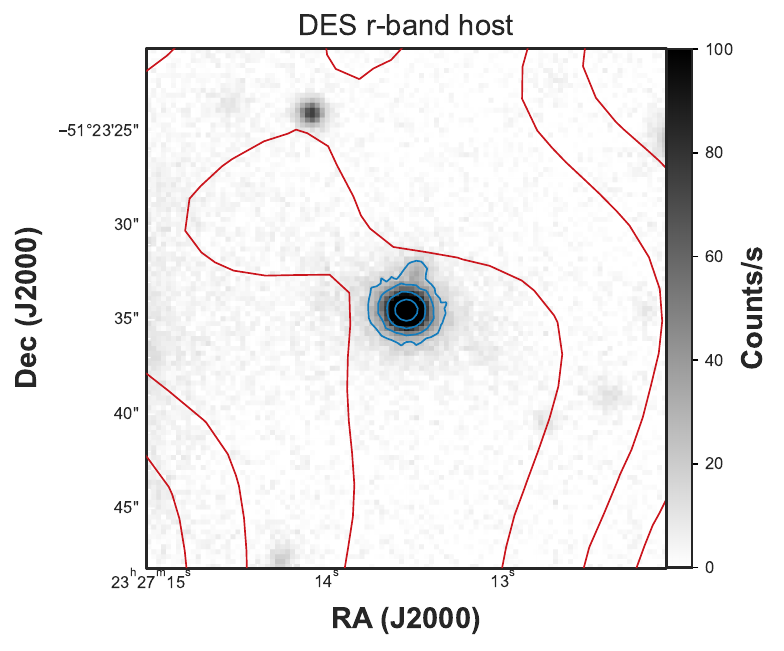}
     
\end{minipage}\hfill
\begin{minipage}{0.48\textwidth}
    \centering
    \includegraphics[width=\linewidth]{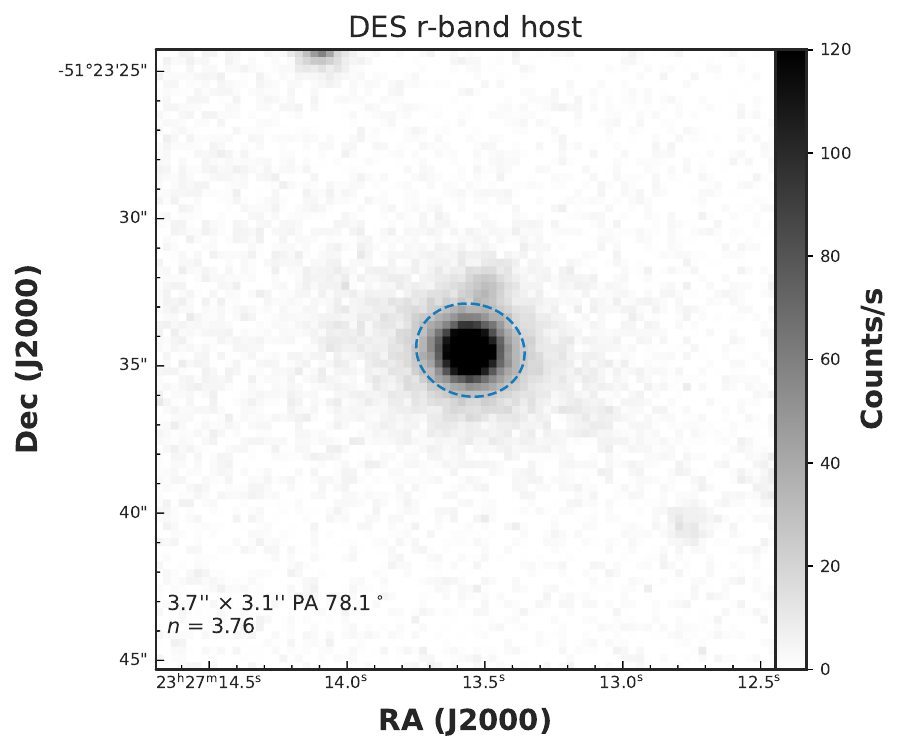}
     
\end{minipage}
\vspace{0.5cm}
\begin{minipage}{0.48\textwidth}
    \centering
    \includegraphics[width=\linewidth]{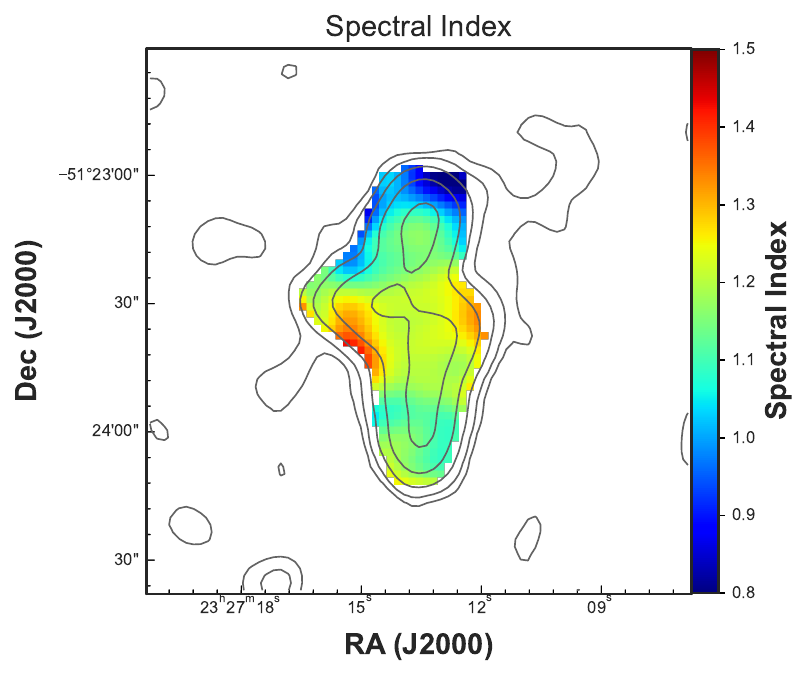}
     
\end{minipage}
\begin{minipage}{0.48\textwidth}
    \centering
    \includegraphics[width=\linewidth]{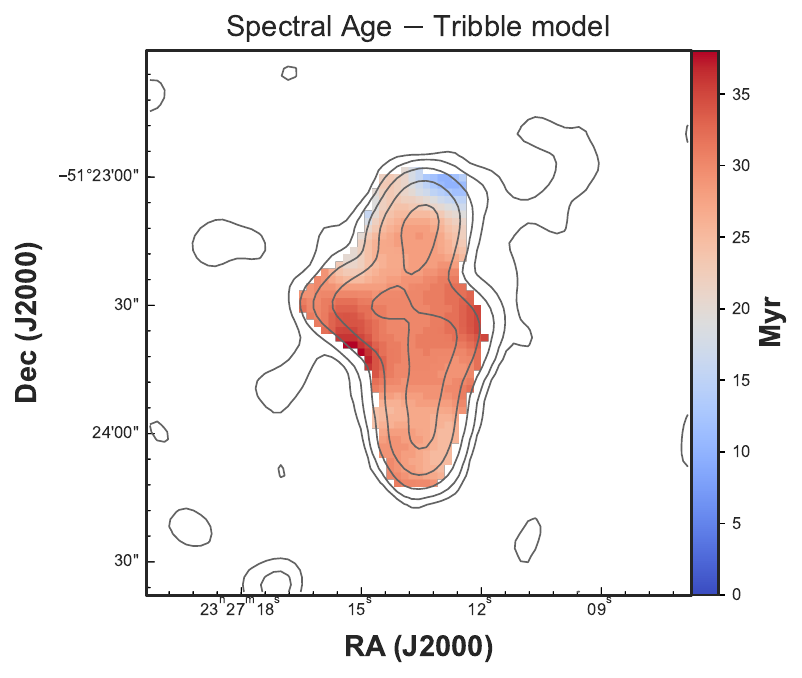}
\end{minipage}
\caption{\textbf{J2327$-$5123} (X--14). The grey and red MeerKAT 816~MHz contours shown on the DES \textit{r}-band, MeerKAT, spectral index and spectral age maps are drawn at levels 0.02e-2~mJy~beam$^{-1}$ $\times$ $3^1, 3^2, 3^3, 3^4$ and $3^5$. The $8.8$~arcsec~$\times \:8.8$~arcsec synthesised beam is shown in the lower-left corner of the radio image. The blue DES optical host contours are drawn at $2.6$ counts s$^{-1}$ $\times$ $2^3, 2^4, .., 2^8$.}
\label{fig:X14}
\end{figure*}

\label{lastpage}
\end{document}